%% file: ArXiv_V1.tex
\documentclass[aps,prb,preprint,superscriptaddress,floatfix]{revtex4-2}
\usepackage{soul}
\usepackage{placeins}
\usepackage[utf8]{inputenc}
\usepackage{graphicx}  \usepackage[normalem]{ulem}        
\usepackage{amsmath,amssymb}     
\usepackage[dvipsnames]{xcolor}
\usepackage{newunicodechar}
\usepackage[colorlinks=true, linkcolor=blue, citecolor=blue, urlcolor=blue]{hyperref}
\usepackage{xcolor}
\definecolor{mygreen}{RGB}{30,80,50}
\usepackage{bibunits}
\begin{document}

\begin{bibunit}[apsrev4-2]

\title{Enhanced Magnetoelastic Response in the Canted Magnetic State of the Itinerant Magnet Cr$_{2.76}$Te$_4$}

\author{Sidhanta Sahu}
\affiliation{Department of Physical Sciences, Indian Institute of Science Education and Research, Kolkata, 741246, West Bengal, India}

\author{Anupama Chauhan}
\affiliation{Department of Physical Sciences, Indian Institute of Science Education and Research, Kolkata, 741246, West Bengal, India}

\author{Shubham Purwar}
\affiliation{Department of Condensed Matter and Materials Physics, S. N. Bose National Centre for Basic Sciences, Kolkata, 700106, West Bengal, India}

\author{Setti Thirupathaiah}
\affiliation{Department of Condensed Matter and Materials Physics, S. N. Bose National Centre for Basic Sciences, Kolkata, 700106, West Bengal, India}

\author{Siddhartha Lal}
\affiliation{Department of Physical Sciences, Indian Institute of Science Education and Research, Kolkata, 741246, West Bengal, India}

\author{N. Kamaraju}
\email{nkamaraju@iiserkol.ac.in}
\affiliation{Department of Physical Sciences, Indian Institute of Science Education and Research, Kolkata, 741246, West Bengal, India}

\date{\today}
\begin{abstract}
The interplay between magnetic correlations and lattice dynamics plays an important role in the nonequilibrium response of quantum materials. Here, we employ nondegenerate optical pump--probe spectroscopy to investigate ultrafast relaxation and coherent acoustic strain (CAS) dynamics in Cr$_{2.76}$Te$_4$, an itinerant magnet exhibiting ferromagnetic (FM) order below $T_{\mathrm{C}}\approx310$ K and an additional antiferromagnetic (AFM)-like component below $T_{\mathrm{N}}\approx50$ K. Temperature-dependent transient reflectivity reveals three characteristic relaxation timescales: a fast component associated with initial carrier relaxation (0.5--1.5 ps), an intermediate component potentially involving spin--lattice energy transfer (6--18 ps), and a slow component (90--450 ps) that may reflect the influence of magnetic fluctuations. Intriguingly, \(\tau_1\) and \(\tau_2\) exhibit nearly proportional temperature dependences, suggesting a connection between electronic and spin–lattice relaxation dynamics. The CAS response, in turn, exhibits a strikingly contrasting evolution of its two frequency components on heating from 7 K towards $T_{\mathrm{N}}$: the high-frequency component (HFC) softens from approximately 20 to 12 GHz and is progressively suppressed, whereas the low-frequency component (LFC) hardens from approximately 2 to 4 GHz and gains spectral intensity. The HFC becomes barely discernible above approximately 80 K, while the LFC persists into the higher-temperature FM regime. Fluence-dependent measurements further reveal pronounced frequency renormalization of the CAS response at 7 K, in contrast to its nearly fluence-independent frequency at 294 K. Together, these results highlight the sensitivity of ultrafast relaxation and CAS dynamics to the evolving magnetic correlations, providing insight into the interplay between competing magnetic interactions and lattice dynamics in Cr$_{2.76}$Te$_4$.

\end{abstract}
\maketitle

\section*{Introduction}
In itinerant magnets, magnetic order and effective exchange interactions are closely linked to the electronic band structure. Lattice perturbations can therefore modify the magnetic state by altering the band dispersion and orbital hybridization~\cite{DJ_Kim_Physics_reports_1988,kubler2021theory, moriya1991theory}. Consequently, even subtle lattice distortions can modify the electronic states near the Fermi level, renormalize the exchange interactions, and thereby alter the balance between competing magnetic interactions~\cite{marques2025emergent}. Ultrafast photoexcitation drives the coupled electronic, magnetic, and lattice degrees of freedom out of equilibrium and can lead to coherent strain, enabling the investigation of the magnetoelastic response across distinct magnetic states~\cite{GdTiO3_lovingerMagnetoelasticCouplingCoherent2020a,Anjan,FGT,CGT_Spin_Phonon_Coupling,BiFeO3_lejmanMagnetoelasticMagnetoelectricCouplings2019,MnSi_kalinInfluenceMagnetovolumeEffect2024,ogawaPhotodriveMagneticBubbles2015}.
\par
Chromium tellurides (Cr$_{1-\delta}$Te) represent a prototypical family of itinerant magnets in which Cr vacancies control the competition between ferromagnetic (FM) double-exchange and antiferromagnetic (AFM) direct Cr--Cr exchange interactions~\cite{Cr1.22TTe2_hossainEvidenceMagnetoelasticCoupling2025,Cr1.45Te2,CrSBrTransientmagnetoelasticcoupling,2Dmagnetictransitionmetal,Competingmagneticphase,Purwar_topological_Hall}. The resulting competition gives rise to distinct FM and AFM magnetic components, together with pronounced changes in magnetic anisotropy and electronic structure~\cite{Cr0.62Te8,Cr1.2Te2,Cr0.87Te,Cr1.45Te2,Cr1-deltaTe,Cr2Te3,Cr5Te,Cr5Te8,Cr7Te8,CrTe3,CrTe3Theoretical,CrTephase,CrTeSpintronics,purwarExperimentalComputationalInsights2024,purwarSn$_006$Cr$_3$Te$_4$SkyrmionSuperconductor2024,purwar,zhangHighCurieTemperature2019a,Purwar_magnetocrystalline}. In addition to tunable magnetism, Cr$_{1-\delta}$Te compounds host nontrivial topological electronic states, including Weyl fermions~\cite{Bose2025}, as well as large anomalous Hall responses, topological Hall signals, and complex spin textures~\cite{Zhang2023,purwar}.

Recent neutron-diffraction measurements and first-principles calculations~\cite{competionmagneticphase} on Cr$_{3+\delta}$Te$_4$ have revealed spontaneous magnetostriction of opposite-signs at the FM and AFM ordering transitions, demonstrating that the magnetoelastic response depends on the magnetic state. In Cr$_{2.76}$Te$_4$, FM order sets in below $T{_\mathrm{C}}\approx310$\,K, while an additional AFM-like component develops below $T{_\mathrm{N}}\approx50$\,K within the ferromagnetically ordered state. The material also exhibits strong magnetic anisotropy~\cite{purwar}. The composition-dependent competition between FM and AFM exchange interactions thus provides a useful setting for investigating how changes in magnetic correlations are reflected in lattice dynamics.

In Cr$_{2.76}$Te$_4$, a topological Hall contribution has been attributed to noncoplanar spin configurations arising from the interplay between competing magnetic interactions and strong magnetocrystalline anisotropy [31], suggesting the presence of finite real-space Berry curvature. Related topological magnetic textures have also been reported in other members of the chromium telluride family. Bloch-type magnetic skyrmions have been directly imaged in self-intercalated Cr$_{1.53}$Te$_2$, where they can be retained at zero field following field cooling~\cite{Zhang2023}. Néel-type skyrmions have also been reported in the non-centrosymmetric compound CrTe$_{1.38}$~\cite{Pradhan2024}. More recently, spontaneous zero-field skyrmions have been directly observed in centrosymmetric boron-doped CrTe~\cite{Jena2026}. These observations highlight the diversity of magnetic configurations and topological textures in chromium tellurides and raise interesting questions about how competing magnetic interactions, magnetic anisotropy, and noncollinear spin configurations influence magnetoelastic coupling. Understanding how photoexcitation perturbs the coupled spin and lattice degrees of freedom may therefore provide insight into the nonequilibrium response of these magnetic systems.

In this context, ultrafast optical pump–probe studies of magnetic materials have demonstrated that coherent acoustic strain (CAS) is sensitive to magnetic ordering and magnetoelastic coupling, with exchange-striction providing a mechanism through which magnetic correlations influence the lattice response~\cite{Anjan,GdTiO3_lovingerMagnetoelasticCouplingCoherent2020a,FGT,Matias,GaMnAs_Strain_driven_magnetization,Ni_Magnetoacoustic,MnSi_kalinInfluenceMagnetovolumeEffect2024,CrSBrTransientmagnetoelasticcoupling}. However, the optical response and ultrafast dynamics of Cr$_{2.76}$Te$_4$ have not yet been investigated. Consequently, the evolution of CAS with the underlying magnetic state, and whether it can reveal changes associated with competing magnetic interactions, remain open questions.

In this work, we investigate ultrafast relaxation and CAS dynamics in the itinerant magnet Cr$_{2.76}$Te$_4$ using nondegenerate optical pump--probe spectroscopy over a broad temperature range and at different excitation fluences. Photoexcitation at $3.14\,\mathrm{eV}$ excites interband transitions involving electronic states with Cr-$3d$ and Te-$5p$ character~\cite{Shimada1996}, thereby driving the system out of equilibrium and potentially modifying its magnetic correlations (see Fig.~\ref{fig:1}(c)). The ensuing dynamics are monitored through transient reflectivity at $1.57\,\mathrm{eV}$, which probes changes in the optical response associated with the relaxation of the excited electronic system and the coupled lattice dynamics. By examining the temperature and fluence dependence of the transient reflectivity, we explore how the electronic relaxation and CAS dynamics evolve across the distinct magnetic regimes of Cr$_{2.76}$Te$_4$.

The time-resolved response reveals a clear temperature-dependence of the relaxation dynamics (see Fig.~\ref{fig:1}(d)). In the low-temperature regime (T\,$\lesssim$\,80\,K), the transient decay is well described by two dominant components ($\tau_1 \approx 0.5$--$0.8\,\mathrm{ps}$, $\tau_2 \approx 7 \,\mathrm{ps}$), which evolve into three distinct relaxation channels ($\tau_1 \approx 1.0$--$1.5\,\mathrm{ps}$, $\tau_2 \approx 10$--$18\,\mathrm{ps}$, and $\tau_3 \approx 100$--$450\,\mathrm{ps}$) at elevated temperatures (T\,$>$\,80\,K). The fastest component is consistent with rapid electronic relaxation involving electron--phonon coupling and potentially spin-dependent scattering, while the intermediate component may reflect spin--lattice energy relaxation. The emergence of the slow component, together with its pronounced enhancement near $T_\mathrm{C}$, suggests an additional slow relaxation process potentially associated with magnetic fluctuations. These temperature-dependent timescales highlight the interplay between electronic, lattice, and magnetic dynamics in Cr$_{2.76}$Te$_4$.

Superimposed on the electronic background of the transient reflectivity appear oscillatory components. These oscillations are indicative of CAS dynamics that are sensitive to the magnetic state (see Fig.~\ref{fig:1}(d)). As the sample is heated from 7\,K across the low-temperature AFM-like transition, the high-frequency component (HFC) of the oscillations softens from $\sim20$ to $\sim12$\,GHz and decreases in amplitude, whereas the low-frequency component (LFC) hardens from $\sim2$ to $\sim4$~GHz and gains spectral intensity near $T_\mathrm{N}$ (see Fig.~\ref{fig:4}(d)). Furthermore, increasing excitation fluence produces a pronounced redshift of the coherent oscillations in the low-temperature regime associated with the AFM-like transition, with the effect persisting up to $\sim80$\,K, whereas the frequency response remains largely unchanged in the higher-temperature FM regime. These findings suggest that the CAS response is sensitive to the character and evolution of competing magnetic correlations, rather than simply to the presence of long-range FM order.

\section{Methods}

\begin{figure*}[htbp]
  \centering
  \includegraphics[width=1\linewidth]{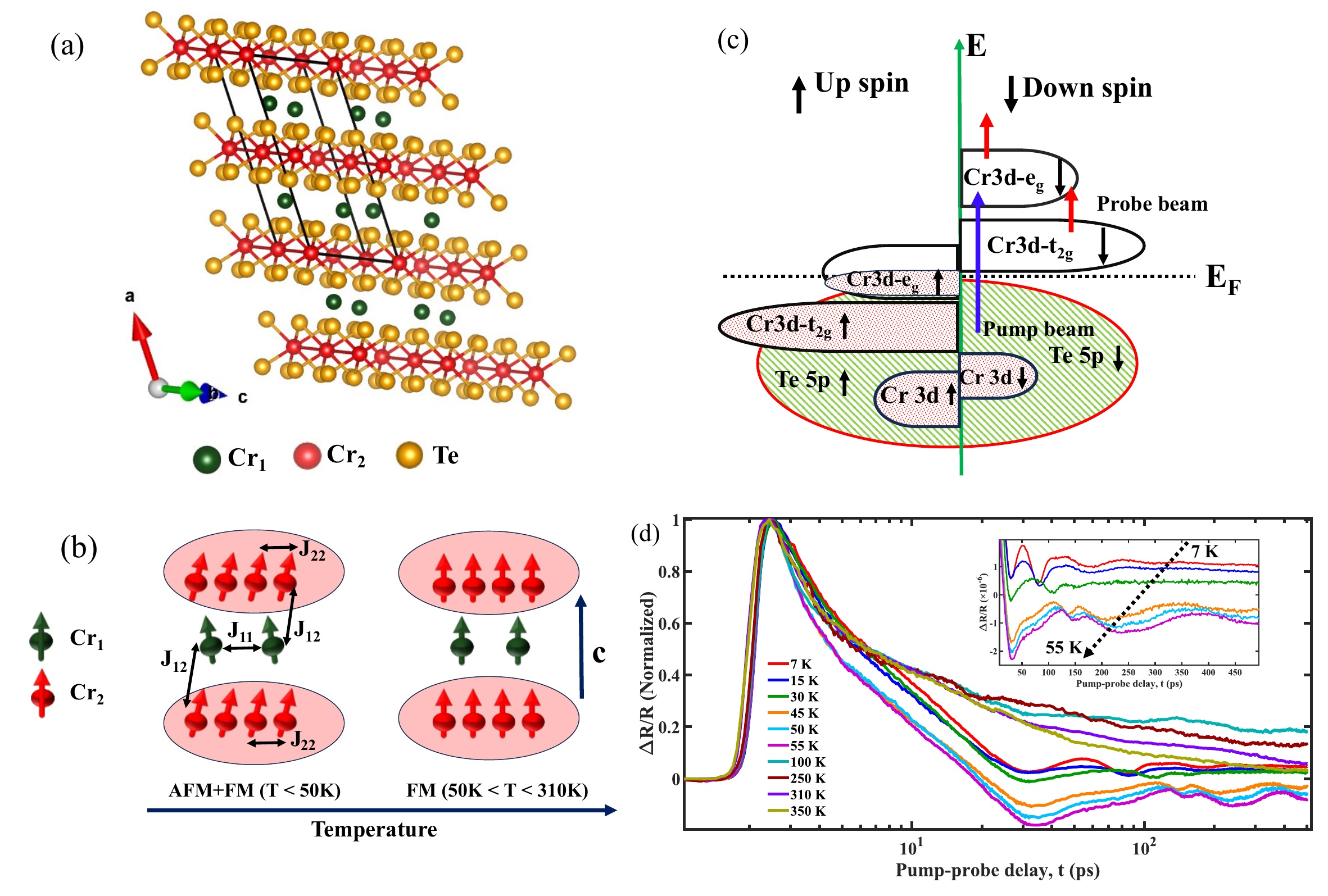}
  
  \caption{ (a) Three-dimensional views of the monoclinic Cr$_{2.76}$Te$_4$ crystal structure along the $a$, $b$, and $c$ axes. Intercalated  Cr$_{1}$ atoms (green spheres) occupy the van der Waals gaps between adjacent CrTe$_{2}$ layers, while Cr$_2$ atoms within the CrTe$_{2}$ layers are shown as red spheres.
(b) Schematic representation of the temperature-dependent spin configurations of the $\mathrm{Cr}$ moments and the associated competing exchange interactions. Below $T_{\mathrm{N}}$ neighboring $\mathrm{Cr}$ moments exhibit a canted AFM-like configuration involving competing $\mathrm{Cr}_{1}-\mathrm{Cr}_{1}$ ($J_{11}$), $\mathrm{Cr}_{2}-\mathrm{Cr}_{2}$ ($J_{22}$), and $\mathrm{Cr}_{1}-\mathrm{Cr}_{2}$ ($J_{12}$) exchange interactions. Above $T_{\mathrm{N}}$, in the range $50$\,K $< T < 310$\,K, the Cr moments are predominantly ferromagnetically aligned.
(c) Simplified electronic structure depicting the charge-transfer excitation induced by the 395\,nm pump pulse from Te $5p$ to Cr $3d$--$e_g$ orbitals; the resulting pump-induced modifications are probed at 790\,nm. 
(d) Pump-induced transient reflectivity signal displaying the generation of a CAS and distinct features associated with the magnetic phase transition, plotted on a logarithmic time scale for clarity. The time axis is shifted by 1.5 ps to avoid the undefined logarithm at zero delay.}
  \label{fig:1}
\end{figure*}

Single crystals of Cr$_{2.76}$Te$_4$ were synthesized using chemical vapor transport (CVT) reported in Ref.~\cite{purwar} (see Supplemental Material (SM) Sec.~S1). The compound crystallizes in a monoclinic layered structure derived from CrTe$_2$, in which CrTe$_2$ sheets are stacked along the $c$-axis and separated by van der Waals gaps, as illustrated in Fig.~\ref{fig:1}(a). A distinctive feature of this system is the presence of excess intercalated Cr atoms (Cr$_1$) occupying the van der Waals gaps in addition to the Cr (Cr$_2$) atoms within the CrTe$_2$ layers ~\cite{purwar}. The coexistence of these inequivalent Cr sites introduces competing exchange interactions between interlayer and intralayer magnetic moments, substantially modifying the electronic and magnetic properties of the system~\cite{purwar, Cr0.62Te8,Cr1.45Te2,Cr1.2Te2,Cr2Te3,Cr5Te,Cr0.87Te,Cr7Te8,CrTe3,CrTe3Theoretical,Intercalationeffect,Cr1-deltaTe}.

The photoinduced response was measured using femtosecond time-resolved reflectivity spectroscopy in a non-degenerate pump--probe configuration, with a laser amplifier operating at a repetition rate of 250\,kHz (experimental details are provided in the SM, Sec.~S2). The sample temperature was varied from 7 to 350\,K, while the pump and probe fluences were kept fixed at 155 and 10\,\(\mu\mathrm{J\,cm^{-2}}\), respectively.

\section{Results and Discussion}

Fig.~\ref{fig:1}(d) shows the normalized transient reflectivity, $\Delta R/R$, of Cr$_{2.76}$Te$_4$ measured between 7 and 350\,K. The pump–probe delay is plotted on a logarithmic scale to display the temporal response over the broad measurement window. At all temperatures, the signal exhibits a rapid positive rise following photoexcitation, reaching its maximum before undergoing a subsequent relaxation. While the initial response remains broadly similar across the temperature range, the relaxation profiles exhibit a pronounced temperature dependence. At low temperatures (7–30\,K), the transient response relaxes towards its baseline within approximately 30 ps. Around 45–55\,K, a distinct negative dip develops following the initial decay. Upon further warming, this negative feature disappears gradually, and the transient response remains predominantly positive at intermediate and higher temperatures (100–350\,K), with a long-delay response that varies across the temperature range. The temperature dependence of the initial reflectivity amplitude, $\Delta R/R|_{t=0}$, also reveals distinct features near the onset of canted AFM order at $T_{\mathrm{N}}$ and FM order at $T_{\mathrm{C}}$ (see SM Fig.~S4), consistent with the magnetic ordering temperatures reported by Purwar et al.~\cite{purwar}.

A closer inspection of the long-delay response, shown in the linear-scale inset of Fig.~\ref{fig:1}(d), reveals an oscillatory modulation superimposed on the relaxation background. These oscillations are most pronounced and well resolved at low temperatures, particularly between 7 and 30\,K. With increasing temperature, the oscillatory waveform becomes progressively damped and less regular in the 30–50\,K range. Upon further warming above 50\,K, the oscillatory features become strongly suppressed and are no longer clearly discernible. Notably, this suppression occurs well below $T_{\mathrm{C}}$, indicating that the pronounced oscillatory response is associated with the low-temperature magnetic regime rather than merely the presence of long-range ferromagnetic order. The contrasting temperature dependence of the relaxation background and oscillatory response is examined separately in the following subsections.

\subsection{Temperature-dependent relaxation dynamics}

\begin{figure*}[htbp]
\centering
\includegraphics[width=1\linewidth]{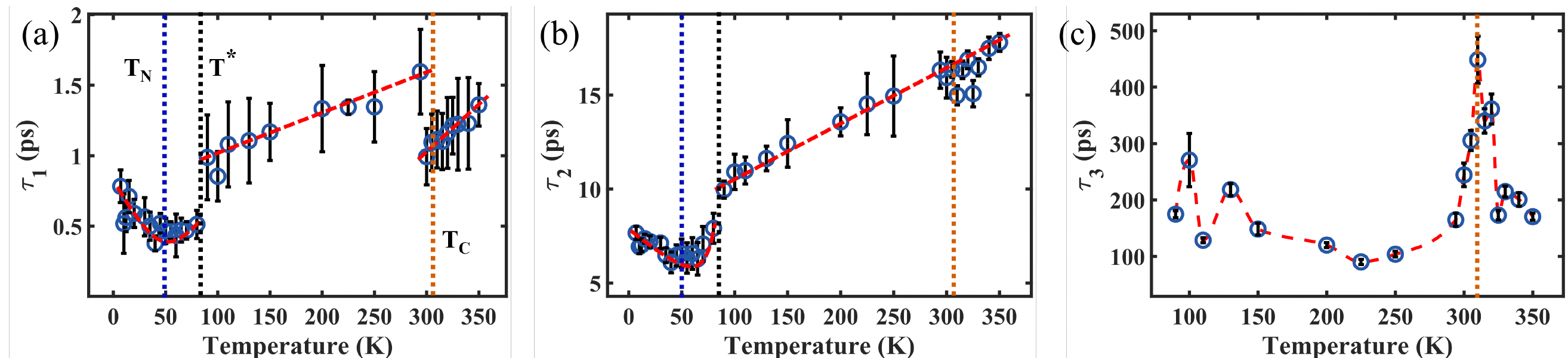}
\caption{Temperature dependence of the characteristic relaxation times extracted from multiexponential fits to the transient reflectivity: (a) fast component $\tau_1$, (b) intermediate component $\tau_2$, and (c) slow component $\tau_3$. The blue and orange vertical dotted lines indicate the additional AFM-like transition within the FM background at $T_{\mathrm N}\approx50$\,K and the FM--PM transition at $T_{\mathrm C}\approx310$\,K, respectively. The black dotted line marks the characteristic temperature $T^*\approx80$\,K, above which the slow component $\tau_3$ becomes resolvable. Both $\tau_1$ and $\tau_2$ exhibit minima around $T_{\mathrm N}$, followed by an increase on warming, with a pronounced upturn around $T^*$. The slow component $\tau_3$ exhibits a pronounced maximum near $T_{\mathrm C}$. Red dashed lines serve as guides to the eye.}
\label{fig:2}
\end{figure*}

To quantitatively resolve the electronic relaxation dynamics, the nonoscillatory transient background of $\Delta R/R$ was fitted using multiexponential decay functions (solid lines in Figs.~\ref{fig:4}(a) and \ref{fig:4}(b)) of the form
\begin{equation}
\frac{\Delta R}{R}(t)=A_0+\sum_{i=1}^{N}A_i e^{-t/\tau_i}~,
\label{fit}
\end{equation}
where $A_i$ and $\tau_i$ are the amplitude and characteristic relaxation time of the $i$-th decay component, respectively, and $A_0$ is a constant offset within the experimental time window. For $T\lesssim 80$\,K, the relaxation dynamics are adequately described by a bi-exponential function ($N=2$ in eq.\eqref{fit}). On the other hand, an additional slower component can be resolved above $T\sim 80$\,K, requiring a tri-exponential description ($N=3$ in eq.\eqref{fit}). The extracted relaxation timescales, summarized in Fig.~\ref{fig:2}, exhibit distinct temperature dependences across the magnetic transition regime of Cr$_{2.76}$Te$_4$. Since the exponential components represent phenomenological contributions to the transient reflectivity, their microscopic origins cannot be uniquely identified from the fitting procedure alone. Nevertheless, their temperature dependence following the photoexcitation provides insight into the interplay of the coupled electronic, lattice, and magnetic responses. Details of the fitting procedure are provided in Sec.~S8 of the SM.

\par\noindent
\textbf{(i) Fast component ($\tau_1\sim0.4$--$1.5$ ps):}

The fastest relaxation timescale, $\tau_1$, characterizes the initial recovery of the photoinduced reflectivity and likely involves carrier cooling and energy transfer to the coupled lattice and spin subsystems. As shown in Fig.~\ref{fig:2}(a), $\tau_1$ decreases from $\sim$ 0.8\,ps at 7\,K to a minimum of $\sim$ 0.4--0.5\,ps around 50--70\,K. Upon further warming, it increases sharply above $\sim 80$\,K, followed by a more gradual increase towards $\sim 1.5$\,ps near 300\,K. We identify this characteristic temperature range around 80\,K as $T^*$, marking the onset of the pronounced increase in $\tau_1$. Above $T_{\mathrm C}$, $\tau_1$ exhibits relatively weak temperature dependence, with values varying approximately between 1.0--1.4\,ps.

The increase in $\tau_1$ upon cooling below its minimum around 50–70\,K suggests sensitivity of the fast relaxation response to changes in the magnetic configuration. In particular, the emergence of an additional AFM-like component and spin canting within the FM background may modify spin-dependent scattering and energy-transfer processes. Magnetic contributions to the heat capacity can also influence energy equilibration, as discussed for Ni in Ref.~\cite{Wang2010}. Although the present measurements do not allow these contributions to be disentangled, the nonmonotonic temperature dependence of $\tau_1$ suggests that the initial relaxation response is influenced by the evolving magnetic state of Cr$_{2.76}$Te$_4$.

\par\noindent
\textbf{(ii) Intermediate component ($\tau_2\sim6$--$18$ ps):}

The intermediate component, $\tau_2$, exhibits a nonmonotonic temperature dependence (Fig.~\ref{fig:2}(b)): it decreases from $\sim7.5$\,ps at 7\,K to a minimum of $\sim6$~ps around 50--70\,K, followed by a pronounced upturn above $T^*$. $\tau_{2}$ then increases progressively, reaching $\sim17$--18\,ps at 350\,K. The minimum in $\tau_2$ near $T_{\mathrm N}$ and the subsequent increase across $T^*$ suggest that the intermediate relaxation is influenced by temperature-dependent changes in the magnetic state and the associated spin–lattice energy exchange.
Such a coupling between magnetic exchange interactions and lattice degrees of freedom has also been demonstrated in the correlated itinerant ferromagnet Sr$_4$Ru$_3$O$_{10}$~\cite{marques2025emergent}.

\par\noindent
The upturn in $\tau_2$ around $T^*$ coincides with the pronounced change in the CAS response across the same temperature range (see Fig.~\ref{fig:2}(b), \ref{fig:4}(c) and \ref{fig:4}(d)), suggesting a possible connection to a spin–lattice relaxation mechanism. This interpretation is further supported by the comparison of $\tau_2$ with the estimated magnetic contribution obtained from $-dM^2/dT$ (see SM Fig.~S11), which highlights a corresponding feature near the low-temperature magnetic transition. Previous studies of the van der Waals ferromagnet $\mathrm{Cr}_2\mathrm{Ge}_2\mathrm{Te}_6$ have demonstrated that spin ordering can mediate the coupling between photoexcited carriers and coherent phonons, thereby providing an additional pathway for hot-carrier relaxation~\cite{CGT_Spin_Phonon_Coupling}. Although the microscopic relaxation pathways may differ, these findings emphasize the role of magnetic correlations in modifying the coupling between electronic and lattice dynamics. In $\mathrm{Cr}_{2.76}\mathrm{Te}_4$, the AFM-like transition below 50 K and the reported reorientation and fluctuations of magnetic moments between 50 and 150\,K provide further context for the observed temperature dependence of $\tau_2$ ~\cite{purwar}. Taken together, these observations suggest that $\tau_2$ reflects magnetic-state-dependent spin–lattice energy equilibration, rather than a simple temperature-dependent carrier relaxation process.

\begin{figure}[htbp]
\centering
\includegraphics[width=0.6\linewidth]{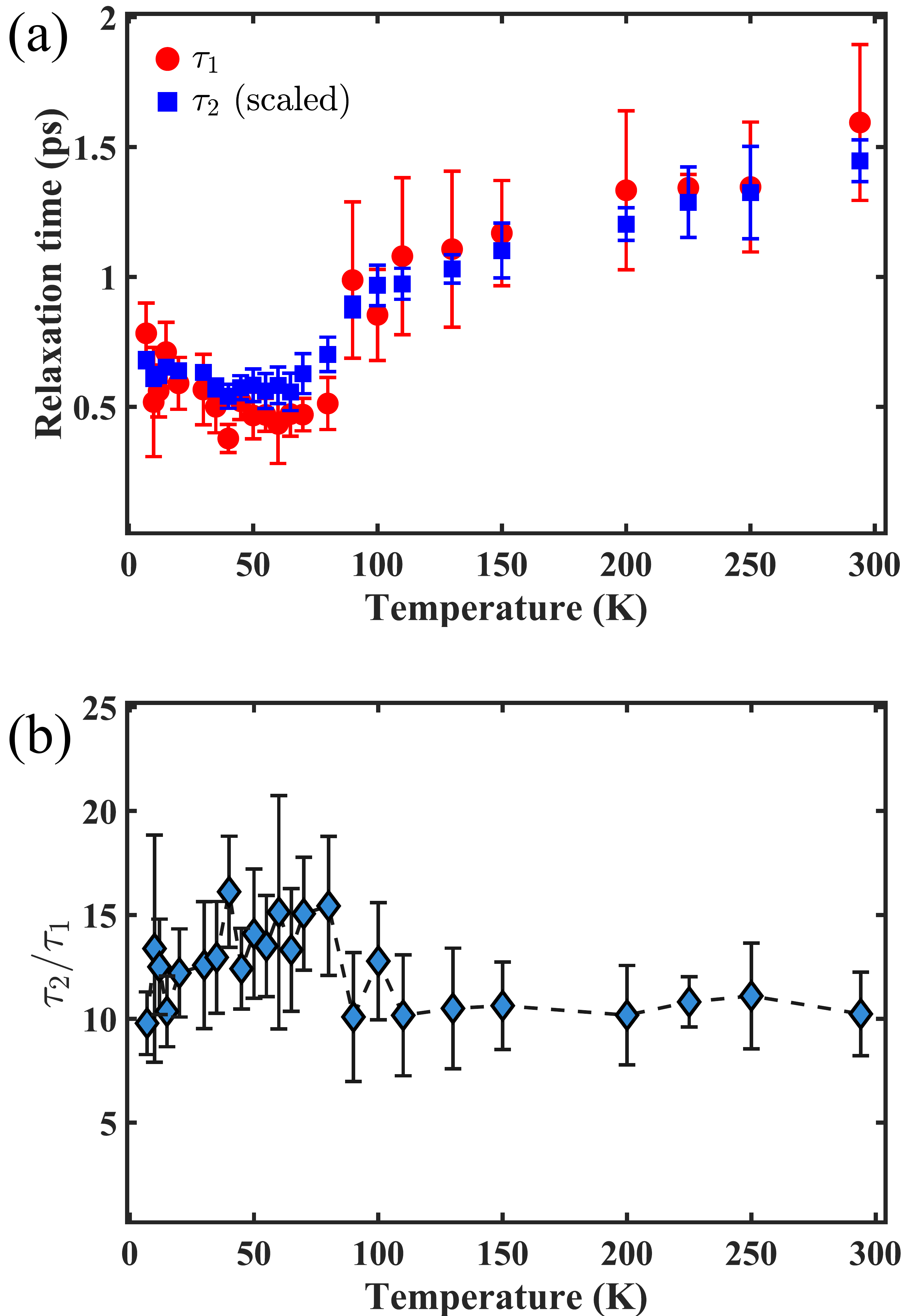}
\caption{(a) Comparison of the relaxation times $\tau_1$ and $\tau_2$, where $\tau_2$ is scaled by a constant factor for direct comparison with $\tau_1$. Error bars represent the uncertainties obtained from the fitting procedure. (b) Ratio of the relaxation times, $\tau_2/\tau_1$, as a function of temperature. The error bars represent the propagated uncertainties calculated using the individual uncertainties in $\tau_1$ and $\tau_2$.}
\label{fig:3}
\end{figure}

An interesting feature emerging from the relaxation dynamics is the close correspondence between the temperature dependences of the two characteristic timescales, $\tau_1$ and $\tau_2$ (see Fig.~\ref{fig:3}(a)). As shown in Fig.~\ref{fig:3}(a), the two timescales exhibit closely correlated temperature variations, quantified by a Pearson correlation coefficient of \(r_p=0.98\). Furthermore, their ratio, \(\tau_2/\tau_1\), remains approximately constant ($\sim 10$) over the temperature range of $80$\,K $<T< 310$\,K (Fig.~\ref{fig:3}(b)). Interestingly, $\tau_{2}/\tau_{1}$ undergoes a nonmonotonic evolution in the temperature range $10$\,K $<T< 80$\,K (Fig.~\ref{fig:3}(b)), first rising to approximately $16$ around $40$\,K and then falling to approximately $10$  around $10$\,K. It is intriguing to note that the overall behaviour of $\tau_{2}/\tau_{1}$ mirrors that of $\tau_{1}$ and $\tau_{2}$ over the entire temperature range (as discussed above, Figs.\ref{fig:2}(a) and (b)).

This nearly proportional temperature dependence suggests that the two relaxation channels, although characterized by distinct timescales, may be influenced by a common temperature-dependent underlying process. Given the itinerant nature of the electronic states in Cr$_{2.76}$Te$_4$, this correspondence may reflect the role of itinerant carriers in mediating the coupling between electronic, spin, and lattice degrees of freedom. Thus, while \(\tau_1\) predominantly captures the electronic relaxation, \(\tau_2\) may reflect the slower spin–lattice energy equilibration mediated by the itinerant carriers. Elucidating whether this scaling arises from a common relaxation mechanism or from coupled yet distinct processes remains an important open question that is the subject of ongoing investigations.

\par\noindent
\textbf{(iii) Slow component ($\tau_3\sim90$--$450$ ps):}

Above $T^*$, an additional slow component, $\tau_3$, is resolved in the transient reflectivity (Fig.~\ref{fig:2}(c)). 
Similar to the faster relaxation components, $\tau_{1}$ and $\tau_{2}$, the slow component $\tau_{3}$ also exhibits a nonmonotonic temperature dependence, although its characteristic change occurs over a different temperature range. In particular, $\tau_{3}$ initially decreases from around 300\,ps at around 100\,K to 90\,ps around 250\,K. It then increases sharply on approaching the FM–PM transition, reaching a maximum of 450\,ps near $T_{\mathrm C}$. Above \(T_{\mathrm{C}}\), \(\tau_3\) decreases to approximately 170--210 ps at the highest measured temperatures. The pronounced enhancement of \(\tau_3\) near \(T_{\mathrm{C}}\) suggests a slowing down of the relaxation dynamics associated with the recovery of magnetic correlations following photoexcitation, potentially reflecting enhanced magnetic fluctuations near the transition. Similar enhancements of slow relaxation times near magnetic transitions have been reported in other magnetic systems, including the itinerant ferromagnet Fe\(_3\)GeTe\(_2\)~\cite{FGT} and the van der Waals antiferromagnet NiPS$_3$~\cite{Sahu2026}. The temperature dependence of \(\tau_3\) also tracks the pronounced feature in \(-dM^2/dT\) near \(T_{\mathrm{C}}\) (see SM Fig.~S11), supporting a connection between the slow relaxation dynamics and the magnetic correlations. We therefore associate \(\tau_3\) primarily with the recovery of magnetic correlations, distinct from the spin--lattice energy equilibration captured by \(\tau_2\). Below \(T^*\), this component is no longer independently resolved, which likely reflects either an overlap with other relaxation processes or a reduced optical contribution.

\subsection{Temperature-dependent CAS dynamics}

\begin{figure*}[htbp]
  \centering
  \includegraphics[width=\linewidth]{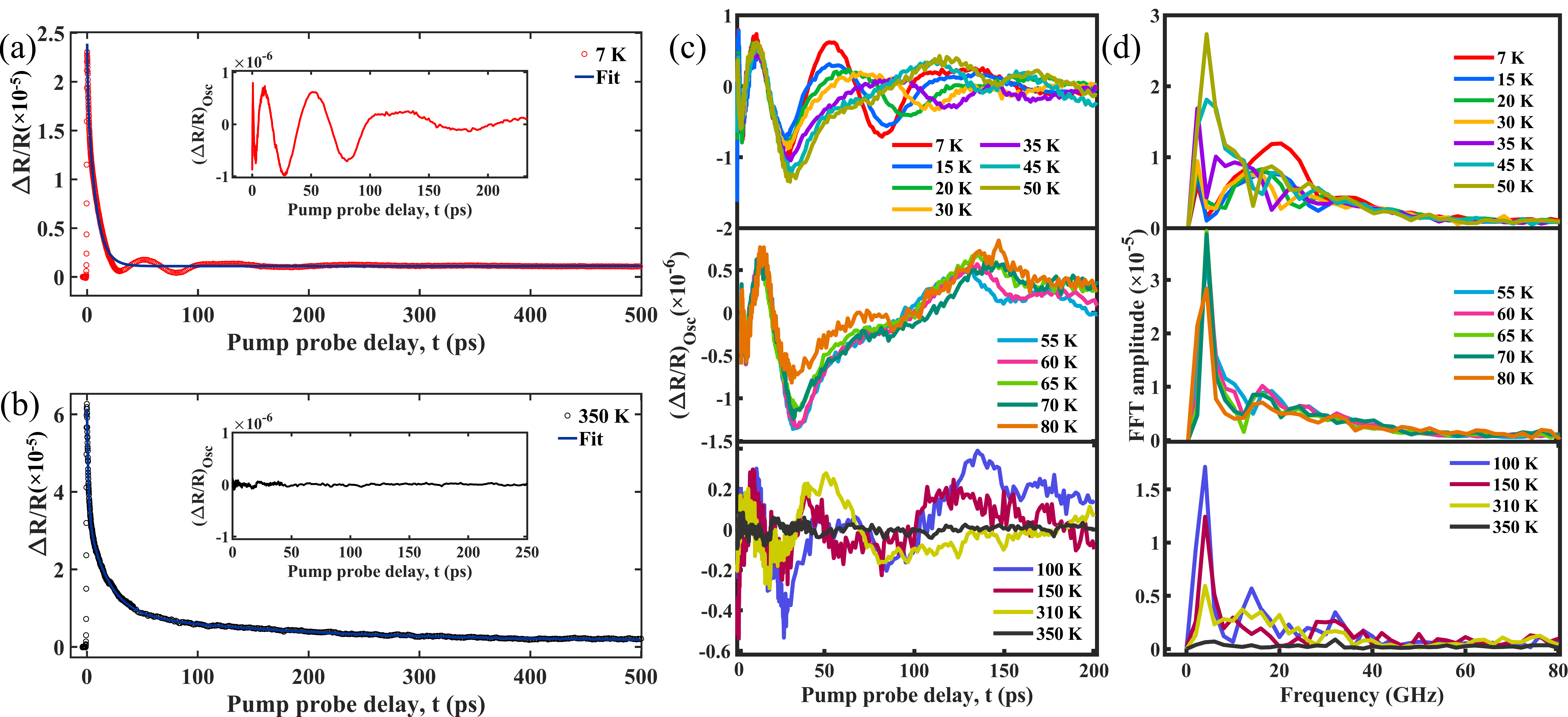}
  \caption{(a) Photoinduced differential reflectivity signal $\Delta R/R$ of Cr$_{2.76}$Te$_{4}$ at 7\,K (red circles), measured up to 500\,ps pump--probe delay, together with a fit to Eq.~(1) using a biexponential relaxation model (blue solid line). 
(b) At 350\,K, the experimental data (grey circles) are well fitted by a tri-exponential model (blue solid line). In both panels, the insets show the CAS extracted after subtraction of the fitted backgrounds. 
(c) Temperature variation of the extracted time-domain CAS across different regimes: 7--50\,K (top, AFM-like), 55--80\,K (middle, FM and fluctuating), and 100--350\,K (bottom, FM--PM). 
(d) Fast Fourier transforms (FFT) spectra of (c) showing temperature-dependent softening and hardening of the CAS pulse. A weak LFC becomes prominent near the AFM-like transition ($\sim$50\,K), accompanied by suppression of HFC.}
  \label{fig:4}
\end{figure*}

The extracted CAS response exhibits a systematic temperature variation, characterized by pronounced chirping and concomitant changes in oscillation amplitude and frequency (Fig.~\ref{fig:4}(c)). To resolve the characteristic frequency components, the CAS signal was further analyzed using a fast Fourier transform (FFT) (Fig.~\ref{fig:4}(d)). At 7\,K, the FFT spectrum reveals two distinct frequency components centered at $\sim$2\,GHz (LFC) and $\sim$20\,GHz (HFC). The HFC dominates the spectrum with substantially larger spectral intensity, whereas the LFC has comparatively lower spectral intensity. As the temperature is raised from 7\,K toward $T_{\mathrm{N}}$ (i.e., near the AFM-like transition reported in Ref.~\cite{purwar}), the LFC hardens from $\sim$2 to $\sim$4\,GHz, accompanied by a pronounced enhancement in spectral intensity, with $I_{\mathrm{LFC}}(50\,\mathrm{K})/I_{\mathrm{LFC}}(7\,\mathrm{K})\approx4.5$. In contrast, the HFC softens from $\sim$20\,GHz at 7\,K to $\sim$12\,GHz at 50\,K, and its spectral intensity decreases to approximately 75\% of its 7\,K value, $I_{\mathrm{HFC}}(50\,\mathrm{K})/I_{\mathrm{HFC}}(7\,\mathrm{K})\approx0.75$. The HFC is progressively suppressed above this low-temperature transition and becomes barely discernible above $\sim$80\,K, whereas the LFC persists into the higher-temperature FM regime, with gradually decreasing intensity, and remains observable up to $\sim$310\,K. Both components are strongly suppressed at 350\,K. The opposing frequency shifts and contrasting spectral-intensity changes around $T_{\mathrm{N}}$ coincide with the transition, suggesting that the two CAS modes respond differently to the evolving magnetic correlations.

The temperature-dependent renormalisations of the CAS frequencies reflect changes in the acoustic response of the material. In a Brillouin scattering geometry, the measured frequency is given by \(f(T) = 2n_{\mathrm{opt}}(T)v(T)\cos\theta/\lambda_{\mathrm{probe}}\)~\cite{Sound_velocity1,Sound_velocity2}, where \(n_{\mathrm{opt}}\), \(v\), and \(\theta\) are the optical refractive index, acoustic velocity, and probe incident angle, respectively. Here, \(v(T)=\sqrt{C_{\mathrm{eff}}(T)/\rho(T)}\), with \(C_{\mathrm{eff}}\) denoting the effective elastic modulus associated with the acoustic propagation direction and polarization, and \(\rho\) the mass density. The refractive index at the probe wavelength was estimated to be \(n_{\mathrm{opt}}\approx 2.1\) from the optical reflectivity data of Cr\(_3\)Te\(_4\)~\cite{Sato1988}. Using a probe incident angle of \(\theta=15^\circ\) and \(\lambda_{\mathrm{probe}}=790\,\mathrm{nm}\), the HFC frequency of approximately \(20\,\mathrm{GHz}\) at 7\,K corresponds to an acoustic velocity of \(v\approx 3.9\,\mathrm{km/s}\). As an independent comparison, the longitudinal sound velocity can be estimated within an isotropic elastic-medium approximation using \(v=\sqrt{3B(1-\nu)/[\rho(1+\nu)]}\)~\cite{Thomsen1986}. Here, \(B\), \(\nu\), and \(\rho\) denote the bulk modulus, Poisson ratio, and mass density, respectively. Using the reported bulk modulus of NiAs-type CrTe (\(B=43.8\,\mathrm{GPa}\))~\cite{ETO200116}, the Poisson ratio of the related chromium telluride Cr\(_2\)Ge\(_2\)Te\(_6\) (\(\nu=0.22\))~\cite{siskins2022}, and the crystallographic density of Cr\(_{2.76}\)Te\(_4\) (\(\rho=6.30\,\mathrm{g\,cm^{-3}}\))~\cite{purwar}, we obtain \(v\approx 3.65\,\mathrm{km/s}\). The close correspondence between these values provides a consistency check for the experimentally extracted acoustic velocity.

A useful way to separate their common contributions is to compare the two CAS components. Since both are detected using the same 790 nm probe in an identical optical geometry, the refractive-index contribution cancels in their frequency ratio, giving $\frac{f_{\mathrm{LFC}}(T)}{f_{\mathrm{HFC}}(T)}=\frac{v_{\mathrm{LFC}}(T)}{v_{\mathrm{HFC}}(T)}$. Within the effective elastic-wave description, the common mass-density contribution also cancels, so that this ratio reflects the relative effective elastic response of the two components. Experimentally, the frequency ratio increases from approximately 0.10 at 7\,K to 0.33 at 50\,K, corresponding to an enhancement by a factor of about 3.3. Since both components are detected using the same probe wavelength and optical geometry, a common temperature-dependent change in the refractive index cannot account for this pronounced change in their frequency ratio. The contrasting frequency evolution therefore indicates a mode-dependent change in the acoustic response. A magnetoelastic coupling may contribute to this behaviour, i.e., through the influence of evolving magnetic correlations on the acoustic response via strain-dependent exchange interactions.
\par
The presence of multiple competing exchange pathways in related Cr tellurides provides further motivation for considering such a magnetoelastic response. In self-intercalated Cr$_{1+\delta}$Te$_2$, first-principles calculations have identified intra-sublattice exchange interactions $J_{11}$ and $J_{22}$, together with an inter-sublattice exchange pathway $J_{12}$ (Fig.~\ref{fig:1}(b)), with competing contributions from these interactions~\cite{Fujisawa}. Although these calculations do not establish the corresponding exchange pathways in Cr$_{2.76}$Te$_4$, they illustrate how distinct Cr--Cr interactions can contribute differently to the magnetic state in related compounds. The propagating acoustic strain in Cr$_{2.76}$Te$_4$ can transiently modify interatomic distances and bond geometry, thereby perturbing the underlying exchange interactions~\cite{GdTiO3_lovingerMagnetoelasticCouplingCoherent2020a}. The contrasting changes in frequency and spectral intensity of the HFC and LFC may therefore be associated with their different sensitivities to magnetic correlations and the resulting magnetoelastic response.

\par
To understand the observed CAS dynamics in relation to the underlying magnetic state, we develop a phenomenological model based on the strain dependence of the magnetic free energy.
Similar phenomenological models, incorporating the dependence of exchange interactions on lattice distortions through modifications of interatomic distances, orbital overlap and bond geometry, have been developed in various magnetoelastic and spin--phonon coupled systems~\cite{Anjan,lee2012,Softening_Bystretching,marques2025emergent,Meskine,SS}.

Thus, we propose that the free-energy density for the lattice degrees of freedom (coupled to magnetic order $\alpha = $ (FM, AFM)) can be written as~\cite{lee2012,Anjan} $F(\varepsilon_{\alpha})=\frac{1}{2}(C_{0\alpha}-{\mathcal N_{\alpha}}\frac{\partial^2J_{\alpha}}{\partial\varepsilon_{\alpha}^2}\left\langle\mathbf S_i\cdot\mathbf S_j\right\rangle_{\alpha})\varepsilon_{\alpha}^{2}$, where $\varepsilon_{\alpha}$ is the incremental lattice strain (measured relative to its value at equilibrium), C$_{0\alpha}$ is the bare elastic modulus and $\mathcal N_{\alpha}$ denotes the number density of exchange bonds 
associated with the $\alpha$-th exchange pathway characterized by the exchange interaction J$_{\alpha}$. Within the approximation that the spin correlations remain fixed upon taking the strain derivative, the magnetic contribution to the elastic modulus is $\Delta C_{\mathrm{mag}}(T)=-\sum_{\alpha}\mathcal N_{\alpha}\frac{\partial^2J_{\alpha}}{\partial\varepsilon_{\alpha}^2}\left\langle\mathbf S_i\cdot\mathbf S_j\right\rangle_{\alpha}$ (see SM Sec. S7 for a detailed discussion). This expression illustrates how changes in magnetic correlations can modify the elastic response through a magnetoelastic coupling. The resulting contribution can then influence the acoustic velocities and, consequently, the measured CAS frequencies.

Within this phenomenological model, the spin--spin correlations provide a link between the magnetic configuration and the magnetoelastic response. Within a semiclassical description, for neighboring spins with a relative angle $\theta_\alpha$, we obtain $\left\langle\mathbf S_i\cdot\mathbf S_j\right\rangle_\alpha\simeq S_iS_j\cos\theta_\alpha$~\cite{Matias}. Thus, the spin correlation along a given exchange pathway depends on both the local moment magnitudes and their relative orientation. The spin correlation is positive for FM-like correlations, whereas it is negative for AFM-like correlations. Further, in a canted spin configuration, the correlation takes an intermediate value determined by the relative spin orientation. As evident from the expression for $\Delta C_{\mathrm{mag}}$, the sign and magnitude of the contribution from each exchange pathway depend on the product of the spin correlation ($\left\langle\mathbf S_i\cdot\mathbf S_j\right\rangle_\alpha$) and the corresponding strain curvature of the exchange interaction ($\partial^2J_\alpha/\partial\varepsilon^2$). Consequently, for a given sign of the exchange-strain curvature, FM-like and AFM-like correlations contribute with opposite signs to the magnetoelastic modification of the elastic response, i.e., while one CAS mode softens, the other hardens. We argue that this reveals the origin of the observed transfer of spectral weight from the LFC to the HFC as temperature is lowered. 

\par
To further quantify the temperature dependence of the photoinduced CAS response, we consider the sum $A_{\mathrm{P_1+P_2}}=P_1+P_2$, where $P_1$ and $P_2$ denote the positive maximum and negative minimum of the strain-pulse signal, respectively (see SM Fig.~S9(a)). As shown in SM Fig.~S9(b), $A_{\mathrm{P_1+P_2}}$ becomes increasingly negative on approaching $T_\mathrm{N}\sim50$\,K, reaching a minimum near the transition. Upon further warming, it rapidly approaches zero and varies more weakly throughout the FM regime. This pronounced variation, together with the contrasting temperature dependence of the HFC and LFC, highlights the strong sensitivity of the photoinduced acoustic response to the magnetic state.

The evolution of the canted magnetic configuration below $T_\mathrm{N}$ may influence the photoinduced strain response through several complementary magnetoelastic mechanisms. First, photoexcitation-induced changes in the spin correlations can modify the magnetic contribution to the lattice stress through the strain dependence of the exchange interactions. The coexistence of FM and AFM-like correlations may alter the relative contributions of competing exchange pathways, potentially changing the net photoinduced magnetic stress. Second, the same evolution of spin correlations can modify the effective elastic response through the magnetic contribution to the elastic modulus, thereby influencing the acoustic velocities and the propagation of the strain pulse. In addition, the contrasting temperature dependence of the HFC and LFC, with the suppression of the HFC and enhancement of the LFC near $T_\mathrm{N}$, suggests a redistribution of the acoustic response between different frequency components as the magnetic configuration evolves. These effects may collectively contribute to the pronounced temperature dependence of the strain-pulse waveform observed near $T_\mathrm{N}$. The low-temperature lattice contraction reported for Cr$_{2.76}$Te$_4$ may also modify the underlying exchange pathways and their strain dependence~\cite{purwarExperimentalComputationalInsights2024}.

The complex magnetic behaviour of Cr$_{2.76}$Te$_4$ is also interesting in the context of topological magnetic textures reported in chromium tellurides. In Cr$_{2.76}$Te$_4$, the topological Hall contribution has been attributed to noncoplanar spin configurations and the associated real-space Berry curvature~\cite{purwar}. Direct imaging studies in related compounds have further established the formation of Bloch- and Néel-type skyrmions in chromium tellurides. Bloch-type skyrmions have been imaged in self-intercalated Cr$_{1.53}$Te$_2$, where they can be retained at zero field following field cooling~\cite{Zhang2023}, while Néel-type skyrmions have been reported in the non-centrosymmetric compound CrTe$_{1.38}$~\cite{Pradhan2024}. More recently, spontaneous zero-field skyrmions have been directly observed in centrosymmetric boron-doped CrTe~\cite{Jena2026}. These observations point to the possibility of rich noncollinear magnetic correlations in this material family. Although the present measurements do not establish the presence of skyrmions or identify a specific magnetic texture in Cr$_{2.76}$Te$_4$, they raise the interesting possibility that changes in the underlying spin correlations may contribute to the pronounced temperature dependence of the magnetoelastic response observed here.

\subsection{Fluence-dependent dynamics}

Finally, in order to examine how the magnetic state influences the photoinduced lattice response, fluence-dependent measurements were performed at 7 and 294\,K, corresponding to the low-temperature AFM-like canted state and the FM state, respectively (see SM Fig.~S6). The comparison reveals distinct fluence-dependent responses in the two magnetic regimes.

\begin{figure}[htbp]
  \centering
  \includegraphics[width=\linewidth]{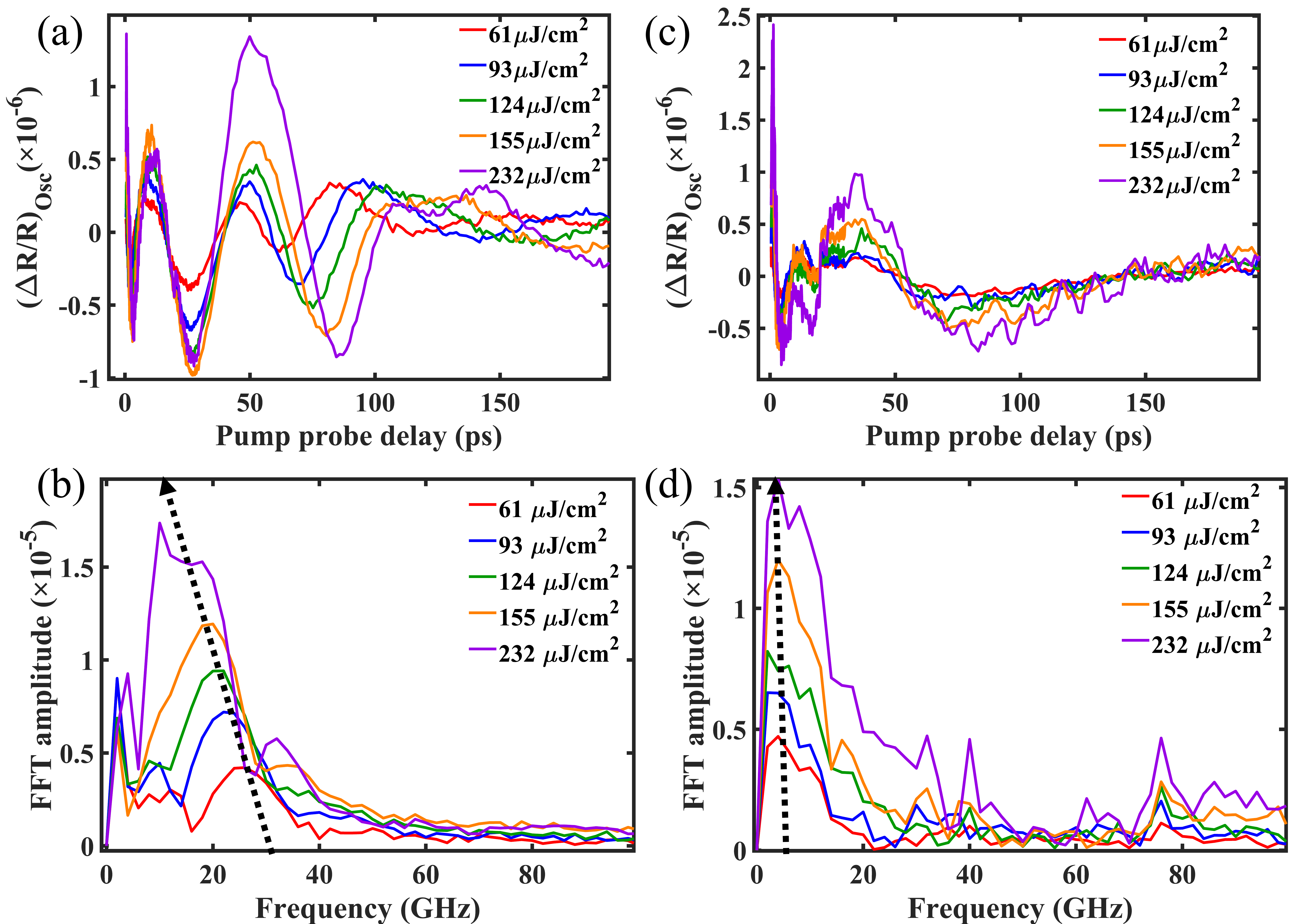}
  \caption{(a,c) Time-domain CAS pulses extracted at (a) 7\,K and (c) 294\,K for pump fluences ranging from 61 to 232\,$\mu$J/cm$^2$. (b,d) Corresponding FFT spectra, showing (b) a progressive redshift in the CAS frequency with increasing pump fluence at 7\,K and (d) a nearly fluence-independent frequency at 294\,K. The blue dotted lines indicate the respective frequency trends.}
  \label{fig:5}
\end{figure}

At 7\,K, pronounced CAS oscillations persist throughout the investigated fluence range (Fig.~\ref{fig:5}(a)). With increasing pump fluence, the oscillation amplitude increases systematically, accompanied by a redshift of the characteristic frequency that indicates a fluence-induced softening of the CAS response (Fig.~\ref{fig:5}(b)). The fluence dependence is also reflected in the extrema of the CAS pulse: $A_{\mathrm{P_1+P_2}}$ remains negative and becomes increasingly negative with increasing fluence (SM Fig.~S10(a)). These changes suggest that the photoinduced strain response is strongly dependent on excitation density in the low-temperature magnetic state, potentially reflecting modifications of the magnetoelastic response in the presence of competing FM-like and AFM-like correlations. Although photoinduced heating and changes in the optical response may also contribute to these observations, the estimated temperature rise at a representative fluence of $232\,\mu\mathrm{J}/\mathrm{cm}^{2}$ is approximately 14.23\,K (SM Sec.~S6).

In contrast, at 294\,K, the CAS pulse amplitude increases with pump fluence, whereas its characteristic frequency remains nearly unchanged (Fig.~\ref{fig:5}(d)). The corresponding pulse extrema, $A_{\mathrm{P_1+P_2}}$, remain positive and increase with fluence (SM Fig.~S10(b)), opposite to the negative values observed at 7\,K. The differences, in both the frequency response and the sign of the pulse extrema, highlight the distinct excitation-induced strain profiles in the two magnetic regimes. Furthermore, the estimated temperature rise at a fluence of $232\,\mu\mathrm{J}/\mathrm{cm}^{2}$ is approximately 0.40\,K (SM Sec.~S6), suggesting that laser-induced heating has a negligible influence on the measured frequency at 294\,K.

\section{Conclusion}

In summary, we have investigated the ultrafast electronic and lattice dynamics of the itinerant magnet Cr$_{2.76}$Te$_4$ using time-resolved reflectivity with 395\,nm excitation and 790\,nm probing wavelengths. The transient reflectivity reveals distinct relaxation dynamics across the low-temperature magnetic regime and the FM--PM transition. The intermediate relaxation time exhibits a pronounced upturn around $T^*\sim80$\,K, while an additional slow component becomes resolvable above this temperature and is strongly enhanced near $T_{\mathrm{C}}$. These observations highlight the sensitivity of the photoinduced relaxation dynamics to the evolving magnetic state.

The CAS response exhibits pronounced temperature- and fluence-dependent changes, including contrasting hardening and softening of its frequency components across the low-temperature magnetic regime. The distinct fluence dependence at 7\,K and 294\,K further demonstrates that the acoustic response is strongly influenced by the underlying magnetic state. These observations, together with the temperature-dependent relaxation dynamics, point to an important interplay between magnetic correlations, carrier relaxation, and CAS, consistent with significant magnetoelastic coupling in Cr$_{2.76}$Te$_4$.
Our results thus establish CAS as a sensitive probe of the interplay between magnetic and lattice degrees of freedom in this material, and provide insight into their coupled nonequilibrium dynamics.

\begin{acknowledgments}
The authors thank the Ministry of Education (MoE), Government of India, for funding and IISER Kolkata for the infrastructural support to carry out the research. The authors acknowledge Poulami Ghosh for assistance during the experiments. The authors thank Prof. Chiranjib Mitra for providing the cryostat for the experiments. S.S. acknowledges University Grants Commission (UGC); A.C. acknowledges Council of Scientific and Industrial Research (CSIR). S.T. thanks the Science and Engineering Research Board (SERB) and Anusandhan National Research Foundation (ANRF), India, for the financial support through Grant Nos. CRG/2023/00748 and ANRF/ARG/2025/007085/PS, respectively. S.L. and N.K. thank ANRF, Govt. of India for funding through Research Grant, ANRF/ARG/2025/004414/PS.
\end{acknowledgments}

\FloatBarrier

\putbib[Refs]
\end{bibunit}

\clearpage

\begin{center}
    {\LARGE\bf Supplemental Material}
\end{center}

\begin{bibunit}[apsrev4-2]

\input{SM_ArXiv}

\putbib[SM_Refs]
\end{bibunit}

\end{document}

%% file: SM_ArXiv.tex

\setcounter{section}{0}
\setcounter{figure}{0}
\setcounter{table}{0}
\setcounter{equation}{0}

\renewcommand{\thesection}{S\arabic{section}}
\renewcommand{\thesubsection}{S\arabic{section}.\arabic{subsection}}
\renewcommand{\thesubsubsection}{S\arabic{section}.\arabic{subsection}.\arabic{subsubsection}}

\renewcommand{\thefigure}{S\arabic{figure}}
\renewcommand{\thetable}{S\arabic{table}}
\renewcommand{\theequation}{S\arabic{equation}}

\section{Sample Characterization}

\subsection{\texorpdfstring{Cr$_{2.76}$Te$_4$ Crystals: Structural, Magnetic, and Transport Properties}{Cr2.76Te4 Crystals: Structural, Magnetic, and Transport Properties}}

Single crystals of Cr$_{2.76}$Te$_4$ used in this study were grown by the chemical vapor transport (CVT) method, following established procedures reported in the literature~\cite{purwar}. The crystal structure, stoichiometry, and physical properties of Cr$_{2.76}$Te$_4$ have been comprehensively characterized in previous work~\cite{purwar}, where x-ray diffraction confirms a monoclinic structure (space group $C_{2}$/m; see Figs.~1(a) and 1(b) of Ref.~\cite{purwar}), temperature-dependent magnetization measurements establish the magnetic ordering (Fig.~2(a) of Ref.~\cite{purwar}), and longitudinal resistivity measurements demonstrate metallic behavior (Fig.~3(a) of Ref.~\cite{purwar}).

\subsection{\texorpdfstring{Raman spectroscopy of Cr$_{2.76}$Te$_4$}{Raman spectroscopy of Cr2.76Te4}}

\begin{figure}[htbp]
  \centering
  \includegraphics[width=0.65\linewidth]{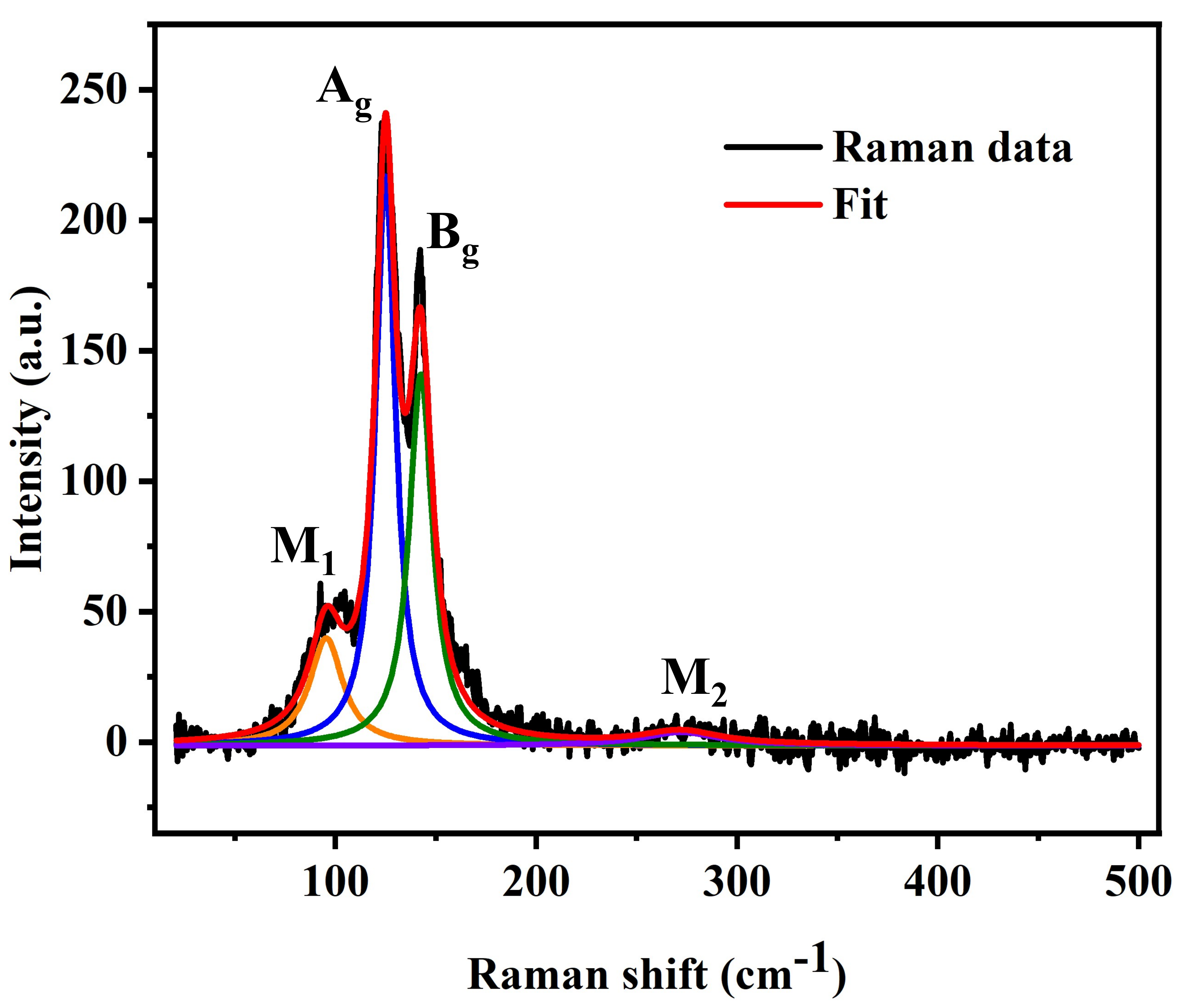}
  \caption{Room-temperature Raman spectrum of bulk Cr$_{2.76}$Te$_4$ (black line) together with the corresponding multi-Lorentzian fit (red line). The prominent resolved Raman-active phonon modes are assigned to the $A_g$ and $B_g$ symmetry representations, while the remaining spectral features are labeled $M_1$ and $M_2$.}
  \label{fig:S1}
\end{figure}

Room-temperature Raman spectroscopy was performed to characterize the Cr$_{2.76}$Te$_4$ single crystals. The measurements were carried out using a Horiba Jobin Yvon HR800 spectrometer with a 488\,nm excitation laser. The scattered signal was collected through a 50$\times$ objective and analyzed using a 600\,grooves/mm diffraction grating. The resulting Raman spectrum is shown in Fig.~\ref{fig:S1}.

The Raman spectrum was fitted using multiple Lorentzian functions, resolving four spectral features centered at $95.3\pm 0.4$, $124.8\pm0.1$, $142.4\pm0.1$, and $271.8\pm4.5$ cm$^{-1}$, consistent with previous reports~\cite{Raman_ref1,Raman_ref2,Raman_ref3}. The corresponding full widths at half maximum (FWHM) for the modes are $20.2\pm1.3$, $12.1\pm0.2$, $14.1\pm0.4$, and $46.9\pm15.4$\,cm$^{-1}$, respectively, as summarized in TS1.

\begin{table}[htbp]
\centering
\renewcommand{\arraystretch}{1.4}
\setlength{\tabcolsep}{12pt}

\begin{tabular}{|c|c|c|c|}
\hline
\textbf{Raman mode} &
\textbf{Wave number (cm$^{-1}$)} &
\textbf{FWHM (cm$^{-1}$)} \\
\hline
$M_1$ & $95.3 \pm 0.4$ & $20.2 \pm 1.3$ \\
$A_g$ & $124.8 \pm 0.1$ & $12.1 \pm 0.2$ \\
$B_g$ & $142.4 \pm 0.1$ & $14.1 \pm 0.4$ \\
$M_2$ & $271.8 \pm 4.5$ & $46.9 \pm 15.4$ \\
\hline
\end{tabular}

\vspace{1em}
\text{TS1.} {Parameters extracted from multi-Lorentzian fitting of the Raman spectrum of Cr$_{2.76}$Te$_4$.}
\label{tab:TS1}
\end{table}

\section{Time-Resolved Pump–Probe Measurement}

\begin{figure}[htbp]
  \centering
  \includegraphics[width=0.8\linewidth]{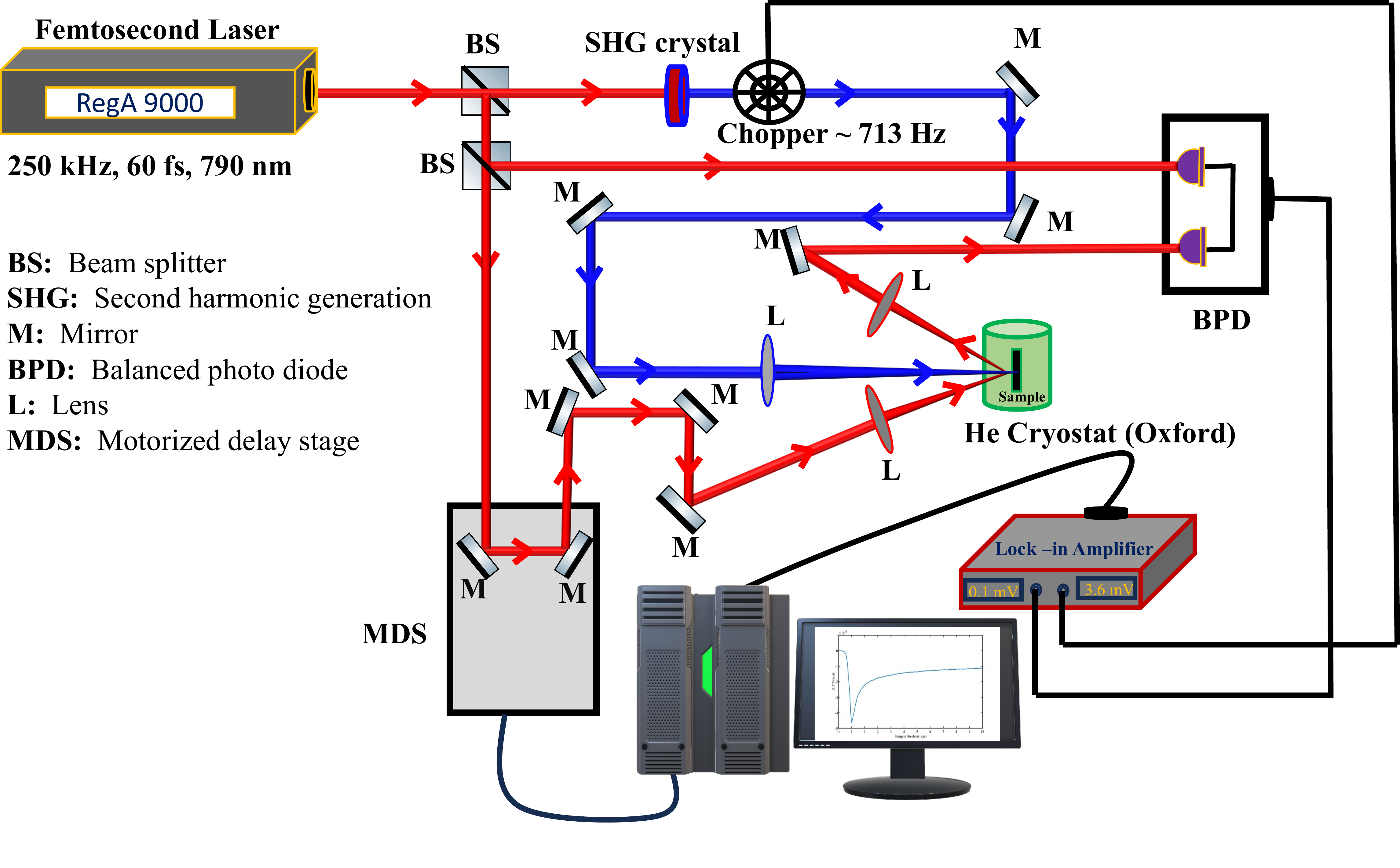}
  \caption{Schematic illustration of the nondegenerate optical pump--probe spectroscopy setup used for transient reflectivity measurements.}
  \label{fig:S2}
\end{figure}

Ultrafast transient reflectivity measurements were carried out using a nondegenerate pump--probe setup in reflection geometry, as schematically illustrated in Fig.~\ref{fig:S2}. The laser source was a regenerative amplifier system (RegA 9050, Coherent Inc.) delivering 60\,fs pulses centered at 790\,nm with a repetition rate of 250 kHz and a pulse energy of approximately 6.4\,$\mu$J. The output beam was divided into pump and probe arms with an intensity ratio of 80:20. The pump arm was frequency-doubled in a type-II \(\beta\)-BaB$_2$O$_4$ (BBO) crystal to generate 395 nm (3.14 eV) pulses, while the fundamental 790\,nm (1.57\,eV) beam in the probe arm was used directly as the probe. A computer-controlled mechanical delay stage in the probe path provided precise adjustment of the pump--probe delay. Both beams were focused onto the same region of the sample surface and aligned to ensure spatial overlap at the measurement spot. The sample was mounted inside a closed-cycle optical cryostat (Oxford OptistatDry BLV), enabling measurements over the temperature range from 7 to 294\,K. For measurements above room temperature, the sample temperature was further increased from 294 to 350\,K using a home-built  heater. The sample was maintained under vacuum throughout all measurements to ensure thermal stability and prevent surface degradation. Pump-induced reflectivity changes ($\Delta R/R$) were monitored using a balanced photodetection scheme. To improve detection sensitivity, the pump beam was modulated by an optical chopper operating at 713\,Hz, and the reflected probe signal was measured using phase-sensitive lock-in detection referenced to the modulation frequency.

At the sample position, the full width at half maximum (FWHM) diameters of the pump and probe beams were approximately 59\,$\mu$m and 54\,$\mu$m, respectively. For excitation-density-dependent measurements, the pump fluence was varied between 31 and 232\,$\mu$J/cm$^{2}$, whereas temperature-dependent measurements were performed at a fixed pump fluence of 155\,$\mu$J/cm$^{2}$. The probe fluence was maintained at 10\,$\mu$J/cm$^{2}$ throughout all measurements.
The temporal resolution of the setup was determined from the pump--probe cross-correlation measured in a type-II BBO crystal. The resulting instrument response function was approximately 120\,fs, corresponding to an effective pulse duration of about 90\,fs when assuming a sech$^2$ temporal pulse profile.

\begin{figure}[htbp]
  \centering
  \includegraphics[width=1\linewidth]{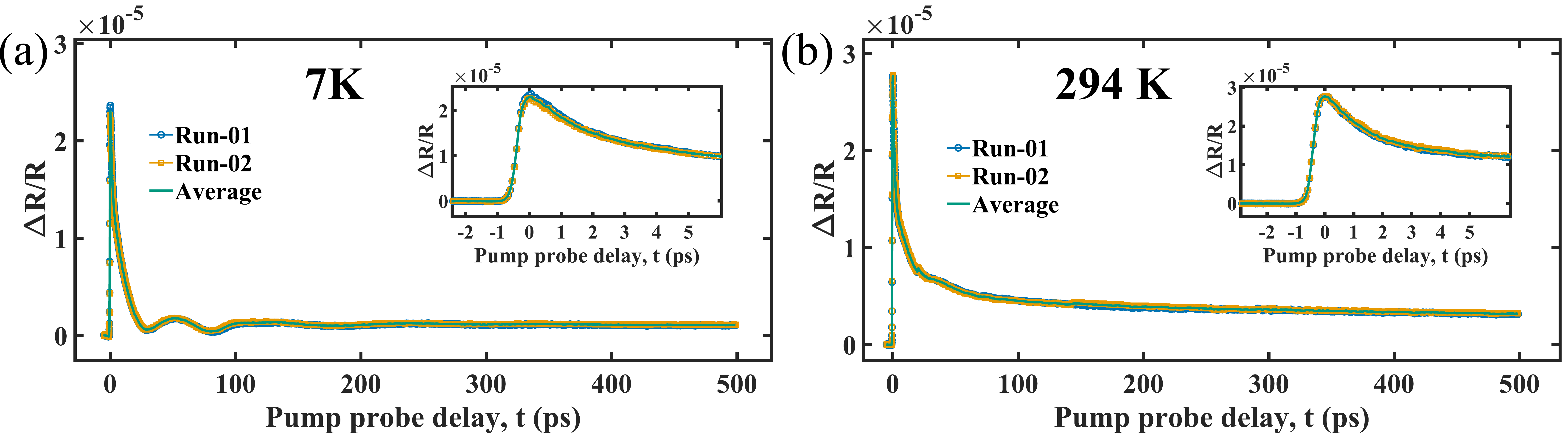}
  \caption{Repeatability of the ultrafast pump--probe transient reflectivity measurements acquired at (a) 7\,K and (b) 294\,K.}
  \label{fig:S3}
\end{figure}

To verify the reproducibility of the measurements, transient reflectivity data were recorded in two independent runs at each and every temperature across 7 to 350\,K (see Fig.~\ref{fig:S3}).

\begin{figure}[htbp]
  \centering
  \includegraphics[width=1\linewidth]{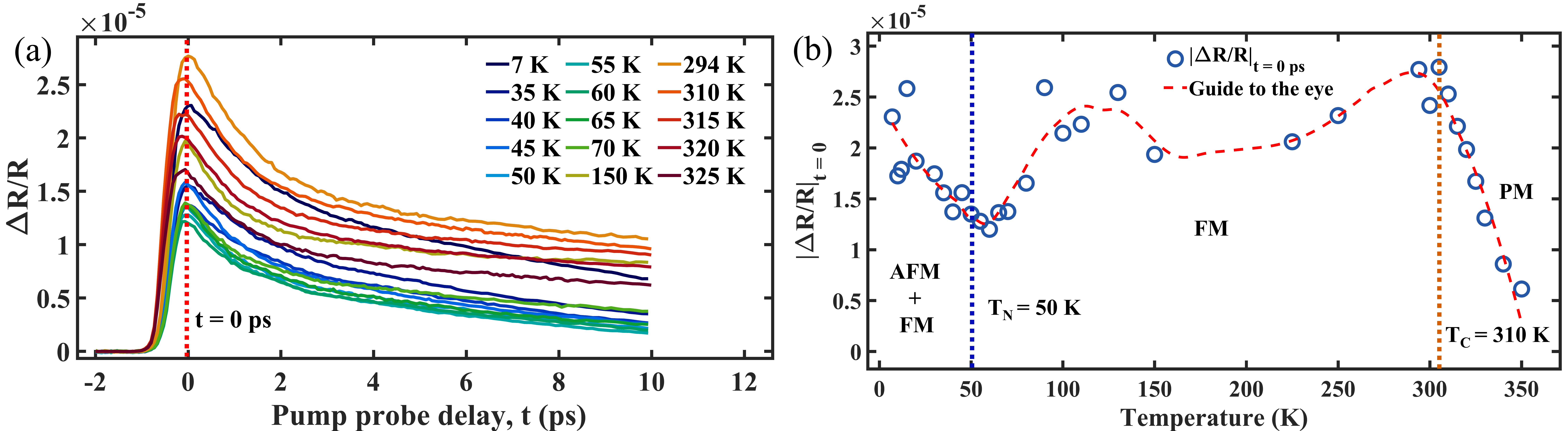}
  \caption{Temperature-dependent transient reflectivity dynamics: (a) \(\Delta R/R\) traces at different temperatures. The red vertical dotted line marks zero time delay. (b) Temperature dependence of the initial amplitude at zero time delay, \(|\Delta R/R|_{t=0}\), showing anomalies near the AFM-like and FM transitions respectively, marked by the blue and orange vertical dotted lines.}
  \label{fig:S4}
\end{figure}

The temperature-dependent evolution of the transient reflectivity is presented in Fig.~\ref{fig:S4}(a), where the initial 10\,ps following photoexcitation are shown to highlight the early-time response. To further examine the temperature dependence of the initial photoinduced response, the peak value of $\Delta R/R$ at zero pump--probe delay was extracted from each trace and plotted as a function of temperature in Fig.~\ref{fig:S4} (b). The resulting temperature dependence exhibits two distinct features: a dip around 50\,K and a peak near 310\,K. These features indicate noticeable changes in the transient reflectivity response in the vicinity of the characteristic magnetic transition temperatures of Cr$_{2.76}$Te$_4$~\cite{purwar}.

\begin{figure}[htbp]
  \centering
  \includegraphics[width=1\linewidth]{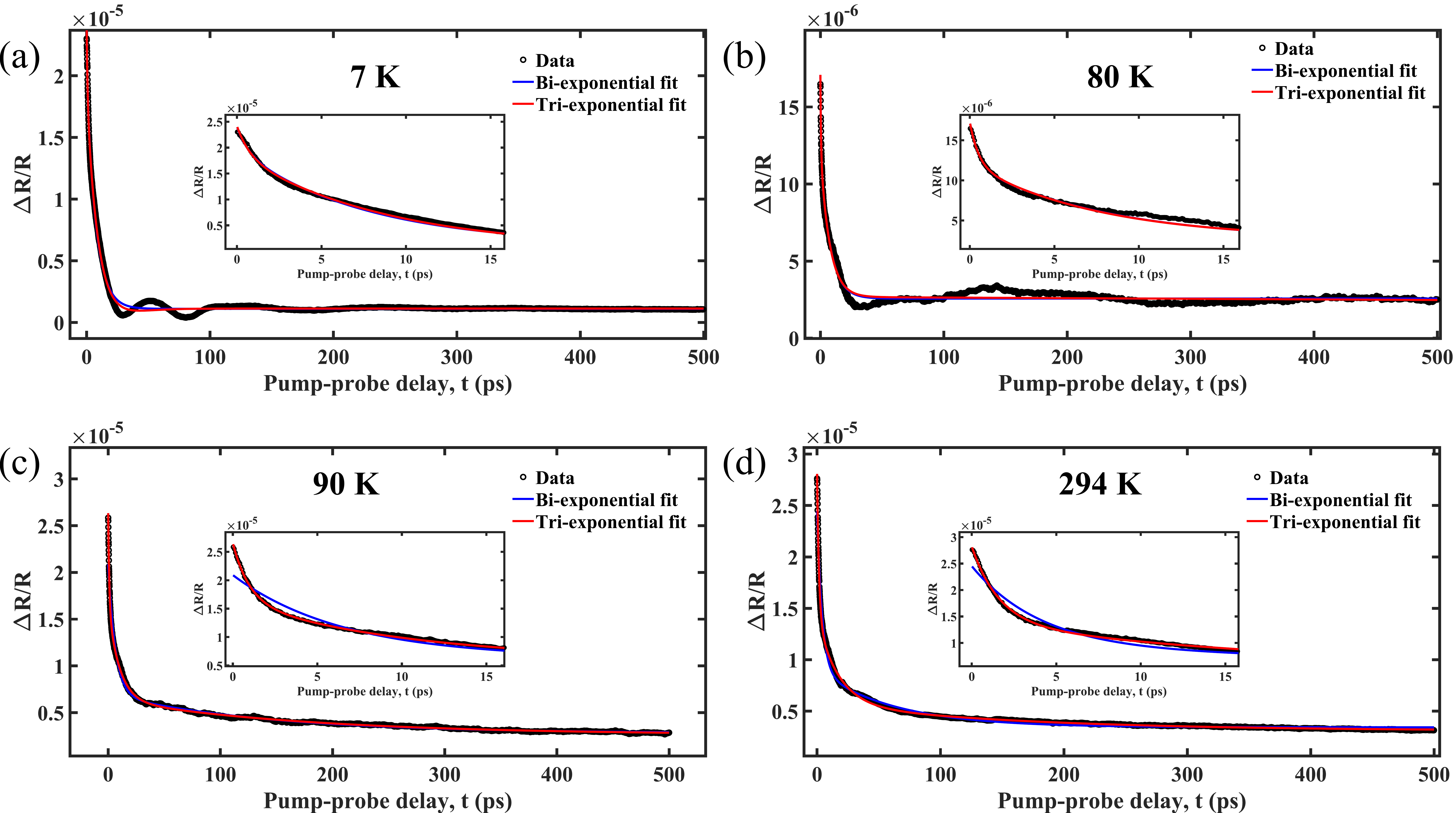}
  \caption{Comparison of bi-exponential and tri-exponential fits to the transient reflectivity ($\Delta R/R$) traces measured at (a) 7\,K, (b) 80\,K, (c) 90\,K, and (d) 294\,K. The experimental data (black) are fitted using bi-exponential (blue) and tri-exponential (red) decay functions to compare the fitting quality. Insets show the first 15\,ps of the transient response above 80\,K, highlighting the improved agreement obtained with the tri-exponential model.}
  \label{fig:S5}
\end{figure}

To examine the relaxation dynamics of the photoinduced response, the nonoscillatory background of the transient reflectivity data was fitted using the multiexponential decay function given by Eq.~(1) in the main text. Fig.~\ref{fig:S5} presents representative fitting results at 7, 80, 90, and 294\,K. Up to 80\,K, a bi-exponential function is enough to fit the data (see Fig.~\ref{fig:S5} where 7\,K and 80\,K data are present).

Above 80\,K, however, the bi-exponential function no longer adequately describes the experimental traces. This is evident from the comparison of the two fitting functions at 90\,K, shown in the inset of Fig.~\ref{fig:S5}(c), where the bi-exponential fit exhibits a noticeable deviation from the measured data. Including a third exponential component improves the agreement considerably, indicating the need for a tri-exponential function to describe the relaxation dynamics in this temperature range. Accordingly, bi-exponential and tri-exponential functions were used to fit the data up to 80\,K and from 90 to 350\,K, respectively.

\begin{figure}[htbp]
  \centering
  \includegraphics[width=1\linewidth]{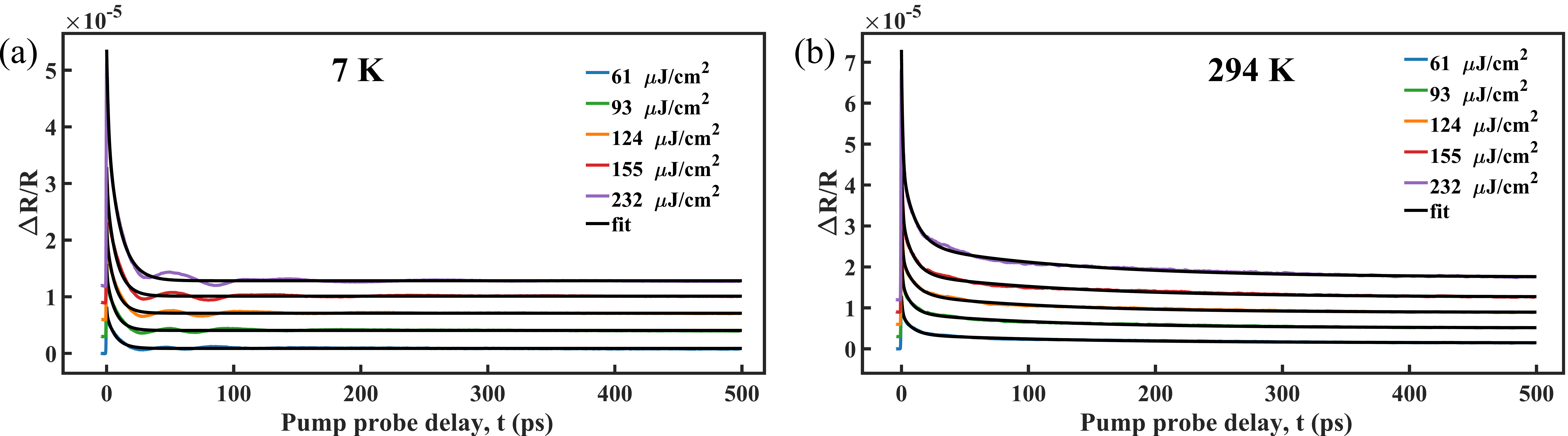}
  \caption{Time-resolved transient reflectivity, \(\Delta R/R\), measured at different pump fluences (61–232 \(\mu\mathrm{J\,cm^{-2}}\)) at (a) 7 K and (b) 294 K. The different coloured traces represent the measured data at individual pump fluences, while the black solid lines indicate fits using Eq. (1) of the main text. The data are vertically offset for clarity.}
  \label{fig:S6}
\end{figure}
In addition to the temperature-dependent measurements, the excitation-density dependence of the transient reflectivity was investigated at 7 and 294\,K. Fig.~\ref{fig:S6} presents the corresponding transient reflectivity traces recorded at different pump fluences, together with their multiexponential fitting results.

\clearpage
\section{Coherent Acoustic Strain-Pulse Dynamics across Competing Magnetic Phases}

\begin{figure}[htbp]
  \centering
  \includegraphics[width=1\linewidth]{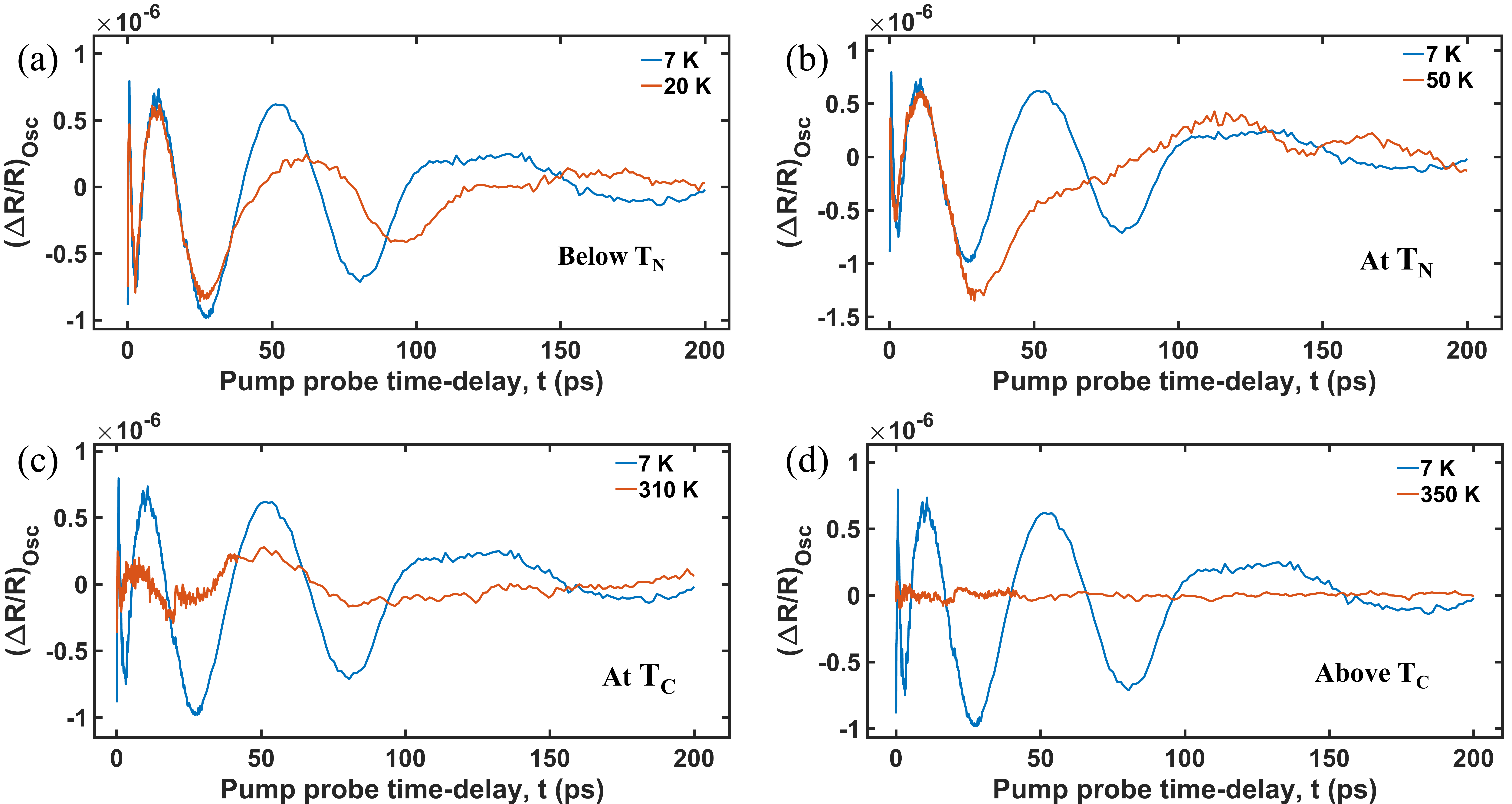}
  \caption{Temperature-dependent changes in the CAS response. (a–d) Comparison of the extracted oscillatory component of the transient reflectivity, $(\Delta R/R)_{\mathrm{oscillation}}$, at 7\,K with that measured at (a) 20\,K, below $T_N$; (b) $T_N$; (c) $T_C$; and (d) 350\,K, above $T_C$. The 7\,K response serves as a common reference to highlight changes in the temporal profile of the coherent oscillations across the distinct magnetic regimes.}
  \label{fig:S7}
\end{figure}

\begin{figure}[htbp]
  \centering
  \includegraphics[width=1\linewidth]{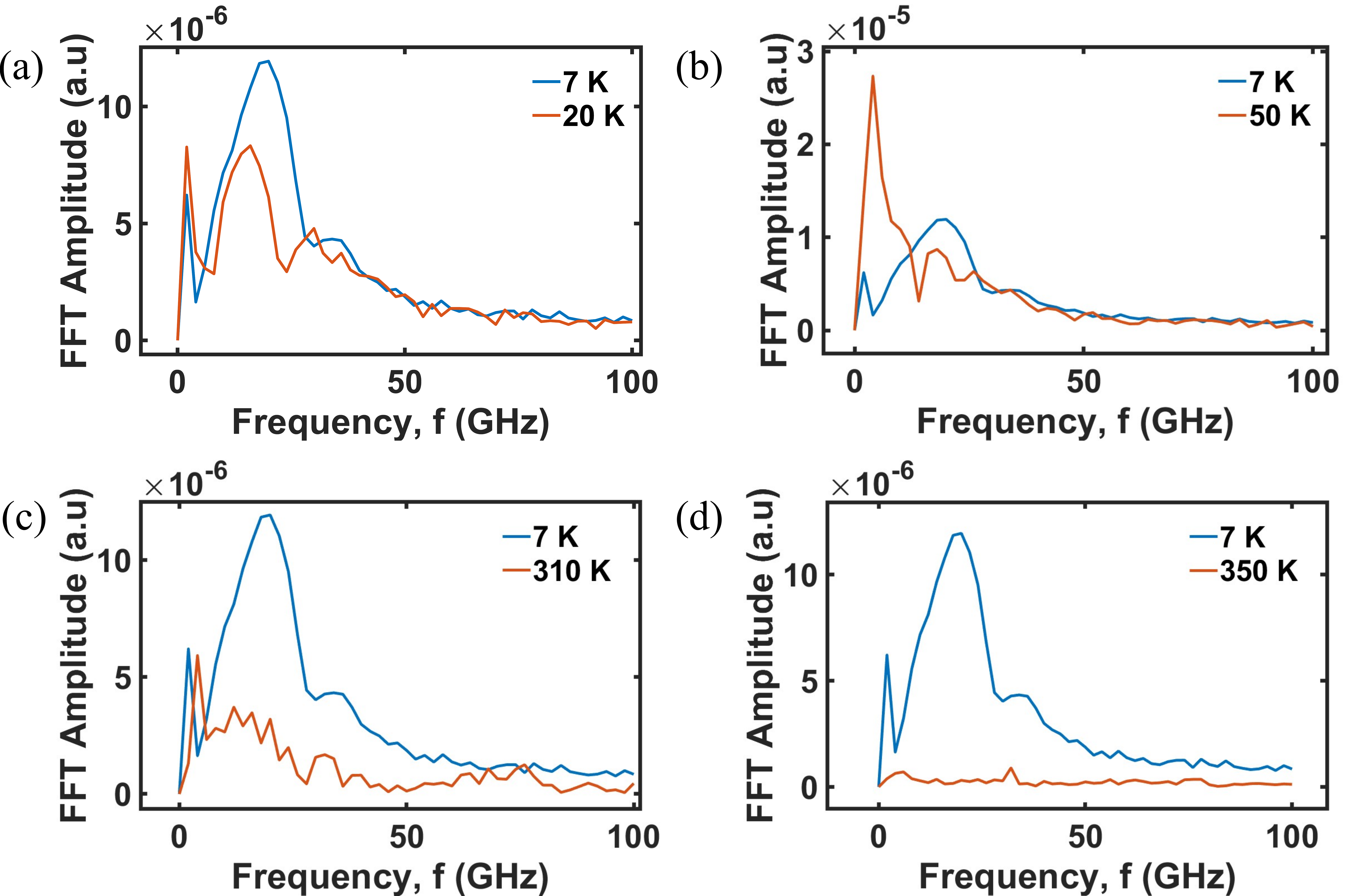}
  \caption{Frequency-domain analysis of the CAS response at selected temperatures. (a–d) Comparison of the fast Fourier transform (FFT) spectra of the extracted oscillatory transient reflectivity, $(\Delta R/R)_{\mathrm{oscillation}}$, at 7\,K with those measured at (a) 20\,K, below $T_N$; (b) $T_N$; (c) $T_C$; and (d) 350\,K, above $T_C$. The spectra reveal temperature-dependent changes in the frequency characteristics of the coherent oscillations across the magnetic regimes.}
  
  \label{fig:S8}
\end{figure}

The temperature-dependent evolution of the CAS oscillations is illustrated in Fig.~\ref{fig:S7} through a comparison of the extracted oscillatory components at selected temperatures, using the 7 K response as a common reference. The comparison highlights changes in the temporal profile of the oscillations across the different magnetic regimes. The corresponding FFT spectra are presented in Fig.~\ref{fig:S8}, providing a frequency-domain representation of the same response and revealing the evolution of its characteristic frequency components with temperature.

\begin{figure}[htbp]
  \centering
  \includegraphics[width=1\linewidth]{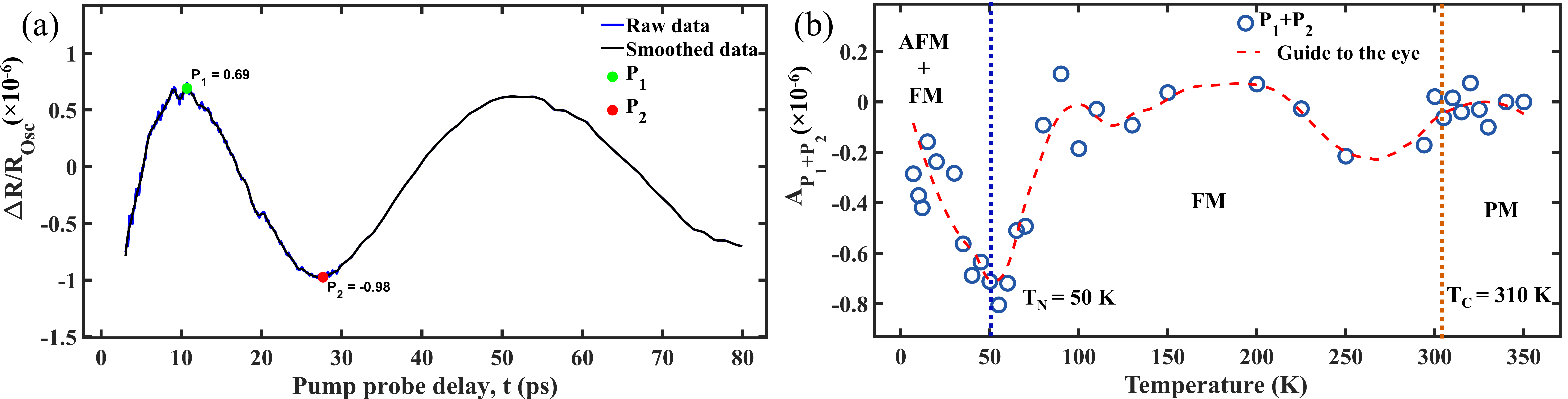}
  \caption{Transient reflectivity (\(\Delta R/R\)) at 7\,K, highlighting the first positive and negative extrema, \(P_1\) and \(P_2\), of the CAS oscillation. The strain-pulse response \(A_{P_1+P_2}\) is defined as \((\Delta R/R)_{P_1}+(\Delta R/R)_{P_2}\).
  (b) Temperature dependence of \(A_{P_1+P_2}\), showing a pronounced anomaly at \(T_N\sim50\)\,K, where the low-temperature canted AFM-like state evolves into the FM state. No corresponding anomaly is observed near \(T_C\sim310\)\,K, suggesting a stronger influence of the competing magnetic interactions near \(T_N\) on the strain-pulse response than in the high-temperature FM regime.}
  \label{fig:S9}
\end{figure}

To quantify these changes further, we consider the strain-pulse amplitude, (A$_{P_1+P_2}$), defined as the sum of the first positive and negative extrema P$_1$ and \(P_2\), respectively of the oscillatory transient reflectivity, as illustrated in Fig.~\ref{fig:S9}(a). As shown in Fig.~\ref{fig:S9}(b), this parameter exhibits a pronounced anomaly around \(T_N \sim 50\)\,K, whereas no comparable feature is observed near \(T_C \sim 310\)\,K. This behavior further highlights the distinct evolution of the oscillatory response across the two magnetic transition regimes.

\begin{figure}[htbp]
  \centering
  \includegraphics[width=1\linewidth]{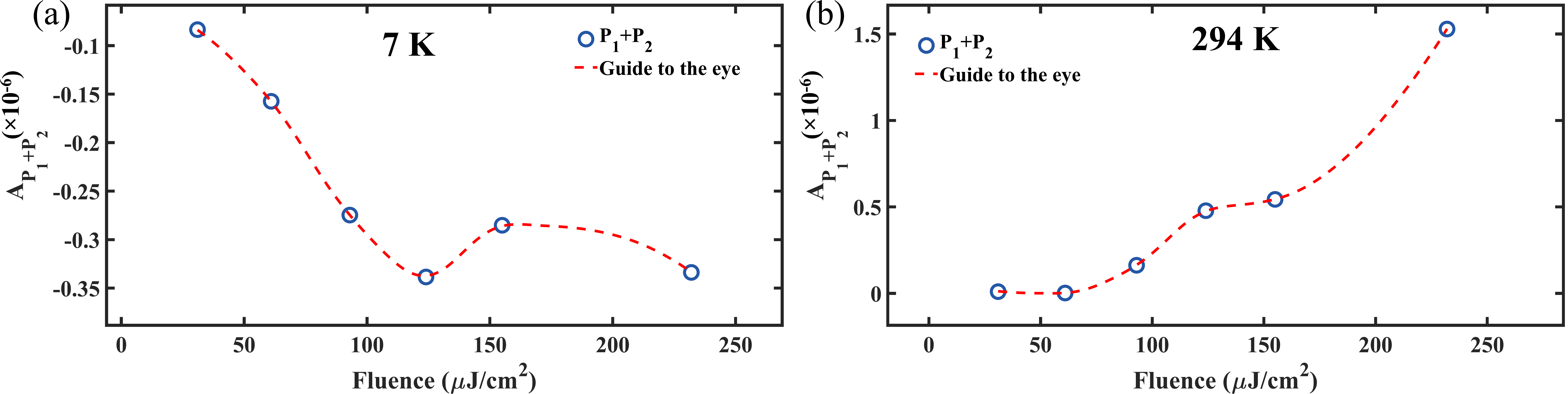}
  \caption{Fluence dependence of the strain-pulse response \(A_{P_1+P_2}\) at (a) 7\,K, corresponding to the canted AFM-like phase, and (b) 294\,K, within the FM phase. At 7\,K, \(A_{P_1+P_2}\) becomes more negative with increasing pump fluence, whereas at 294\,K it remains positive and increases with fluence.
}
  \label{fig:S10}
\end{figure}

The excitation-fluence dependence of \(A_{P_1+P_2}\) is examined at \(7\,\mathrm{K}\) and \(294\,\mathrm{K}\), representing the low-temperature canted magnetic state and the FM state, respectively, as shown in Fig.~\ref{fig:S10}. At \(7\,\mathrm{K}\), \(A_{P_1+P_2}\) becomes increasingly negative with increasing pump fluence, whereas at \(294\,\mathrm{K}\), it remains positive and increases with fluence. Since Cr$_{2.76}$Te$_{4}$ is a metallic magnet, the strain here can have a major contribution from magnetoelastic effects in addition to the thermoelastic contribution~\cite{Anjan,Reppert2020}. The strain amplitude induced by magnetostriction is negative~\cite{Anjan,Reppert2020}, as also observed in our measurements at 7\,K compared to 294\,K.

\clearpage
\section{Temperature-Dependent Spin–Lattice Relaxation and Magnetic Recovery}

Following the initial electronic relaxation, energy exchange between the lattice and spin subsystems drives them towards thermal equilibrium. The corresponding characteristic equilibration time is given by~\cite{Lobad2001}

\begin{equation}
\tau_{\mathrm{SL}}=
\frac{C_l C_s}{G_{sl}(C_l+C_s)},
\label{eq1}
\end{equation}

where $C_l$ and $C_s$ are the lattice and magnetic heat capacities, respectively, and $G_{sl}$ is the effective spin–lattice coupling. In the limit \(C_l \gg C_s\), the spin--lattice relaxation time simplifies to \(\tau_{SL} \approx C_s/G_{sl}\), indicating that the equilibration timescale is governed primarily by the magnetic heat capacity and the effective spin--lattice coupling.

To examine the magnetic contribution, we use the temperature dependence of the equilibrium magnetization. Within a mean-field approximation, the magnetic contribution to the heat capacity is expected to scale with $-dM^2/dT$~\cite{Lobad2000,Lobad2001,Khusyainov2023}. Thus,

\begin{equation}
C_s(T)\propto-\frac{dM^2(T)}{dT}.
\label{eq2}
\end{equation}

The negative sign follows from the Landau expression for the magnetic entropy~\cite{van_2021,Wang2025UltrafastDemagnetization}.
This relation provides an estimate of the temperature-dependent magnetic contribution rather than a direct measurement of the magnetic heat capacity. Comparing this quantity with $\tau_2(T)$ and $\tau_3(T)$ allows us to elucidate the influence of magnetic correlations on spin–lattice relaxation.

Spin temperature and magnetization describe different aspects of the spin subsystem: the former characterizes its energy distribution, whereas the latter represents the degree of magnetic order. Following photoexcitation, magnetic order does not necessarily recover instantaneously with spin–lattice energy equilibration. We therefore introduce a separate characteristic timescale, $\tau_M$, to describe the relaxation of magnetization towards its equilibrium value at the evolving spin temperature.

The transient reflectivity can respond to changes in both spin temperature and magnetization. Consequently, its slow component may contain contributions from both processes, characterized by $\tau_{\mathrm{SL}}$ and $\tau_M$. Within this interpretation, the experimentally extracted intermediate component, $\tau_2$, is associated primarily with spin–lattice energy equilibration $(\tau_{\mathrm{SL}})$, whereas the slow component, $\tau_3$, is associated with the recovery of magnetic order or magnetic correlations ($\tau_M$).

This distinction also provides a possible explanation for the temperature-dependent number of resolved relaxation components. Above $T^*\approx80\,\mathrm{K}$, the two slow contributions are sufficiently distinguishable to be resolved independently. Below $T^*$, their characteristic timescales may approach one another, or the relative optical contribution of one process may become too weak for independent identification.

\begin{figure}[htbp]
  \centering
  \includegraphics[width=1\linewidth]{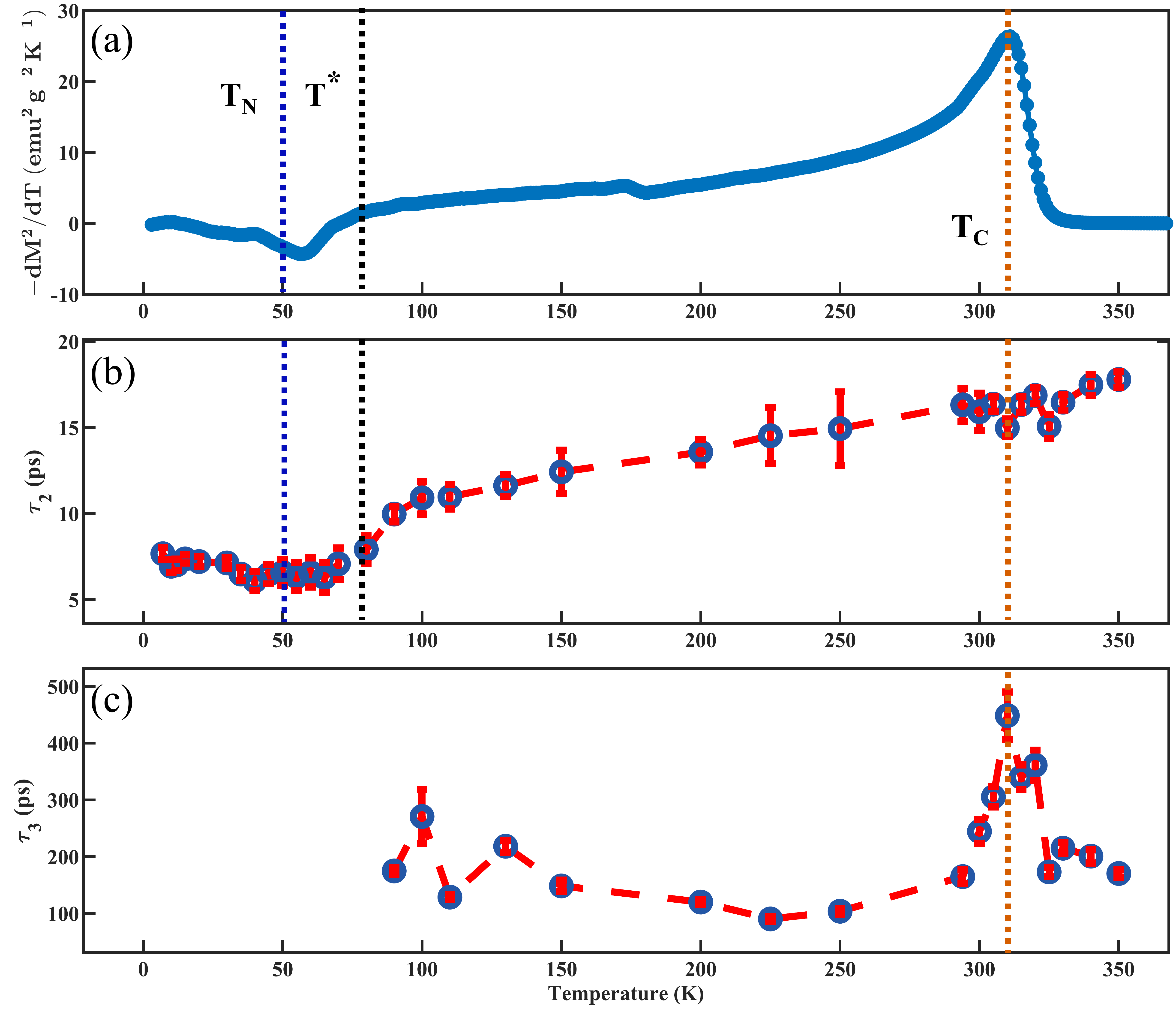}
  \caption{Temperature dependence of (a) the magnetic contribution estimated from $-dM^2/dT$, and (b, c) the intermediate $(\tau_2)$ and slow $(\tau_3)$ relaxation times, respectively, extracted from transient reflectivity measurements. The comparison reveals distinct features in the relaxation dynamics: $\tau_2$ exhibits a subtle variation near 50\,K, while $\tau_3$ shows a characteristic change around 310\,K.
}
  \label{fig:S11}
\end{figure}

The temperature dependence of \(-dM^2(T)/dT\), plotted alongside the extracted relaxation times, reveals distinct features near 310\,K and 50\,K. Similar correlations between \(-dM^2(T)/dT\) and spin--lattice relaxation timescales have been reported in previous studies~\cite{Lobad2000,Lobad2001,Khusyainov2023}. The feature at 310\,K marks the onset of long-range FM order, while that near 50\,K is associated with the emergence of an additional AFM-like component within the FM state. These features show that the magnetic-order-parameter derivative captures both characteristic transitions. Notably, the feature near 310\,K coincides with the pronounced divergence in \(\tau_3\), while the low-temperature feature near 50\,K corresponds to a subtle dip in \(\tau_2\), which otherwise decreases progressively on cooling from 350\,K. These correspondences suggest that the relaxation dynamics reflect changes in the magnetic state across both transitions, with \(\tau_3\) and \(\tau_2\) tracking distinct temperature-dependent features.

\section{Temperature and Fluence Dependence of the Decay Coefficients and Relaxation Times}

\subsection{Temperature Dependence}

\begin{figure}[htbp]
  \centering
  \includegraphics[width=1\linewidth]{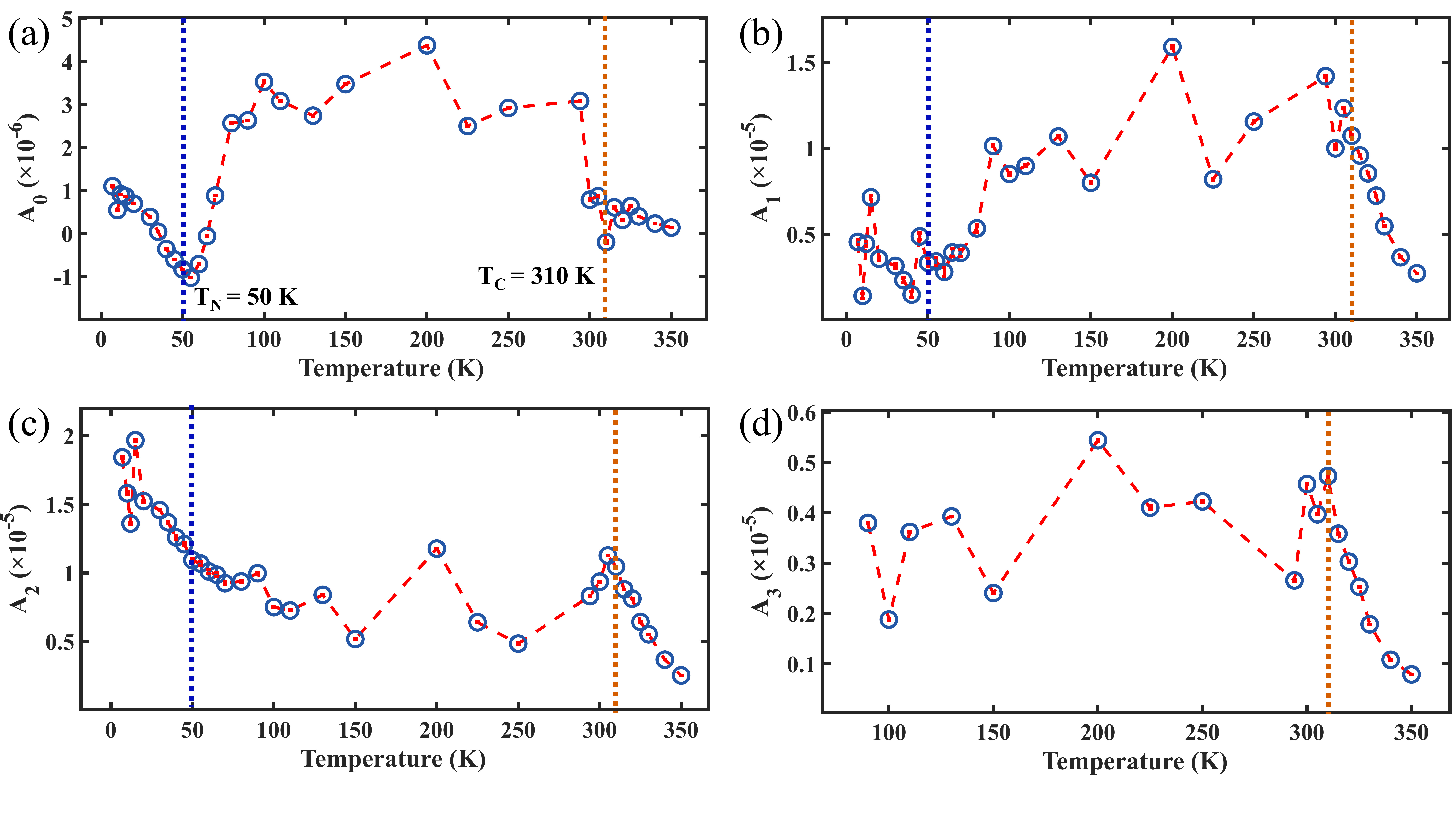}
  \caption{Extracted decay coefficients from the multi-exponential fitting of the transient differential reflectivity plotted as a function of temperature: (a) $A_0$, (b) $A_1$, (c) $A_2$, and (d) $A_3$. Error bars correspond to the fitting uncertainties determined using orthogonal distance regression (ODR). The dashed lines serve as guides to the eye, while the blue and orange dotted lines mark the magnetic transition temperatures.}
  \label{fig:S12}
\end{figure}

The temperature dependence of the decay coefficients obtained from the multi-exponential fit is presented in Fig.~\ref{fig:S12}, providing insight into the relative contributions of the individual relaxation components to the transient reflectivity response. The coefficient \(A_0\) exhibits a non-monotonic temperature dependence, initially decreasing with increasing temperature before reversing near \(T_N\), followed by a further decrease towards \(T_C\). In comparison, \(A_1\) and \(A_2\) show relatively weak variations near \(T_N\), but decrease more noticeably towards \(T_C\). The coefficient \(A_3\), resolved only above approximately \(90\,\mathrm{K}\), exhibits its strongest variation near \(T_C\). These trends highlight the distinct temperature dependences of the individual decay coefficients in the vicinity of the two magnetic transitions.

\clearpage
\subsection{Fluence Dependence}

\begin{figure}[htbp]
  \centering
  \includegraphics[width=1\linewidth]{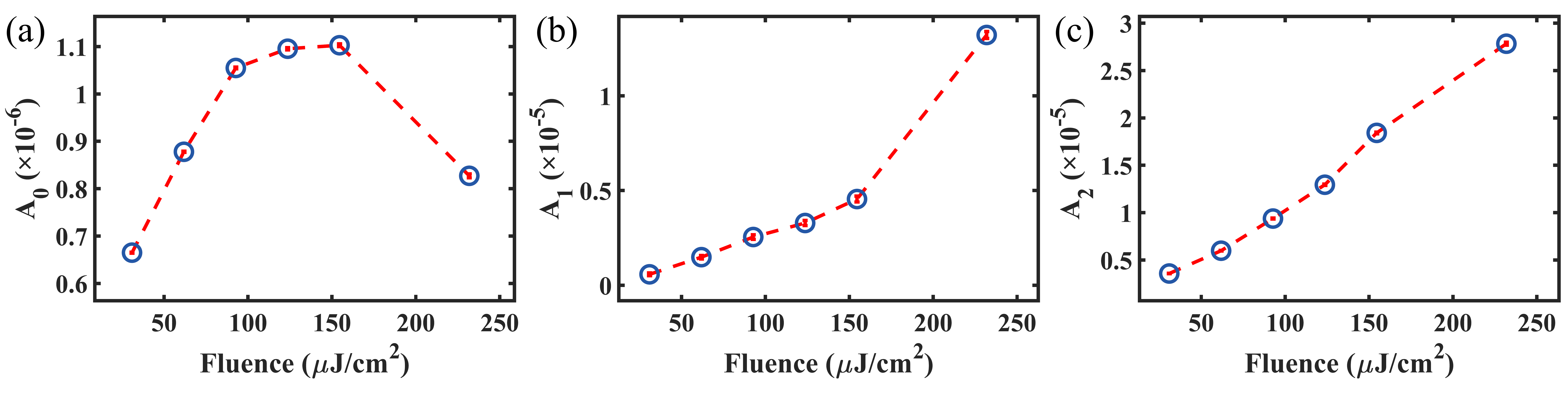}
  \caption{Fluence dependence of the decay amplitudes obtained from the bi-exponential analysis of the transient differential reflectivity at 7\,K: (a) $A_0$, (b) $A_1$, and (c) $A_2$.}
  \label{fig:S13}
\end{figure}

\begin{figure}[htbp]
  \centering
  \includegraphics[width=0.7\linewidth]{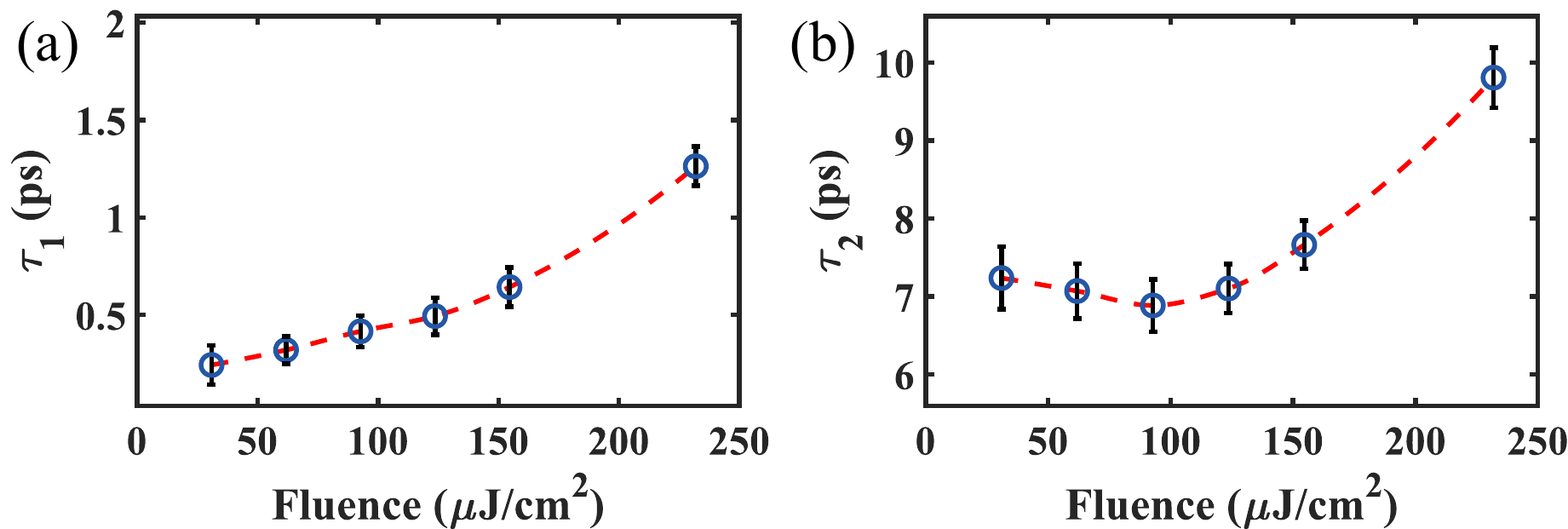}
  \caption{Fluence-dependent relaxation times extracted from biexponential fits to the transient reflectivity \(\Delta R/R\) at \(7\,\mathrm{K}\): (a) fast component (\(\tau_1\)) and (b) intermediate component (\(\tau_2\)). Red dashed lines are guides to the eye; error bars denote fitting uncertainties.}
  \label{fig:S14}
\end{figure}

As mentioned in the main manuscript, the non-oscillatory transient response in the 7\,K to 80\,K temperature range is adequately described by a bi-exponential function. The fluence dependence of the fitting parameters is shown in Fig.~\ref{fig:S13}, where $A_0$ exhibits a non-monotonic variation, while $A_1$ and $A_2$ increase with fluence. The corresponding relaxation times, shown in Fig.~\ref{fig:S14}, also exhibit an increasing trend with fluence. The increase in relaxation times with excitation fluence therefore points to excitation-density-dependent nonequilibrium dynamics that cannot be described solely in terms of a thermal response, potentially involving changes in magnetic correlations and the associated energy-relaxation pathways.

\begin{figure}[htbp]
  \centering
  \includegraphics[width=1\linewidth]{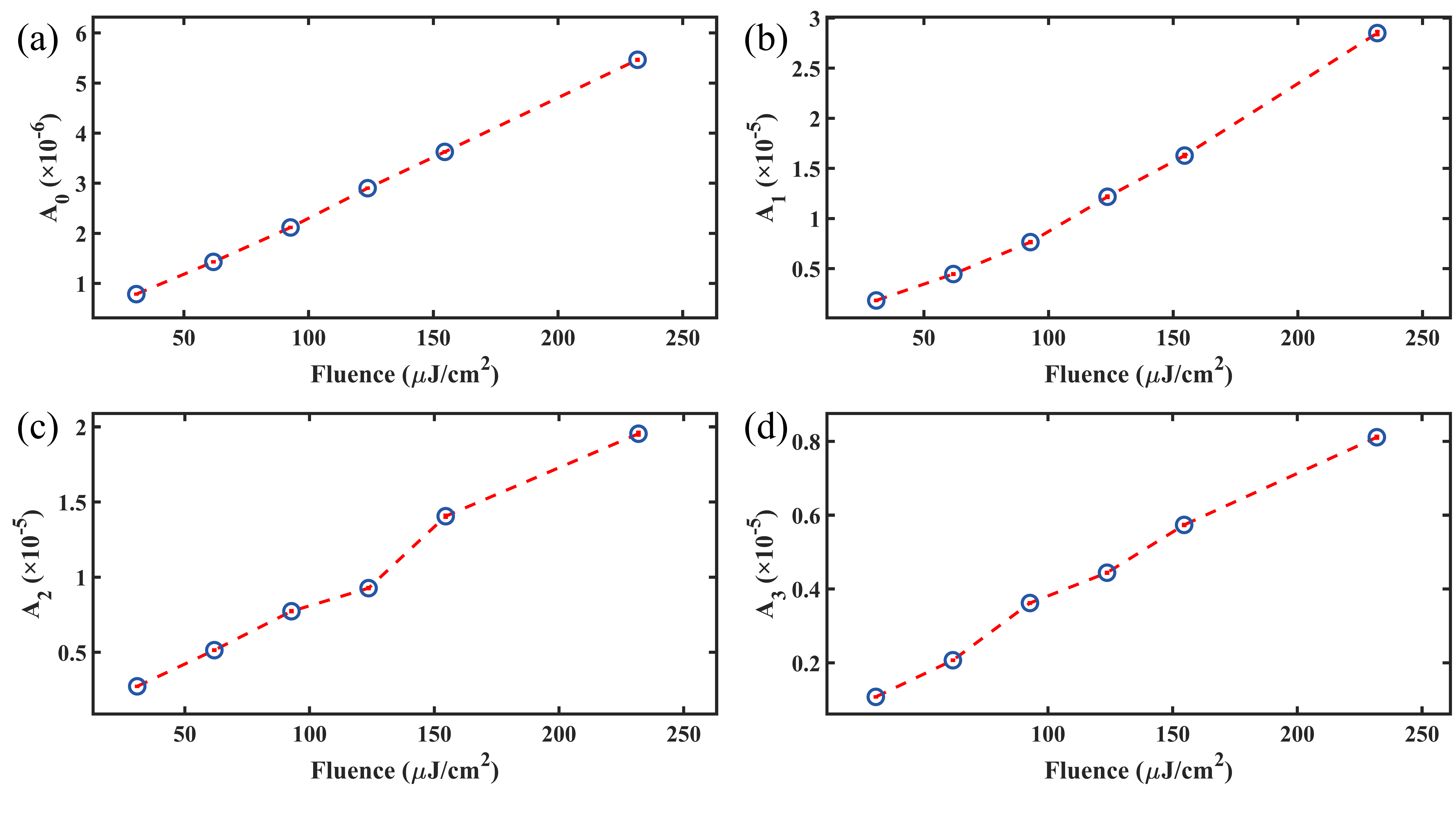}
  \caption{Fluence dependence of the decay amplitudes extracted from the tri-exponential analysis of the transient differential reflectivity at 294\,K: (a) $A_0$, (b) $A_1$, (c) $A_2$, and (d) $A_3$.
}
  \label{fig:S15}
\end{figure}

\begin{figure*}[htbp]
  \centering
  \includegraphics[width=1\linewidth]{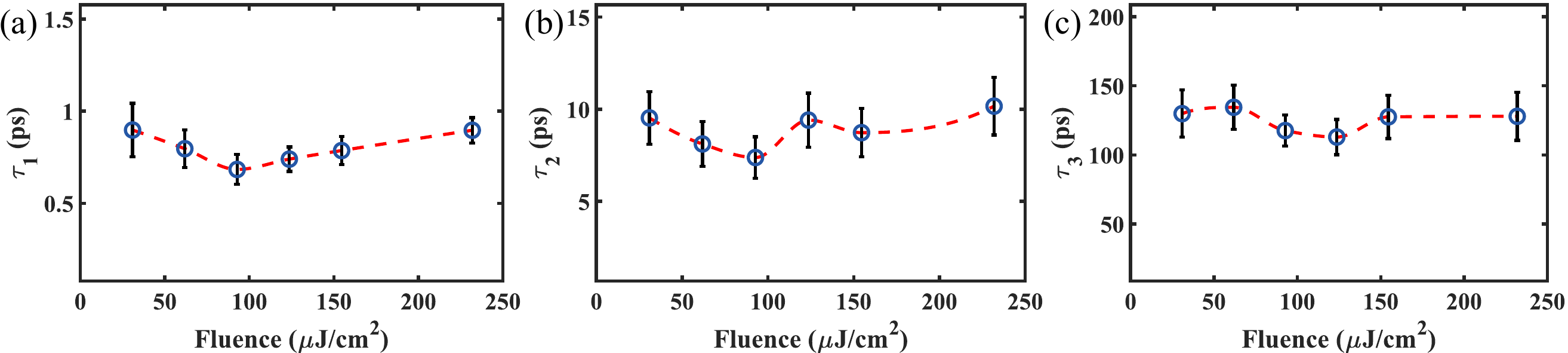}
  \caption{Fluence dependence of the relaxation timescales extracted from tri-exponential fits to the transient reflectivity $\Delta R/R$ at $294\,\mathrm{K}$. Panels (a), (b) and (c) show the fast, intermediate, and slow component, respectively. Error bars represent the associated uncertainties, and red dashed lines serve as guides to the eye.}
  \label{fig:S16}
\end{figure*}

At 294\,K, the nonoscillatory transient response is fitted with a tri-exponential function (see Fig.~\ref{fig:S6}). In contrast to the low-temperature behaviour, all three decay coefficients, \(A_1\), \(A_2\), and \(A_3\), increase approximately linearly with increasing pump fluence (Fig.~\ref{fig:S15}(a)-(d)). However, the corresponding relaxation timescales, \(\tau_1\), \(\tau_2\), and \(\tau_3\), remain nearly independent of fluence (Fig.~\ref{fig:S16}(a)-(b)). Thus, while the relative contributions of the individual relaxation components change with excitation density, their characteristic relaxation times remain largely unaffected in the room-temperature FM state.

\clearpage
\section{Estimation of Pump-induced temperature rise}

The transient thermal effect generated by the pump pulse can be estimated from the fraction of incident optical energy absorbed within the photoexcited volume. The calculation was performed using the maximum pump fluence
employed in the experiments, $F = 232~\mu\mathrm{J\,cm^{-2}}$. The absorbed energy per pulse is given by~\cite{Warshauer2025}: $$
 E_a= F A (1-e^{-\alpha \delta})
$$ where $F$ as pump fluence, $A$ as pump spot area, $\delta$ as the penetration depth at the pump wavelength, and $\alpha$ is the absorption coefficient. The absorbed energy is assumed to be converted into thermal energy within the photoexcited volume. Consequently, the absorbed energy is equated to the thermal energy required to raise the sample temperature from the initial temperature $T_0$ to the final temperature $T_1$~\cite{Warshauer2025}:
$$ E_a=  \int_{T_0}^{T_1} M_e C_v(T) \,dT $$
where $M_e$ is the excited mass and $C_v$ is the heat capacity of $\mathrm{Cr}_3\mathrm{Te}_4$~\cite{Grnvold1964ThermodynamicAO}. The final temperature $T_1$ is obtained by solving the above integration, and the corresponding pump-induced temperature rise at various sample temperatures is summarized in Table TS2.
These calculations indicate that the maximum instantaneous lattice temperature rise following a single pump pulse is approximately 0.40–1.12\,K over the temperature range of 50–350\,K, increasing to 14.23\,K at 7\,K. 

\begin{table}
\begin{tabular}{|c|c|}
\hline
 Sample Base Temperature (K) & $\Delta T (K)$\\
\hline
7\,K &   14.23\,K \\
15\,K &	7.50\,K \\
30\,K &	2.39\,K \\
50\,K &	1.12\,K \\
80\,K &	0.69\,K \\
100\,K & 0.59\,K \\
150\,K &	0.49\,K \\
200\,K &	0.44\,K \\
250\,K &	0.42\,K \\
310\,K &	0.40\,K \\
\hline
\end{tabular}

\vspace{1em}
\text{TS2.} {The instantaneous estimated maximum temperature rise due to heating from the pump pulse}
\end{table}

\clearpage
\section{Exchange-striction model for CAS frequency renormalization}
We propose that the magnetic exchange interaction depends explicitly on the coherent lattice displacement coordinate \(\varepsilon_{\alpha}\) in the lowest temperature regime ($7$K $<T < 80$K). The magnetic contribution to the free energy can  be written as~\cite{lee2012}
\begin{equation}
F_{\mathrm{mag}}
= -\sum_{\alpha}{\mathcal N_{\alpha}}J_{\alpha}(\varepsilon_{\alpha})\left\langle\mathbf S_i\cdot\mathbf S_j\right\rangle_{\alpha},
\label{eq:SM_Fmag}
\end{equation}
where \(J_{\alpha}(\varepsilon_{\alpha})\) is the displacement-dependent exchange interaction, \(\langle \mathbf S_i \cdot \mathbf S_j \rangle_{\alpha}\) denotes the spin-spin correlation function, ${\mathcal N_{\alpha}}$ is the number density of bonds, and the $J_{\alpha}$ are the magnetic exchange couplings respectively for the FM and AFM channels (denoted by the index $\alpha$).

In order to obtain the magnetoelastic couplings in the lowest temperature regime ($7$K $<T < 80$K), the exchange interactions $J_{\alpha}$ are expanded around their minimum equilibrium lattice configurations (at these low temperatures) by a small perturbation $\varepsilon_{\alpha}$ as follows
\begin{equation}
J_{\alpha}(\varepsilon_{\alpha})
=
J_{0\alpha}
+
\frac12
\frac{\partial^2J_{\alpha}}{\partial \varepsilon_{\alpha}^2}\varepsilon_{\alpha}^2
+
\mathcal O(\varepsilon_{\alpha}^3)~,
\label{eq:SM_Jexpand}
\end{equation}
where $\frac{\partial^2J_{\alpha}}{\partial \varepsilon_{\alpha}^2}>0$~.
Substituting Eq.~(\ref{eq:SM_Jexpand}) into Eq.~(\ref{eq:SM_Fmag}) gives
\begin{equation}
F_{\mathrm{mag}}
= -
\sum_{\alpha}{\mathcal N_{\alpha}}J_{0\alpha}
\langle \mathbf S_i \cdot \mathbf S_j \rangle_\alpha
\nonumber
-
\sum_{\alpha}\frac{{\mathcal N_{\alpha}}}{2}
\frac{\partial^2J_{\alpha}}{\partial \varepsilon_{\alpha}^2}
\langle \mathbf S_i \cdot \mathbf S_j \rangle_\alpha\varepsilon_{\alpha}^2~.
\label{eq:SM_Fexpanded}
\end{equation}
Adding the elastic free energy of the coherent modes to $F_{mag}$, we obtain the total free energy as
\begin{equation}
F(\varepsilon)
=
\sum_{\alpha}\frac12 C_{0\alpha}\varepsilon_{\alpha}^2
+
F_{\mathrm{mag}},
\label{eq:SM_totalF}
\end{equation}
where \(C_{0\alpha}\) are the bare elastic stiffness of the coherent modes for the LFC ($\alpha=$FM) and HFC ($\alpha =$AFM). This can be written more transparently as
\begin{eqnarray}
F(\varepsilon)
&=& \sum_{\alpha} F(\varepsilon_{\alpha})~,\nonumber\\
F(\varepsilon_{\alpha}) &=&
\frac12
\left[
C_{0\alpha}
-
{\mathcal N_{\alpha}}\frac{\partial^2J_{\alpha}}{\partial \varepsilon_{\alpha}^2}
\langle \mathbf S_i \cdot \mathbf S_j \rangle_\alpha
\right]\varepsilon_{\alpha}^2
- 
{\mathcal N_{\alpha}}J_{0\alpha}
\langle \mathbf S_i \cdot \mathbf S_j \rangle_\alpha~.
\label{eq:SM_finalF}
\end{eqnarray}

We can see from above that the second-order exchange derivative ${\partial^2J}/{\partial \varepsilon^2}$ renormalizes the elastic stiffness and coherent mode frequency:
\begin{equation}
C_{\mathrm{mag},\alpha}
=
C_{0\alpha}
-{\mathcal N_{\alpha}}\frac{\partial^2J_{\alpha}}{\partial \varepsilon_{\alpha}^2}
\langle \mathbf S_i \cdot \mathbf S_j \rangle_\alpha~, 
\label{eq:SM_keff1}
\end{equation}
such that the renormalisation factor due to the magnetic correlation is
\begin{equation}
\Delta C_{\textrm{mag},\alpha}(T) =
-{\mathcal N_{\alpha}}\frac{\partial^2J_{\alpha}}{\partial \varepsilon_{\alpha}^2}
\langle \mathbf S_i \cdot \mathbf S_j \rangle_\alpha~.
\label{eq:SM_keff2}
\end{equation}

The coherent mode frequencies for the two kinds of magnetic order ($\alpha =$ (FM, AFM)) are therefore given by
\begin{equation}
\omega_{\alpha}^2
=
\frac{C_{\mathrm{mag},\alpha}}{M_{\alpha}}
=
\omega_{0,\alpha}^2
-
\frac{{\mathcal N_{\alpha}}}{M_{\alpha}}\frac{\partial^2J_{\alpha}}{\partial \varepsilon_{\alpha}^2}
\langle \mathbf S_i \cdot \mathbf S_j \rangle_\alpha ,
\label{eq:SM_freq}
\end{equation}
where \(M_{\alpha}\) is the effective mode mass for the mode associated with a particular magnetic order $\alpha$, and \(\omega_{0,\alpha}\) is the bare frequency. Equation~(\ref{eq:SM_freq}) shows that the coherent frequency renormalization is governed by the product of the exchange-curvature (\(\partial^2J/\partial \varepsilon^2\)) and the spin correlation $(\langle \mathbf S_i \cdot \mathbf S_j \rangle_\alpha)$. Given that we have assumed $\partial^2J/\partial \varepsilon^2 >0$, the FM ($\langle \mathbf S_i \cdot \mathbf S_j \rangle_\alpha >0$) and AFM ($\langle \mathbf S_i \cdot \mathbf S_j \rangle_\alpha <0$) modes lead to softening and hardening respectively of the LFC and HFC coherent acoustic strain modes associated with them.

\section{Data fitting}

The transient reflectivity data, $\Delta R/R$, were analyzed using nonlinear least-squares fitting implemented in MATLAB through the \texttt{fminsearch}, which employs the Nelder--Mead simplex optimization algorithm. The experimental traces were fitted with bi- and tri-exponential functions (see the main text Eq.~(1)) to extract the characteristic relaxation parameters. The optimal fit was obtained by minimizing the residual function between the measured signal and the model response, defined as the difference between the experimental $\Delta R/R$ and the calculated multi-exponential fit, $\Delta R/R_{\mathrm{multi}}$. Representative fits are presented in Fig.~S5 and Fig.~S6.

The uncertainties associated with the extracted fitting parameters were estimated using the orthogonal distance regression (ODR) method~\cite{1,2}. Unlike conventional least-squares fitting, the ODR approach accounts for uncertainties in both dependent and independent variables during the iterative fitting procedure. The parameter uncertainties were evaluated from the Jacobian matrix and the corresponding variance--covariance matrix generated during the fitting process in MATLAB.

\subsection{Goodness of the fit}

The quality of the multi-exponential fitting was quantified using the coefficient of determination, $R^2$, defined as

\begin{equation}
R^2 = 1 - \frac{\sum \left( \Delta R/R - \Delta R/R_{\mathrm{multi}} \right)^2}
{\sum \left( \Delta R/R - \left\langle \Delta R/R \right\rangle \right)^2}
\end{equation}

where $\Delta R/R$ is the experimentally measured transient reflectivity, $\Delta R/R_{\mathrm{multi}}$ corresponds to the fitted response function, and $\langle \Delta R/R \rangle$ denotes the mean value of the experimental dataset. The $R^2$ parameter provides a quantitative measure of the variance captured by the fitting model, with values approaching unity indicating a high degree of agreement between the experimental data and the fitted function.

%% file: ArXiv_V1.bbl
\begin{thebibliography}{0}%
\makeatletter
\providecommand \@ifxundefined [1]{%
 \@ifx{#1\undefined}
}%
\providecommand \@ifnum [1]{%
 \ifnum #1\expandafter \@firstoftwo
 \else \expandafter \@secondoftwo
 \fi
}%
\providecommand \@ifx [1]{%
 \ifx #1\expandafter \@firstoftwo
 \else \expandafter \@secondoftwo
 \fi
}%
\providecommand \natexlab [1]{#1}%
\providecommand \enquote  [1]{``#1''}%
\providecommand \bibnamefont  [1]{#1}%
\providecommand \bibfnamefont [1]{#1}%
\providecommand \citenamefont [1]{#1}%
\providecommand \href@noop [0]{\@secondoftwo}%
\providecommand \href [0]{\begingroup \@sanitize@url \@href}%
\providecommand \@href[1]{\@@startlink{#1}\@@href}%
\providecommand \@@href[1]{\endgroup#1\@@endlink}%
\providecommand \@sanitize@url [0]{\catcode `\\12\catcode `\$12\catcode `\&12\catcode `\#12\catcode `\^12\catcode `\_12\catcode `\%12\relax}%
\providecommand \@@startlink[1]{}%
\providecommand \@@endlink[0]{}%
\providecommand \url  [0]{\begingroup\@sanitize@url \@url }%
\providecommand \@url [1]{\endgroup\@href {#1}{\urlprefix }}%
\providecommand \urlprefix  [0]{URL }%
\providecommand \Eprint [0]{\href }%
\providecommand \doibase [0]{https://doi.org/}%
\providecommand \selectlanguage [0]{\@gobble}%
\providecommand \bibinfo  [0]{\@secondoftwo}%
\providecommand \bibfield  [0]{\@secondoftwo}%
\providecommand \translation [1]{[#1]}%
\providecommand \BibitemOpen [0]{}%
\providecommand \bibitemStop [0]{}%
\providecommand \bibitemNoStop [0]{.\EOS\space}%
\providecommand \EOS [0]{\spacefactor3000\relax}%
\providecommand \BibitemShut  [1]{\csname bibitem#1\endcsname}%
\let\auto@bib@innerbib\@empty
\end{thebibliography}%


\begin{thebibliography}{57}%
\makeatletter
\providecommand \@ifxundefined [1]{%
 \@ifx{#1\undefined}
}%
\providecommand \@ifnum [1]{%
 \ifnum #1\expandafter \@firstoftwo
 \else \expandafter \@secondoftwo
 \fi
}%
\providecommand \@ifx [1]{%
 \ifx #1\expandafter \@firstoftwo
 \else \expandafter \@secondoftwo
 \fi
}%
\providecommand \natexlab [1]{#1}%
\providecommand \enquote  [1]{``#1''}%
\providecommand \bibnamefont  [1]{#1}%
\providecommand \bibfnamefont [1]{#1}%
\providecommand \citenamefont [1]{#1}%
\providecommand \href@noop [0]{\@secondoftwo}%
\providecommand \href [0]{\begingroup \@sanitize@url \@href}%
\providecommand \@href[1]{\@@startlink{#1}\@@href}%
\providecommand \@@href[1]{\endgroup#1\@@endlink}%
\providecommand \@sanitize@url [0]{\catcode `\\12\catcode `\$12\catcode `\&12\catcode `\#12\catcode `\^12\catcode `\_12\catcode `\%12\relax}%
\providecommand \@@startlink[1]{}%
\providecommand \@@endlink[0]{}%
\providecommand \url  [0]{\begingroup\@sanitize@url \@url }%
\providecommand \@url [1]{\endgroup\@href {#1}{\urlprefix }}%
\providecommand \urlprefix  [0]{URL }%
\providecommand \Eprint [0]{\href }%
\providecommand \doibase [0]{https://doi.org/}%
\providecommand \selectlanguage [0]{\@gobble}%
\providecommand \bibinfo  [0]{\@secondoftwo}%
\providecommand \bibfield  [0]{\@secondoftwo}%
\providecommand \translation [1]{[#1]}%
\providecommand \BibitemOpen [0]{}%
\providecommand \bibitemStop [0]{}%
\providecommand \bibitemNoStop [0]{.\EOS\space}%
\providecommand \EOS [0]{\spacefactor3000\relax}%
\providecommand \BibitemShut  [1]{\csname bibitem#1\endcsname}%
\let\auto@bib@innerbib\@empty
\bibitem [{\citenamefont {Kim}(1988)}]{DJ_Kim_Physics_reports_1988}%
  \BibitemOpen
  \bibfield  {author} {\bibinfo {author} {\bibfnamefont {D.~J.}\ \bibnamefont {Kim}},\ }\href {https://doi.org/10.1016/0370-1573(88)90001-4} {\bibfield  {journal} {\bibinfo  {journal} {Phys. Rep.}\ }\textbf {\bibinfo {volume} {171}},\ \bibinfo {pages} {129} (\bibinfo {year} {1988})}\BibitemShut {NoStop}%
\bibitem [{\citenamefont {K{\"u}bler}(2021)}]{kubler2021theory}%
  \BibitemOpen
  \bibfield  {author} {\bibinfo {author} {\bibfnamefont {J.}~\bibnamefont {K{\"u}bler}},\ }\href@noop {} {\emph {\bibinfo {title} {Theory of itinerant electron magnetism}}},\ Vol.\ \bibinfo {volume} {172}\ (\bibinfo  {publisher} {Oxford University Press},\ \bibinfo {year} {2021})\BibitemShut {NoStop}%
\bibitem [{\citenamefont {Moriya}(1991)}]{moriya1991theory}%
  \BibitemOpen
  \bibfield  {author} {\bibinfo {author} {\bibfnamefont {T.}~\bibnamefont {Moriya}},\ }\href {https://doi.org/10.1016/0304-8853(91)90824-T} {\bibfield  {journal} {\bibinfo  {journal} {J. Magn. Magn. Mater.}\ }\textbf {\bibinfo {volume} {100}},\ \bibinfo {pages} {261} (\bibinfo {year} {1991})}\BibitemShut {NoStop}%
\bibitem [{\citenamefont {Marques}\ \emph {et~al.}(2025)\citenamefont {Marques}, \citenamefont {Rhodes}, \citenamefont {Osmolska}, \citenamefont {Lane}, \citenamefont {Benedi{\v{c}}i{\v{c}}}, \citenamefont {Naritsuka}, \citenamefont {Berge}, \citenamefont {Fittipaldi}, \citenamefont {Lettieri}, \citenamefont {Vecchione} \emph {et~al.}}]{marques2025emergent}%
  \BibitemOpen
  \bibfield  {author} {\bibinfo {author} {\bibfnamefont {C.~A.}\ \bibnamefont {Marques}}, \bibinfo {author} {\bibfnamefont {L.~C.}\ \bibnamefont {Rhodes}}, \bibinfo {author} {\bibfnamefont {W.}~\bibnamefont {Osmolska}}, \bibinfo {author} {\bibfnamefont {H.}~\bibnamefont {Lane}}, \bibinfo {author} {\bibfnamefont {I.}~\bibnamefont {Benedi{\v{c}}i{\v{c}}}}, \bibinfo {author} {\bibfnamefont {M.}~\bibnamefont {Naritsuka}}, \bibinfo {author} {\bibfnamefont {S.~A.}\ \bibnamefont {Berge}}, \bibinfo {author} {\bibfnamefont {R.}~\bibnamefont {Fittipaldi}}, \bibinfo {author} {\bibfnamefont {M.}~\bibnamefont {Lettieri}}, \bibinfo {author} {\bibfnamefont {A.}~\bibnamefont {Vecchione}}, \emph {et~al.},\ }\href {https://doi.org/10.1038/s41567-025-02893-x} {\bibfield  {journal} {\bibinfo  {journal} {Nat. Phys.}\ }\textbf {\bibinfo {volume} {21}},\ \bibinfo {pages} {1243} (\bibinfo {year} {2025})}\BibitemShut {NoStop}%
\bibitem [{\citenamefont {Lovinger}\ \emph {et~al.}(2020)\citenamefont {Lovinger}, \citenamefont {Zoghlin}, \citenamefont {Kissin}, \citenamefont {Ahn}, \citenamefont {Ahadi}, \citenamefont {Kim}, \citenamefont {Poore}, \citenamefont {Stemmer}, \citenamefont {Moon}, \citenamefont {Wilson},\ and\ \citenamefont {Averitt}}]{GdTiO3_lovingerMagnetoelasticCouplingCoherent2020a}%
  \BibitemOpen
  \bibfield  {author} {\bibinfo {author} {\bibfnamefont {D.~J.}\ \bibnamefont {Lovinger}}, \bibinfo {author} {\bibfnamefont {E.}~\bibnamefont {Zoghlin}}, \bibinfo {author} {\bibfnamefont {P.}~\bibnamefont {Kissin}}, \bibinfo {author} {\bibfnamefont {G.}~\bibnamefont {Ahn}}, \bibinfo {author} {\bibfnamefont {K.}~\bibnamefont {Ahadi}}, \bibinfo {author} {\bibfnamefont {P.}~\bibnamefont {Kim}}, \bibinfo {author} {\bibfnamefont {M.}~\bibnamefont {Poore}}, \bibinfo {author} {\bibfnamefont {S.}~\bibnamefont {Stemmer}}, \bibinfo {author} {\bibfnamefont {S.~J.}\ \bibnamefont {Moon}}, \bibinfo {author} {\bibfnamefont {S.~D.}\ \bibnamefont {Wilson}},\ and\ \bibinfo {author} {\bibfnamefont {R.~D.}\ \bibnamefont {Averitt}},\ }\href {https://doi.org/10.1103/PhysRevB.102.085138} {\bibfield  {journal} {\bibinfo  {journal} {Phys. Rev. B}\ }\textbf {\bibinfo {volume} {102}},\ \bibinfo {pages} {085138} (\bibinfo {year} {2020})}\BibitemShut {NoStop}%
\bibitem [{\citenamefont {Anjan~Kumar}\ \emph {et~al.}(2025)\citenamefont {Anjan~Kumar}, \citenamefont {Mukherjee}, \citenamefont {Mukherjee}, \citenamefont {Punjal}, \citenamefont {Purwar}, \citenamefont {Setti}, \citenamefont {Prabhu~S.}, \citenamefont {Lal},\ and\ \citenamefont {Kamaraju}}]{Anjan}%
  \BibitemOpen
  \bibfield  {author} {\bibinfo {author} {\bibfnamefont {N.~M.}\ \bibnamefont {Anjan~Kumar}}, \bibinfo {author} {\bibfnamefont {S.}~\bibnamefont {Mukherjee}}, \bibinfo {author} {\bibfnamefont {A.}~\bibnamefont {Mukherjee}}, \bibinfo {author} {\bibfnamefont {A.}~\bibnamefont {Punjal}}, \bibinfo {author} {\bibfnamefont {S.}~\bibnamefont {Purwar}}, \bibinfo {author} {\bibfnamefont {T.}~\bibnamefont {Setti}}, \bibinfo {author} {\bibfnamefont {S.}~\bibnamefont {Prabhu~S.}}, \bibinfo {author} {\bibfnamefont {S.}~\bibnamefont {Lal}},\ and\ \bibinfo {author} {\bibfnamefont {N.}~\bibnamefont {Kamaraju}},\ }\href {https://doi.org/10.1103/PhysRevB.111.L140414} {\bibfield  {journal} {\bibinfo  {journal} {Phys. Rev. B}\ }\textbf {\bibinfo {volume} {111}},\ \bibinfo {pages} {L140414} (\bibinfo {year} {2025})}\BibitemShut {NoStop}%
\bibitem [{\citenamefont {Chauhan}\ \emph {et~al.}(2026)\citenamefont {Chauhan}, \citenamefont {Sahu}, \citenamefont {Bera}, \citenamefont {Debnath}, \citenamefont {Mondal}, \citenamefont {Mukherjee}, \citenamefont {Lal},\ and\ \citenamefont {Kamaraju}}]{FGT}%
  \BibitemOpen
  \bibfield  {author} {\bibinfo {author} {\bibfnamefont {A.}~\bibnamefont {Chauhan}}, \bibinfo {author} {\bibfnamefont {S.}~\bibnamefont {Sahu}}, \bibinfo {author} {\bibfnamefont {S.}~\bibnamefont {Bera}}, \bibinfo {author} {\bibfnamefont {T.}~\bibnamefont {Debnath}}, \bibinfo {author} {\bibfnamefont {M.}~\bibnamefont {Mondal}}, \bibinfo {author} {\bibfnamefont {A.}~\bibnamefont {Mukherjee}}, \bibinfo {author} {\bibfnamefont {S.}~\bibnamefont {Lal}},\ and\ \bibinfo {author} {\bibfnamefont {N.}~\bibnamefont {Kamaraju}},\ }\href {https://doi.org/10.1103/7x47-qmbd} {\bibfield  {journal} {\bibinfo  {journal} {Phys. Rev. B}\ }\textbf {\bibinfo {volume} {114}},\ \bibinfo {pages} {204410} (\bibinfo {year} {2026})}\BibitemShut {NoStop}%
\bibitem [{\citenamefont {Guo}\ \emph {et~al.}(2020)\citenamefont {Guo}, \citenamefont {Liang},\ and\ \citenamefont {Luo}}]{CGT_Spin_Phonon_Coupling}%
  \BibitemOpen
  \bibfield  {author} {\bibinfo {author} {\bibfnamefont {J.}~\bibnamefont {Guo}}, \bibinfo {author} {\bibfnamefont {W.}~\bibnamefont {Liang}},\ and\ \bibinfo {author} {\bibfnamefont {S.~N.}\ \bibnamefont {Luo}},\ }\href {https://doi.org/10.1021/acs.jpclett.0c02872} {\bibfield  {journal} {\bibinfo  {journal} {J. Phys. Chem. Lett.}\ }\textbf {\bibinfo {volume} {11}},\ \bibinfo {pages} {9351} (\bibinfo {year} {2020})}\BibitemShut {NoStop}%
\bibitem [{\citenamefont {Lejman}\ \emph {et~al.}(2019)\citenamefont {Lejman}, \citenamefont {Paillard}, \citenamefont {Juv{\'e}}, \citenamefont {Vaudel}, \citenamefont {Guiblin}, \citenamefont {Bellaiche}, \citenamefont {Viret}, \citenamefont {Gusev}, \citenamefont {Dkhil},\ and\ \citenamefont {Ruello}}]{BiFeO3_lejmanMagnetoelasticMagnetoelectricCouplings2019}%
  \BibitemOpen
  \bibfield  {author} {\bibinfo {author} {\bibfnamefont {M.}~\bibnamefont {Lejman}}, \bibinfo {author} {\bibfnamefont {C.}~\bibnamefont {Paillard}}, \bibinfo {author} {\bibfnamefont {V.}~\bibnamefont {Juv{\'e}}}, \bibinfo {author} {\bibfnamefont {G.}~\bibnamefont {Vaudel}}, \bibinfo {author} {\bibfnamefont {N.}~\bibnamefont {Guiblin}}, \bibinfo {author} {\bibfnamefont {L.}~\bibnamefont {Bellaiche}}, \bibinfo {author} {\bibfnamefont {M.}~\bibnamefont {Viret}}, \bibinfo {author} {\bibfnamefont {V.~E.}\ \bibnamefont {Gusev}}, \bibinfo {author} {\bibfnamefont {B.}~\bibnamefont {Dkhil}},\ and\ \bibinfo {author} {\bibfnamefont {P.}~\bibnamefont {Ruello}},\ }\href {https://doi.org/10.1103/PhysRevB.99.104103} {\bibfield  {journal} {\bibinfo  {journal} {Phys. Rev. B}\ }\textbf {\bibinfo {volume} {99}},\ \bibinfo {pages} {104103} (\bibinfo {year} {2019})}\BibitemShut {NoStop}%
\bibitem [{\citenamefont {Kalin}\ \emph {et~al.}(2024)\citenamefont {Kalin}, \citenamefont {Sievers}, \citenamefont {Schumacher}, \citenamefont {F{\"u}ser}, \citenamefont {Bieler}, \citenamefont {Bauer},\ and\ \citenamefont {Pfleiderer}}]{MnSi_kalinInfluenceMagnetovolumeEffect2024}%
  \BibitemOpen
  \bibfield  {author} {\bibinfo {author} {\bibfnamefont {J.}~\bibnamefont {Kalin}}, \bibinfo {author} {\bibfnamefont {S.}~\bibnamefont {Sievers}}, \bibinfo {author} {\bibfnamefont {H.~W.}\ \bibnamefont {Schumacher}}, \bibinfo {author} {\bibfnamefont {H.}~\bibnamefont {F{\"u}ser}}, \bibinfo {author} {\bibfnamefont {M.}~\bibnamefont {Bieler}}, \bibinfo {author} {\bibfnamefont {A.}~\bibnamefont {Bauer}},\ and\ \bibinfo {author} {\bibfnamefont {C.}~\bibnamefont {Pfleiderer}},\ }\href {https://doi.org/10.1103/PhysRevB.110.014415} {\bibfield  {journal} {\bibinfo  {journal} {Phys. Rev. B}\ }\textbf {\bibinfo {volume} {110}},\ \bibinfo {pages} {014415} (\bibinfo {year} {2024})}\BibitemShut {NoStop}%
\bibitem [{\citenamefont {Ogawa}\ \emph {et~al.}(2015)\citenamefont {Ogawa}, \citenamefont {Koshibae}, \citenamefont {Beekman}, \citenamefont {Nagaosa}, \citenamefont {Kubota}, \citenamefont {Kawasaki},\ and\ \citenamefont {Tokura}}]{ogawaPhotodriveMagneticBubbles2015}%
  \BibitemOpen
  \bibfield  {author} {\bibinfo {author} {\bibfnamefont {N.}~\bibnamefont {Ogawa}}, \bibinfo {author} {\bibfnamefont {W.}~\bibnamefont {Koshibae}}, \bibinfo {author} {\bibfnamefont {A.~J.}\ \bibnamefont {Beekman}}, \bibinfo {author} {\bibfnamefont {N.}~\bibnamefont {Nagaosa}}, \bibinfo {author} {\bibfnamefont {M.}~\bibnamefont {Kubota}}, \bibinfo {author} {\bibfnamefont {M.}~\bibnamefont {Kawasaki}},\ and\ \bibinfo {author} {\bibfnamefont {Y.}~\bibnamefont {Tokura}},\ }\href {https://doi.org/10.1073/pnas.1504064112} {\bibfield  {journal} {\bibinfo  {journal} {PNAS}\ }\textbf {\bibinfo {volume} {112}},\ \bibinfo {pages} {8977} (\bibinfo {year} {2015})}\BibitemShut {NoStop}%
\bibitem [{\citenamefont {Hossain}\ \emph {et~al.}(2025)\citenamefont {Hossain}, \citenamefont {Rai}, \citenamefont {Baral}, \citenamefont {Zaharko}, \citenamefont {Kumar}, \citenamefont {Bera},\ and\ \citenamefont {Majumder}}]{Cr1.22TTe2_hossainEvidenceMagnetoelasticCoupling2025}%
  \BibitemOpen
  \bibfield  {author} {\bibinfo {author} {\bibfnamefont {S.~M.}\ \bibnamefont {Hossain}}, \bibinfo {author} {\bibfnamefont {B.}~\bibnamefont {Rai}}, \bibinfo {author} {\bibfnamefont {P.~R.}\ \bibnamefont {Baral}}, \bibinfo {author} {\bibfnamefont {O.}~\bibnamefont {Zaharko}}, \bibinfo {author} {\bibfnamefont {N.}~\bibnamefont {Kumar}}, \bibinfo {author} {\bibfnamefont {A.~K.}\ \bibnamefont {Bera}},\ and\ \bibinfo {author} {\bibfnamefont {M.}~\bibnamefont {Majumder}},\ }\href {https://doi.org/10.1103/qnx5-ckyr} {\bibfield  {journal} {\bibinfo  {journal} {Phys. Rev. B}\ }\textbf {\bibinfo {volume} {112}},\ \bibinfo {pages} {024439} (\bibinfo {year} {2025})}\BibitemShut {NoStop}%
\bibitem [{\citenamefont {Lan}\ \emph {et~al.}(2025)\citenamefont {Lan}, \citenamefont {Luo}, \citenamefont {Zhou}, \citenamefont {Wang}, \citenamefont {Cheng}, \citenamefont {Liu}, \citenamefont {Pan}, \citenamefont {Zhang}, \citenamefont {Li}, \citenamefont {Hou}, \citenamefont {Song}, \citenamefont {Lu},\ and\ \citenamefont {Sun}}]{Cr1.45Te2}%
  \BibitemOpen
  \bibfield  {author} {\bibinfo {author} {\bibfnamefont {R.}~\bibnamefont {Lan}}, \bibinfo {author} {\bibfnamefont {X.}~\bibnamefont {Luo}}, \bibinfo {author} {\bibfnamefont {N.}~\bibnamefont {Zhou}}, \bibinfo {author} {\bibfnamefont {A.}~\bibnamefont {Wang}}, \bibinfo {author} {\bibfnamefont {M.}~\bibnamefont {Cheng}}, \bibinfo {author} {\bibfnamefont {L.}~\bibnamefont {Liu}}, \bibinfo {author} {\bibfnamefont {Y.}~\bibnamefont {Pan}}, \bibinfo {author} {\bibfnamefont {R.}~\bibnamefont {Zhang}}, \bibinfo {author} {\bibfnamefont {J.}~\bibnamefont {Li}}, \bibinfo {author} {\bibfnamefont {Y.}~\bibnamefont {Hou}}, \bibinfo {author} {\bibfnamefont {W.}~\bibnamefont {Song}}, \bibinfo {author} {\bibfnamefont {Q.}~\bibnamefont {Lu}},\ and\ \bibinfo {author} {\bibfnamefont {Y.}~\bibnamefont {Sun}},\ }\href {https://doi.org/10.1103/qppq-qsx7} {\bibfield  {journal} {\bibinfo  {journal} {Phys. Rev. B}\ }\textbf {\bibinfo {volume} {112}},\ \bibinfo {pages} {104414} (\bibinfo {year} {2025})}\BibitemShut {NoStop}%
\bibitem [{\citenamefont {Bae}\ \emph {et~al.}(2024)\citenamefont {Bae}, \citenamefont {Handa}, \citenamefont {Dai}, \citenamefont {Wang}, \citenamefont {Liu}, \citenamefont {Scheie}, \citenamefont {Chica}, \citenamefont {Ziebel}, \citenamefont {Kent}, \citenamefont {Xu}, \citenamefont {Shen}, \citenamefont {Roy},\ and\ \citenamefont {Zhu}}]{CrSBrTransientmagnetoelasticcoupling}%
  \BibitemOpen
  \bibfield  {author} {\bibinfo {author} {\bibfnamefont {Y.~J.}\ \bibnamefont {Bae}}, \bibinfo {author} {\bibfnamefont {T.}~\bibnamefont {Handa}}, \bibinfo {author} {\bibfnamefont {Y.}~\bibnamefont {Dai}}, \bibinfo {author} {\bibfnamefont {J.}~\bibnamefont {Wang}}, \bibinfo {author} {\bibfnamefont {H.}~\bibnamefont {Liu}}, \bibinfo {author} {\bibfnamefont {A.}~\bibnamefont {Scheie}}, \bibinfo {author} {\bibfnamefont {D.~G.}\ \bibnamefont {Chica}}, \bibinfo {author} {\bibfnamefont {M.~E.}\ \bibnamefont {Ziebel}}, \bibinfo {author} {\bibfnamefont {A.~D.}\ \bibnamefont {Kent}}, \bibinfo {author} {\bibfnamefont {X.}~\bibnamefont {Xu}}, \bibinfo {author} {\bibfnamefont {K.}~\bibnamefont {Shen}}, \bibinfo {author} {\bibfnamefont {X.}~\bibnamefont {Roy}},\ and\ \bibinfo {author} {\bibfnamefont {X.}~\bibnamefont {Zhu}},\ }\href {https://doi.org/10.1103/PhysRevB.109.104401} {\bibfield  {journal} {\bibinfo  {journal} {Phys. Rev. B}\ }\textbf {\bibinfo {volume} {109}},\ \bibinfo {pages} {104401} (\bibinfo {year}
  {2024})}\BibitemShut {NoStop}%
\bibitem [{\citenamefont {Huang}\ \emph {et~al.}(2021{\natexlab{a}})\citenamefont {Huang}, \citenamefont {Chen},\ and\ \citenamefont {Wee}}]{2Dmagnetictransitionmetal}%
  \BibitemOpen
  \bibfield  {author} {\bibinfo {author} {\bibfnamefont {Y.~L.}\ \bibnamefont {Huang}}, \bibinfo {author} {\bibfnamefont {W.}~\bibnamefont {Chen}},\ and\ \bibinfo {author} {\bibfnamefont {A.~T.~S.}\ \bibnamefont {Wee}},\ }\href {https://doi.org/https://doi.org/10.1002/smm2.1031} {\bibfield  {journal} {\bibinfo  {journal} {SmartMat}\ }\textbf {\bibinfo {volume} {2}},\ \bibinfo {pages} {139} (\bibinfo {year} {2021}{\natexlab{a}})}\BibitemShut {NoStop}%
\bibitem [{\citenamefont {Conner}\ \emph {et~al.}(2026)\citenamefont {Conner}, \citenamefont {Sarikhani}, \citenamefont {Volz}, \citenamefont {Pollard}, \citenamefont {Vaninger}, \citenamefont {He}, \citenamefont {Kelley}, \citenamefont {Cook}, \citenamefont {Sah}, \citenamefont {Clark}, \citenamefont {Lucker}, \citenamefont {Zhang}, \citenamefont {Miceli}, \citenamefont {Hor}, \citenamefont {Zhang},\ and\ \citenamefont {Bian}}]{Competingmagneticphase}%
  \BibitemOpen
  \bibfield  {author} {\bibinfo {author} {\bibfnamefont {C.}~\bibnamefont {Conner}}, \bibinfo {author} {\bibfnamefont {A.}~\bibnamefont {Sarikhani}}, \bibinfo {author} {\bibfnamefont {T.}~\bibnamefont {Volz}}, \bibinfo {author} {\bibfnamefont {M.}~\bibnamefont {Pollard}}, \bibinfo {author} {\bibfnamefont {M.}~\bibnamefont {Vaninger}}, \bibinfo {author} {\bibfnamefont {X.}~\bibnamefont {He}}, \bibinfo {author} {\bibfnamefont {S.}~\bibnamefont {Kelley}}, \bibinfo {author} {\bibfnamefont {J.}~\bibnamefont {Cook}}, \bibinfo {author} {\bibfnamefont {A.}~\bibnamefont {Sah}}, \bibinfo {author} {\bibfnamefont {J.}~\bibnamefont {Clark}}, \bibinfo {author} {\bibfnamefont {H.}~\bibnamefont {Lucker}}, \bibinfo {author} {\bibfnamefont {C.}~\bibnamefont {Zhang}}, \bibinfo {author} {\bibfnamefont {P.}~\bibnamefont {Miceli}}, \bibinfo {author} {\bibfnamefont {Y.~S.}\ \bibnamefont {Hor}}, \bibinfo {author} {\bibfnamefont {X.}~\bibnamefont {Zhang}},\ and\ \bibinfo {author} {\bibfnamefont {G.}~\bibnamefont {Bian}},\ }\href
  {https://doi.org/https://doi.org/10.1002/aelm.202500599} {\bibfield  {journal} {\bibinfo  {journal} {Adv. Electron. Mater.}\ }\textbf {\bibinfo {volume} {12}},\ \bibinfo {pages} {e00599} (\bibinfo {year} {2026})}\BibitemShut {NoStop}%
\bibitem [{\citenamefont {Purwar}\ \emph {et~al.}(2024{\natexlab{a}})\citenamefont {Purwar}, \citenamefont {Changdar}, \citenamefont {Ghosh}, \citenamefont {Bhowmik},\ and\ \citenamefont {Thirupathaiah}}]{Purwar_topological_Hall}%
  \BibitemOpen
  \bibfield  {author} {\bibinfo {author} {\bibfnamefont {S.}~\bibnamefont {Purwar}}, \bibinfo {author} {\bibfnamefont {S.}~\bibnamefont {Changdar}}, \bibinfo {author} {\bibfnamefont {S.}~\bibnamefont {Ghosh}}, \bibinfo {author} {\bibfnamefont {T.~K.}\ \bibnamefont {Bhowmik}},\ and\ \bibinfo {author} {\bibfnamefont {S.}~\bibnamefont {Thirupathaiah}},\ }\href {https://doi.org/10.1016/j.actamat.2024.119898} {\bibfield  {journal} {\bibinfo  {journal} {Acta Mater.}\ }\textbf {\bibinfo {volume} {271}},\ \bibinfo {pages} {119898} (\bibinfo {year} {2024}{\natexlab{a}})}\BibitemShut {NoStop}%
\bibitem [{\citenamefont {Liu}\ and\ \citenamefont {Petrovic}(2017)}]{Cr0.62Te8}%
  \BibitemOpen
  \bibfield  {author} {\bibinfo {author} {\bibfnamefont {Y.}~\bibnamefont {Liu}}\ and\ \bibinfo {author} {\bibfnamefont {C.}~\bibnamefont {Petrovic}},\ }\href {https://doi.org/10.1103/PhysRevB.96.134410} {\bibfield  {journal} {\bibinfo  {journal} {Phys. Rev. B}\ }\textbf {\bibinfo {volume} {96}},\ \bibinfo {pages} {134410} (\bibinfo {year} {2017})}\BibitemShut {NoStop}%
\bibitem [{\citenamefont {Huang}\ \emph {et~al.}(2021{\natexlab{b}})\citenamefont {Huang}, \citenamefont {Gao}, \citenamefont {Zhang}, \citenamefont {Lei}, \citenamefont {Hu}, \citenamefont {Xiang}, \citenamefont {Zeng}, \citenamefont {Fu}, \citenamefont {Zhang}, \citenamefont {Chai}, \citenamefont {Peng}, \citenamefont {Lu}, \citenamefont {Du}, \citenamefont {Chen}, \citenamefont {Zang},\ and\ \citenamefont {Xiang}}]{Cr1.2Te2}%
  \BibitemOpen
  \bibfield  {author} {\bibinfo {author} {\bibfnamefont {M.}~\bibnamefont {Huang}}, \bibinfo {author} {\bibfnamefont {L.}~\bibnamefont {Gao}}, \bibinfo {author} {\bibfnamefont {Y.}~\bibnamefont {Zhang}}, \bibinfo {author} {\bibfnamefont {X.}~\bibnamefont {Lei}}, \bibinfo {author} {\bibfnamefont {G.}~\bibnamefont {Hu}}, \bibinfo {author} {\bibfnamefont {J.}~\bibnamefont {Xiang}}, \bibinfo {author} {\bibfnamefont {H.}~\bibnamefont {Zeng}}, \bibinfo {author} {\bibfnamefont {X.}~\bibnamefont {Fu}}, \bibinfo {author} {\bibfnamefont {Z.}~\bibnamefont {Zhang}}, \bibinfo {author} {\bibfnamefont {G.}~\bibnamefont {Chai}}, \bibinfo {author} {\bibfnamefont {Y.}~\bibnamefont {Peng}}, \bibinfo {author} {\bibfnamefont {Y.}~\bibnamefont {Lu}}, \bibinfo {author} {\bibfnamefont {H.}~\bibnamefont {Du}}, \bibinfo {author} {\bibfnamefont {G.}~\bibnamefont {Chen}}, \bibinfo {author} {\bibfnamefont {J.}~\bibnamefont {Zang}},\ and\ \bibinfo {author} {\bibfnamefont {B.}~\bibnamefont {Xiang}},\ }\href
  {https://doi.org/10.1021/acs.nanolett.1c00493} {\bibfield  {journal} {\bibinfo  {journal} {Nano Lett.}\ }\textbf {\bibinfo {volume} {21}},\ \bibinfo {pages} {4280} (\bibinfo {year} {2021}{\natexlab{b}})}\BibitemShut {NoStop}%
\bibitem [{\citenamefont {Liu}\ \emph {et~al.}(2022)\citenamefont {Liu}, \citenamefont {Ding}, \citenamefont {Liang}, \citenamefont {Li}, \citenamefont {Yao},\ and\ \citenamefont {Wang}}]{Cr0.87Te}%
  \BibitemOpen
  \bibfield  {author} {\bibinfo {author} {\bibfnamefont {J.}~\bibnamefont {Liu}}, \bibinfo {author} {\bibfnamefont {B.}~\bibnamefont {Ding}}, \bibinfo {author} {\bibfnamefont {J.}~\bibnamefont {Liang}}, \bibinfo {author} {\bibfnamefont {X.}~\bibnamefont {Li}}, \bibinfo {author} {\bibfnamefont {Y.}~\bibnamefont {Yao}},\ and\ \bibinfo {author} {\bibfnamefont {W.}~\bibnamefont {Wang}},\ }\href {https://doi.org/10.1021/acsnano.2c02928} {\bibfield  {journal} {\bibinfo  {journal} {ACS Nano}\ }\textbf {\bibinfo {volume} {16}},\ \bibinfo {pages} {13911} (\bibinfo {year} {2022})}\BibitemShut {NoStop}%
\bibitem [{\citenamefont {Li}\ \emph {et~al.}(2022)\citenamefont {Li}, \citenamefont {Liu}, \citenamefont {Jiang}, \citenamefont {Jin}, \citenamefont {Pei}, \citenamefont {Wen}, \citenamefont {Yue},\ and\ \citenamefont {Wang}}]{Cr1-deltaTe}%
  \BibitemOpen
  \bibfield  {author} {\bibinfo {author} {\bibfnamefont {C.}~\bibnamefont {Li}}, \bibinfo {author} {\bibfnamefont {K.}~\bibnamefont {Liu}}, \bibinfo {author} {\bibfnamefont {D.}~\bibnamefont {Jiang}}, \bibinfo {author} {\bibfnamefont {C.}~\bibnamefont {Jin}}, \bibinfo {author} {\bibfnamefont {T.}~\bibnamefont {Pei}}, \bibinfo {author} {\bibfnamefont {T.}~\bibnamefont {Wen}}, \bibinfo {author} {\bibfnamefont {B.}~\bibnamefont {Yue}},\ and\ \bibinfo {author} {\bibfnamefont {Y.}~\bibnamefont {Wang}},\ }\href {https://doi.org/10.1021/acs.inorgchem.2c02288} {\bibfield  {journal} {\bibinfo  {journal} {Inorg. Chem.}\ }\textbf {\bibinfo {volume} {61}},\ \bibinfo {pages} {14641} (\bibinfo {year} {2022})}\BibitemShut {NoStop}%
\bibitem [{\citenamefont {Lee}\ \emph {et~al.}(2021)\citenamefont {Lee}, \citenamefont {Choi}, \citenamefont {Kim}, \citenamefont {Kim}, \citenamefont {Jeong}, \citenamefont {Lee}, \citenamefont {Park}, \citenamefont {Jo}, \citenamefont {Lee}, \citenamefont {Choi}, \citenamefont {Cho}, \citenamefont {Lee}, \citenamefont {Kim}, \citenamefont {Kim}, \citenamefont {Lee}, \citenamefont {Heo}, \citenamefont {Chang}, \citenamefont {Li}, \citenamefont {Chittari}, \citenamefont {Jung},\ and\ \citenamefont {Chang}}]{Cr2Te3}%
  \BibitemOpen
  \bibfield  {author} {\bibinfo {author} {\bibfnamefont {I.~H.}\ \bibnamefont {Lee}}, \bibinfo {author} {\bibfnamefont {B.~K.}\ \bibnamefont {Choi}}, \bibinfo {author} {\bibfnamefont {H.~J.}\ \bibnamefont {Kim}}, \bibinfo {author} {\bibfnamefont {M.~J.}\ \bibnamefont {Kim}}, \bibinfo {author} {\bibfnamefont {H.~Y.}\ \bibnamefont {Jeong}}, \bibinfo {author} {\bibfnamefont {J.~H.}\ \bibnamefont {Lee}}, \bibinfo {author} {\bibfnamefont {S.-Y.}\ \bibnamefont {Park}}, \bibinfo {author} {\bibfnamefont {Y.}~\bibnamefont {Jo}}, \bibinfo {author} {\bibfnamefont {C.}~\bibnamefont {Lee}}, \bibinfo {author} {\bibfnamefont {J.~W.}\ \bibnamefont {Choi}}, \bibinfo {author} {\bibfnamefont {S.~W.}\ \bibnamefont {Cho}}, \bibinfo {author} {\bibfnamefont {S.}~\bibnamefont {Lee}}, \bibinfo {author} {\bibfnamefont {Y.}~\bibnamefont {Kim}}, \bibinfo {author} {\bibfnamefont {B.~H.}\ \bibnamefont {Kim}}, \bibinfo {author} {\bibfnamefont {K.~J.}\ \bibnamefont {Lee}}, \bibinfo {author} {\bibfnamefont {J.~E.}\ \bibnamefont {Heo}},
  \bibinfo {author} {\bibfnamefont {S.~H.}\ \bibnamefont {Chang}}, \bibinfo {author} {\bibfnamefont {F.}~\bibnamefont {Li}}, \bibinfo {author} {\bibfnamefont {B.~L.}\ \bibnamefont {Chittari}}, \bibinfo {author} {\bibfnamefont {J.}~\bibnamefont {Jung}},\ and\ \bibinfo {author} {\bibfnamefont {Y.~J.}\ \bibnamefont {Chang}},\ }\href {https://doi.org/10.1021/acsanm.1c00391} {\bibfield  {journal} {\bibinfo  {journal} {ACS Appl. Nano Mater.}\ }\textbf {\bibinfo {volume} {4}},\ \bibinfo {pages} {4810} (\bibinfo {year} {2021})}\BibitemShut {NoStop}%
\bibitem [{\citenamefont {Wang}\ \emph {et~al.}(2019)\citenamefont {Wang}, \citenamefont {Yan}, \citenamefont {Li}, \citenamefont {Wang}, \citenamefont {Song}, \citenamefont {Song}, \citenamefont {Li}, \citenamefont {Chen}, \citenamefont {Qin}, \citenamefont {Ling}, \citenamefont {Du}, \citenamefont {Cao}, \citenamefont {Luo}, \citenamefont {Xiong},\ and\ \citenamefont {Sun}}]{Cr5Te}%
  \BibitemOpen
  \bibfield  {author} {\bibinfo {author} {\bibfnamefont {Y.}~\bibnamefont {Wang}}, \bibinfo {author} {\bibfnamefont {J.}~\bibnamefont {Yan}}, \bibinfo {author} {\bibfnamefont {J.}~\bibnamefont {Li}}, \bibinfo {author} {\bibfnamefont {S.}~\bibnamefont {Wang}}, \bibinfo {author} {\bibfnamefont {M.}~\bibnamefont {Song}}, \bibinfo {author} {\bibfnamefont {J.}~\bibnamefont {Song}}, \bibinfo {author} {\bibfnamefont {Z.}~\bibnamefont {Li}}, \bibinfo {author} {\bibfnamefont {K.}~\bibnamefont {Chen}}, \bibinfo {author} {\bibfnamefont {Y.}~\bibnamefont {Qin}}, \bibinfo {author} {\bibfnamefont {L.}~\bibnamefont {Ling}}, \bibinfo {author} {\bibfnamefont {H.}~\bibnamefont {Du}}, \bibinfo {author} {\bibfnamefont {L.}~\bibnamefont {Cao}}, \bibinfo {author} {\bibfnamefont {X.}~\bibnamefont {Luo}}, \bibinfo {author} {\bibfnamefont {Y.}~\bibnamefont {Xiong}},\ and\ \bibinfo {author} {\bibfnamefont {Y.}~\bibnamefont {Sun}},\ }\href {https://doi.org/10.1103/PhysRevB.100.024434} {\bibfield  {journal} {\bibinfo  {journal} {Phys.
  Rev. B}\ }\textbf {\bibinfo {volume} {100}},\ \bibinfo {pages} {024434} (\bibinfo {year} {2019})}\BibitemShut {NoStop}%
\bibitem [{\citenamefont {Jiang}\ \emph {et~al.}(2020)\citenamefont {Jiang}, \citenamefont {Luo}, \citenamefont {Yan}, \citenamefont {Gao}, \citenamefont {Wang}, \citenamefont {Zhao}, \citenamefont {Sun}, \citenamefont {Si}, \citenamefont {Lu}, \citenamefont {Tong}, \citenamefont {Zhu}, \citenamefont {Song},\ and\ \citenamefont {Sun}}]{Cr5Te8}%
  \BibitemOpen
  \bibfield  {author} {\bibinfo {author} {\bibfnamefont {Z.~Z.}\ \bibnamefont {Jiang}}, \bibinfo {author} {\bibfnamefont {X.}~\bibnamefont {Luo}}, \bibinfo {author} {\bibfnamefont {J.}~\bibnamefont {Yan}}, \bibinfo {author} {\bibfnamefont {J.~J.}\ \bibnamefont {Gao}}, \bibinfo {author} {\bibfnamefont {W.}~\bibnamefont {Wang}}, \bibinfo {author} {\bibfnamefont {G.~C.}\ \bibnamefont {Zhao}}, \bibinfo {author} {\bibfnamefont {Y.}~\bibnamefont {Sun}}, \bibinfo {author} {\bibfnamefont {J.~G.}\ \bibnamefont {Si}}, \bibinfo {author} {\bibfnamefont {W.~J.}\ \bibnamefont {Lu}}, \bibinfo {author} {\bibfnamefont {P.}~\bibnamefont {Tong}}, \bibinfo {author} {\bibfnamefont {X.~B.}\ \bibnamefont {Zhu}}, \bibinfo {author} {\bibfnamefont {W.~H.}\ \bibnamefont {Song}},\ and\ \bibinfo {author} {\bibfnamefont {Y.~P.}\ \bibnamefont {Sun}},\ }\href {https://doi.org/10.1103/PhysRevB.102.144433} {\bibfield  {journal} {\bibinfo  {journal} {Phys. Rev. B}\ }\textbf {\bibinfo {volume} {102}},\ \bibinfo {pages} {144433} (\bibinfo {year}
  {2020})}\BibitemShut {NoStop}%
\bibitem [{\citenamefont {Guratinder}\ \emph {et~al.}(2026)\citenamefont {Guratinder}, \citenamefont {Romig}, \citenamefont {Mandujano}, \citenamefont {Stock},\ and\ \citenamefont {Rodriguez}}]{Cr7Te8}%
  \BibitemOpen
  \bibfield  {author} {\bibinfo {author} {\bibfnamefont {K.}~\bibnamefont {Guratinder}}, \bibinfo {author} {\bibfnamefont {T.~G.}\ \bibnamefont {Romig}}, \bibinfo {author} {\bibfnamefont {H.~C.}\ \bibnamefont {Mandujano}}, \bibinfo {author} {\bibfnamefont {C.}~\bibnamefont {Stock}},\ and\ \bibinfo {author} {\bibfnamefont {E.~E.}\ \bibnamefont {Rodriguez}},\ }\href {https://doi.org/10.1103/nfhl-8fkn} {\bibfield  {journal} {\bibinfo  {journal} {Phys. Rev. B}\ }\textbf {\bibinfo {volume} {113}},\ \bibinfo {pages} {064417} (\bibinfo {year} {2026})}\BibitemShut {NoStop}%
\bibitem [{\citenamefont {McGuire}\ \emph {et~al.}(2017)\citenamefont {McGuire}, \citenamefont {Garlea}, \citenamefont {KC}, \citenamefont {Cooper}, \citenamefont {Yan}, \citenamefont {Cao},\ and\ \citenamefont {Sales}}]{CrTe3}%
  \BibitemOpen
  \bibfield  {author} {\bibinfo {author} {\bibfnamefont {M.~A.}\ \bibnamefont {McGuire}}, \bibinfo {author} {\bibfnamefont {V.~O.}\ \bibnamefont {Garlea}}, \bibinfo {author} {\bibfnamefont {S.}~\bibnamefont {KC}}, \bibinfo {author} {\bibfnamefont {V.~R.}\ \bibnamefont {Cooper}}, \bibinfo {author} {\bibfnamefont {J.}~\bibnamefont {Yan}}, \bibinfo {author} {\bibfnamefont {H.}~\bibnamefont {Cao}},\ and\ \bibinfo {author} {\bibfnamefont {B.~C.}\ \bibnamefont {Sales}},\ }\href {https://doi.org/10.1103/PhysRevB.95.144421} {\bibfield  {journal} {\bibinfo  {journal} {Phys. Rev. B}\ }\textbf {\bibinfo {volume} {95}},\ \bibinfo {pages} {144421} (\bibinfo {year} {2017})}\BibitemShut {NoStop}%
\bibitem [{\citenamefont {Lu}\ \emph {et~al.}(2020)\citenamefont {Lu}, \citenamefont {Qiu}, \citenamefont {Xie}, \citenamefont {Yang},\ and\ \citenamefont {Zhao}}]{CrTe3Theoretical}%
  \BibitemOpen
  \bibfield  {author} {\bibinfo {author} {\bibfnamefont {Z.-W.}\ \bibnamefont {Lu}}, \bibinfo {author} {\bibfnamefont {S.-B.}\ \bibnamefont {Qiu}}, \bibinfo {author} {\bibfnamefont {W.-Q.}\ \bibnamefont {Xie}}, \bibinfo {author} {\bibfnamefont {X.-B.}\ \bibnamefont {Yang}},\ and\ \bibinfo {author} {\bibfnamefont {Y.-J.}\ \bibnamefont {Zhao}},\ }\href {https://doi.org/10.1063/1.5126246} {\bibfield  {journal} {\bibinfo  {journal} {J. Appl. Phys.}\ }\textbf {\bibinfo {volume} {127}},\ \bibinfo {pages} {033903} (\bibinfo {year} {2020})}\BibitemShut {NoStop}%
\bibitem [{\citenamefont {Ipser}\ \emph {et~al.}(1983)\citenamefont {Ipser}, \citenamefont {Komarek},\ and\ \citenamefont {Klepp}}]{CrTephase}%
  \BibitemOpen
  \bibfield  {author} {\bibinfo {author} {\bibfnamefont {H.}~\bibnamefont {Ipser}}, \bibinfo {author} {\bibfnamefont {K.~L.}\ \bibnamefont {Komarek}},\ and\ \bibinfo {author} {\bibfnamefont {K.~O.}\ \bibnamefont {Klepp}},\ }\href {https://doi.org/https://doi.org/10.1016/0022-5088(83)90493-9} {\bibfield  {journal} {\bibinfo  {journal} {J. Less Common Met.}\ }\textbf {\bibinfo {volume} {92}},\ \bibinfo {pages} {265} (\bibinfo {year} {1983})}\BibitemShut {NoStop}%
\bibitem [{\citenamefont {Hong}\ \emph {et~al.}(2025)\citenamefont {Hong}, \citenamefont {Peela}, \citenamefont {Georgescu}, \citenamefont {Fertig}, \citenamefont {Zhu},\ and\ \citenamefont {Zhang}}]{CrTeSpintronics}%
  \BibitemOpen
  \bibfield  {author} {\bibinfo {author} {\bibfnamefont {J.}~\bibnamefont {Hong}}, \bibinfo {author} {\bibfnamefont {B.}~\bibnamefont {Peela}}, \bibinfo {author} {\bibfnamefont {A.~B.}\ \bibnamefont {Georgescu}}, \bibinfo {author} {\bibfnamefont {H.~A.}\ \bibnamefont {Fertig}}, \bibinfo {author} {\bibfnamefont {H.}~\bibnamefont {Zhu}},\ and\ \bibinfo {author} {\bibfnamefont {S.}~\bibnamefont {Zhang}},\ }\href {https://doi.org/10.1103/4mqg-l8f5} {\bibfield  {journal} {\bibinfo  {journal} {Phys. Rev. Mater.}\ }\textbf {\bibinfo {volume} {9}},\ \bibinfo {pages} {094414} (\bibinfo {year} {2025})}\BibitemShut {NoStop}%
\bibitem [{\citenamefont {Purwar}\ \emph {et~al.}(2024{\natexlab{b}})\citenamefont {Purwar}, \citenamefont {Bhowmik}, \citenamefont {Rajesh}, \citenamefont {Gorai}, \citenamefont {Chittari},\ and\ \citenamefont {Thirupathaiah}}]{purwarExperimentalComputationalInsights2024}%
  \BibitemOpen
  \bibfield  {author} {\bibinfo {author} {\bibfnamefont {S.}~\bibnamefont {Purwar}}, \bibinfo {author} {\bibfnamefont {T.~K.}\ \bibnamefont {Bhowmik}}, \bibinfo {author} {\bibfnamefont {T.~M.}\ \bibnamefont {Rajesh}}, \bibinfo {author} {\bibfnamefont {A.}~\bibnamefont {Gorai}}, \bibinfo {author} {\bibfnamefont {B.~L.}\ \bibnamefont {Chittari}},\ and\ \bibinfo {author} {\bibfnamefont {S.}~\bibnamefont {Thirupathaiah}},\ }\href {https://doi.org/10.1088/1402-4896/ad5ec3} {\bibfield  {journal} {\bibinfo  {journal} {Phys. Scr.}\ }\textbf {\bibinfo {volume} {99}},\ \bibinfo {pages} {085949} (\bibinfo {year} {2024}{\natexlab{b}})}\BibitemShut {NoStop}%
\bibitem [{\citenamefont {Purwar}\ \emph {et~al.}(2024{\natexlab{c}})\citenamefont {Purwar}, \citenamefont {Bose}, \citenamefont {Low}, \citenamefont {Singh}, \citenamefont {Venkatesh}, \citenamefont {Narayan},\ and\ \citenamefont {Thirupathaiah}}]{purwarSn$_006$Cr$_3$Te$_4$SkyrmionSuperconductor2024}%
  \BibitemOpen
  \bibfield  {author} {\bibinfo {author} {\bibfnamefont {S.}~\bibnamefont {Purwar}}, \bibinfo {author} {\bibfnamefont {A.}~\bibnamefont {Bose}}, \bibinfo {author} {\bibfnamefont {A.}~\bibnamefont {Low}}, \bibinfo {author} {\bibfnamefont {S.}~\bibnamefont {Singh}}, \bibinfo {author} {\bibfnamefont {R.}~\bibnamefont {Venkatesh}}, \bibinfo {author} {\bibfnamefont {A.}~\bibnamefont {Narayan}},\ and\ \bibinfo {author} {\bibfnamefont {S.}~\bibnamefont {Thirupathaiah}},\ }\href {https://doi.org/10.1016/j.apmt.2024.102328} {\bibfield  {journal} {\bibinfo  {journal} {Appl. Mater. Today}\ }\textbf {\bibinfo {volume} {39}},\ \bibinfo {pages} {102328} (\bibinfo {year} {2024}{\natexlab{c}})},\ \Eprint {https://arxiv.org/abs/2302.05145} {2302.05145 [cond-mat]} \BibitemShut {NoStop}%
\bibitem [{\citenamefont {Purwar}\ \emph {et~al.}(2023)\citenamefont {Purwar}, \citenamefont {Low}, \citenamefont {Bose}, \citenamefont {Narayan},\ and\ \citenamefont {Thirupathaiah}}]{purwar}%
  \BibitemOpen
  \bibfield  {author} {\bibinfo {author} {\bibfnamefont {S.}~\bibnamefont {Purwar}}, \bibinfo {author} {\bibfnamefont {A.}~\bibnamefont {Low}}, \bibinfo {author} {\bibfnamefont {A.}~\bibnamefont {Bose}}, \bibinfo {author} {\bibfnamefont {A.}~\bibnamefont {Narayan}},\ and\ \bibinfo {author} {\bibfnamefont {S.}~\bibnamefont {Thirupathaiah}},\ }\href {https://doi.org/10.1103/PhysRevMaterials.7.094204} {\bibfield  {journal} {\bibinfo  {journal} {Phys. Rev. Mater.}\ }\textbf {\bibinfo {volume} {7}},\ \bibinfo {pages} {094204} (\bibinfo {year} {2023})}\BibitemShut {NoStop}%
\bibitem [{\citenamefont {Zhang}\ \emph {et~al.}(2019)\citenamefont {Zhang}, \citenamefont {Wang}, \citenamefont {Guo}, \citenamefont {Zhang}, \citenamefont {Chen},\ and\ \citenamefont {Wang}}]{zhangHighCurieTemperature2019a}%
  \BibitemOpen
  \bibfield  {author} {\bibinfo {author} {\bibfnamefont {X.}~\bibnamefont {Zhang}}, \bibinfo {author} {\bibfnamefont {B.}~\bibnamefont {Wang}}, \bibinfo {author} {\bibfnamefont {Y.}~\bibnamefont {Guo}}, \bibinfo {author} {\bibfnamefont {Y.}~\bibnamefont {Zhang}}, \bibinfo {author} {\bibfnamefont {Y.}~\bibnamefont {Chen}},\ and\ \bibinfo {author} {\bibfnamefont {J.}~\bibnamefont {Wang}},\ }\href {https://doi.org/10.1039/C9NH00038K} {\bibfield  {journal} {\bibinfo  {journal} {Nanoscale Horiz.}\ }\textbf {\bibinfo {volume} {4}},\ \bibinfo {pages} {859} (\bibinfo {year} {2019})}\BibitemShut {NoStop}%
\bibitem [{\citenamefont {Purwar}\ \emph {et~al.}(2024{\natexlab{d}})\citenamefont {Purwar}, \citenamefont {Bhowmik}, \citenamefont {Ghorai},\ and\ \citenamefont {Thirupathaiah}}]{Purwar_magnetocrystalline}%
  \BibitemOpen
  \bibfield  {author} {\bibinfo {author} {\bibfnamefont {S.}~\bibnamefont {Purwar}}, \bibinfo {author} {\bibfnamefont {T.~K.}\ \bibnamefont {Bhowmik}}, \bibinfo {author} {\bibfnamefont {S.}~\bibnamefont {Ghorai}},\ and\ \bibinfo {author} {\bibfnamefont {S.}~\bibnamefont {Thirupathaiah}},\ }\href {https://doi.org/10.1016/j.mtphys.2024.101522} {\bibfield  {journal} {\bibinfo  {journal} {Mater. Today Phys.}\ }\textbf {\bibinfo {volume} {46}},\ \bibinfo {pages} {101522} (\bibinfo {year} {2024}{\natexlab{d}})}\BibitemShut {NoStop}%
\bibitem [{\citenamefont {Bose}\ \emph {et~al.}(2025)\citenamefont {Bose}, \citenamefont {Purwar}, \citenamefont {Thirupathaiah},\ and\ \citenamefont {Narayan}}]{Bose2025}%
  \BibitemOpen
  \bibfield  {author} {\bibinfo {author} {\bibfnamefont {A.}~\bibnamefont {Bose}}, \bibinfo {author} {\bibfnamefont {S.}~\bibnamefont {Purwar}}, \bibinfo {author} {\bibfnamefont {S.}~\bibnamefont {Thirupathaiah}},\ and\ \bibinfo {author} {\bibfnamefont {A.}~\bibnamefont {Narayan}},\ }\href {https://doi.org/10.1103/PhysRevMaterials.9.044413} {\bibfield  {journal} {\bibinfo  {journal} {Phys. Rev. Mater.}\ }\textbf {\bibinfo {volume} {9}},\ \bibinfo {pages} {044413} (\bibinfo {year} {2025})}\BibitemShut {NoStop}%
\bibitem [{\citenamefont {Zhang}\ \emph {et~al.}(2023)\citenamefont {Zhang}, \citenamefont {Liu}, \citenamefont {Zhang}, \citenamefont {Yuan}, \citenamefont {Wen}, \citenamefont {Li}, \citenamefont {Zheng}, \citenamefont {Zhang}, \citenamefont {Hou}, \citenamefont {Yin}, \citenamefont {Liu}, \citenamefont {Peng},\ and\ \citenamefont {Zhang}}]{Zhang2023}%
  \BibitemOpen
  \bibfield  {author} {\bibinfo {author} {\bibfnamefont {C.}~\bibnamefont {Zhang}}, \bibinfo {author} {\bibfnamefont {C.}~\bibnamefont {Liu}}, \bibinfo {author} {\bibfnamefont {J.}~\bibnamefont {Zhang}}, \bibinfo {author} {\bibfnamefont {Y.}~\bibnamefont {Yuan}}, \bibinfo {author} {\bibfnamefont {Y.}~\bibnamefont {Wen}}, \bibinfo {author} {\bibfnamefont {Y.}~\bibnamefont {Li}}, \bibinfo {author} {\bibfnamefont {D.}~\bibnamefont {Zheng}}, \bibinfo {author} {\bibfnamefont {Q.}~\bibnamefont {Zhang}}, \bibinfo {author} {\bibfnamefont {Z.}~\bibnamefont {Hou}}, \bibinfo {author} {\bibfnamefont {G.}~\bibnamefont {Yin}}, \bibinfo {author} {\bibfnamefont {K.}~\bibnamefont {Liu}}, \bibinfo {author} {\bibfnamefont {Y.}~\bibnamefont {Peng}},\ and\ \bibinfo {author} {\bibfnamefont {X.-X.}\ \bibnamefont {Zhang}},\ }\href {https://doi.org/10.1002/adma.202205967} {\bibfield  {journal} {\bibinfo  {journal} {Adv. Mater.}\ }\textbf {\bibinfo {volume} {35}},\ \bibinfo {pages} {2205967} (\bibinfo {year} {2023})}\BibitemShut
  {NoStop}%
\bibitem [{\citenamefont {Bhartiya}\ \emph {et~al.}(2026)\citenamefont {Bhartiya}, \citenamefont {Goswami}, \citenamefont {Ng}, \citenamefont {Tian}, \citenamefont {Tucker}, \citenamefont {Aryal}, \citenamefont {Wu}, \citenamefont {Yin}, \citenamefont {Zhu}, \citenamefont {Abeykoon}, \citenamefont {Yakubu}, \citenamefont {Guchhait},\ and\ \citenamefont {Tranquada}}]{competionmagneticphase}%
  \BibitemOpen
  \bibfield  {author} {\bibinfo {author} {\bibfnamefont {V.~K.}\ \bibnamefont {Bhartiya}}, \bibinfo {author} {\bibfnamefont {A.}~\bibnamefont {Goswami}}, \bibinfo {author} {\bibfnamefont {N.}~\bibnamefont {Ng}}, \bibinfo {author} {\bibfnamefont {W.}~\bibnamefont {Tian}}, \bibinfo {author} {\bibfnamefont {M.~G.}\ \bibnamefont {Tucker}}, \bibinfo {author} {\bibfnamefont {N.}~\bibnamefont {Aryal}}, \bibinfo {author} {\bibfnamefont {L.}~\bibnamefont {Wu}}, \bibinfo {author} {\bibfnamefont {W.}~\bibnamefont {Yin}}, \bibinfo {author} {\bibfnamefont {Y.}~\bibnamefont {Zhu}}, \bibinfo {author} {\bibfnamefont {M.}~\bibnamefont {Abeykoon}}, \bibinfo {author} {\bibfnamefont {E.}~\bibnamefont {Yakubu}}, \bibinfo {author} {\bibfnamefont {S.}~\bibnamefont {Guchhait}},\ and\ \bibinfo {author} {\bibfnamefont {J.~M.}\ \bibnamefont {Tranquada}},\ }\href {https://doi.org/10.1103/zjjt-nrsc} {\bibfield  {journal} {\bibinfo  {journal} {Phys. Rev. B}\ }\textbf {\bibinfo {volume} {113}},\ \bibinfo {pages} {184406} (\bibinfo {year}
  {2026})}\BibitemShut {NoStop}%
\bibitem [{\citenamefont {Pradhan}\ \emph {et~al.}(2024)\citenamefont {Pradhan}, \citenamefont {Liu}, \citenamefont {Zheng}, \citenamefont {Song},\ and\ \citenamefont {Wu}}]{Pradhan2024}%
  \BibitemOpen
  \bibfield  {author} {\bibinfo {author} {\bibfnamefont {S.~K.}\ \bibnamefont {Pradhan}}, \bibinfo {author} {\bibfnamefont {Y.}~\bibnamefont {Liu}}, \bibinfo {author} {\bibfnamefont {F.}~\bibnamefont {Zheng}}, \bibinfo {author} {\bibfnamefont {D.}~\bibnamefont {Song}},\ and\ \bibinfo {author} {\bibfnamefont {R.}~\bibnamefont {Wu}},\ }\href {https://doi.org/10.1063/5.0231254} {\bibfield  {journal} {\bibinfo  {journal} {Appl. Phys. Lett.}\ }\textbf {\bibinfo {volume} {125}},\ \bibinfo {pages} {152402} (\bibinfo {year} {2024})}\BibitemShut {NoStop}%
\bibitem [{\citenamefont {Jena}\ \emph {et~al.}(2026)\citenamefont {Jena}, \citenamefont {Holst}, \citenamefont {Göbel}, \citenamefont {He}, \citenamefont {Hazra}, \citenamefont {Bassirian}, \citenamefont {Mohseni}, \citenamefont {Woltersdorf}, \citenamefont {Mertig}, \citenamefont {Meyerheim}, \citenamefont {Felser},\ and\ \citenamefont {Parkin}}]{Jena2026}%
  \BibitemOpen
  \bibfield  {author} {\bibinfo {author} {\bibfnamefont {J.}~\bibnamefont {Jena}}, \bibinfo {author} {\bibfnamefont {K.}~\bibnamefont {Holst}}, \bibinfo {author} {\bibfnamefont {B.}~\bibnamefont {Göbel}}, \bibinfo {author} {\bibfnamefont {Y.}~\bibnamefont {He}}, \bibinfo {author} {\bibfnamefont {B.~K.}\ \bibnamefont {Hazra}}, \bibinfo {author} {\bibfnamefont {P.}~\bibnamefont {Bassirian}}, \bibinfo {author} {\bibfnamefont {K.}~\bibnamefont {Mohseni}}, \bibinfo {author} {\bibfnamefont {G.}~\bibnamefont {Woltersdorf}}, \bibinfo {author} {\bibfnamefont {I.}~\bibnamefont {Mertig}}, \bibinfo {author} {\bibfnamefont {H.}~\bibnamefont {Meyerheim}}, \bibinfo {author} {\bibfnamefont {C.}~\bibnamefont {Felser}},\ and\ \bibinfo {author} {\bibfnamefont {S.~S.~P.}\ \bibnamefont {Parkin}},\ }\href {https://doi.org/10.1038/s43246-026-01336-1} {\bibfield  {journal} {\bibinfo  {journal} {Commun. Mater.}\ }\textbf {\bibinfo {volume} {7}},\ \bibinfo {pages} {210} (\bibinfo {year} {2026})}\BibitemShut {NoStop}%
\bibitem [{\citenamefont {Mattern}\ \emph {et~al.}(2023)\citenamefont {Mattern}, \citenamefont {Pudell}, \citenamefont {Dumesnil}, \citenamefont {{von Reppert}},\ and\ \citenamefont {Bargheer}}]{Matias}%
  \BibitemOpen
  \bibfield  {author} {\bibinfo {author} {\bibfnamefont {M.}~\bibnamefont {Mattern}}, \bibinfo {author} {\bibfnamefont {J.-E.}\ \bibnamefont {Pudell}}, \bibinfo {author} {\bibfnamefont {K.}~\bibnamefont {Dumesnil}}, \bibinfo {author} {\bibfnamefont {A.}~\bibnamefont {{von Reppert}}},\ and\ \bibinfo {author} {\bibfnamefont {M.}~\bibnamefont {Bargheer}},\ }\href {https://doi.org/10.1016/j.pacs.2023.100463} {\bibfield  {journal} {\bibinfo  {journal} {Photoacoustics}\ }\textbf {\bibinfo {volume} {30}},\ \bibinfo {pages} {100463} (\bibinfo {year} {2023})}\BibitemShut {NoStop}%
\bibitem [{\citenamefont {Scherbakov}\ \emph {et~al.}(2010)\citenamefont {Scherbakov}, \citenamefont {Salasyuk}, \citenamefont {Akimov}, \citenamefont {Liu}, \citenamefont {Bombeck}, \citenamefont {Br\"uggemann}, \citenamefont {Yakovlev}, \citenamefont {Sapega}, \citenamefont {Furdyna},\ and\ \citenamefont {Bayer}}]{GaMnAs_Strain_driven_magnetization}%
  \BibitemOpen
  \bibfield  {author} {\bibinfo {author} {\bibfnamefont {A.~V.}\ \bibnamefont {Scherbakov}}, \bibinfo {author} {\bibfnamefont {A.~S.}\ \bibnamefont {Salasyuk}}, \bibinfo {author} {\bibfnamefont {A.~V.}\ \bibnamefont {Akimov}}, \bibinfo {author} {\bibfnamefont {X.}~\bibnamefont {Liu}}, \bibinfo {author} {\bibfnamefont {M.}~\bibnamefont {Bombeck}}, \bibinfo {author} {\bibfnamefont {C.}~\bibnamefont {Br\"uggemann}}, \bibinfo {author} {\bibfnamefont {D.~R.}\ \bibnamefont {Yakovlev}}, \bibinfo {author} {\bibfnamefont {V.~F.}\ \bibnamefont {Sapega}}, \bibinfo {author} {\bibfnamefont {J.~K.}\ \bibnamefont {Furdyna}},\ and\ \bibinfo {author} {\bibfnamefont {M.}~\bibnamefont {Bayer}},\ }\href {https://doi.org/10.1103/PhysRevLett.105.117204} {\bibfield  {journal} {\bibinfo  {journal} {Phys. Rev. Lett.}\ }\textbf {\bibinfo {volume} {105}},\ \bibinfo {pages} {117204} (\bibinfo {year} {2010})}\BibitemShut {NoStop}%
\bibitem [{\citenamefont {Kim}\ \emph {et~al.}(2012)\citenamefont {Kim}, \citenamefont {Vomir},\ and\ \citenamefont {Bigot}}]{Ni_Magnetoacoustic}%
  \BibitemOpen
  \bibfield  {author} {\bibinfo {author} {\bibfnamefont {J.-W.}\ \bibnamefont {Kim}}, \bibinfo {author} {\bibfnamefont {M.}~\bibnamefont {Vomir}},\ and\ \bibinfo {author} {\bibfnamefont {J.-Y.}\ \bibnamefont {Bigot}},\ }\href {https://doi.org/10.1103/PhysRevLett.109.166601} {\bibfield  {journal} {\bibinfo  {journal} {Phys. Rev. Lett.}\ }\textbf {\bibinfo {volume} {109}},\ \bibinfo {pages} {166601} (\bibinfo {year} {2012})}\BibitemShut {NoStop}%
\bibitem [{\citenamefont {Shimada}\ \emph {et~al.}(1996)\citenamefont {Shimada}, \citenamefont {Saitoh}, \citenamefont {Namatame}, \citenamefont {Fujimori}, \citenamefont {Ishida}, \citenamefont {Asano}, \citenamefont {Matoba},\ and\ \citenamefont {Anzai}}]{Shimada1996}%
  \BibitemOpen
  \bibfield  {author} {\bibinfo {author} {\bibfnamefont {K.}~\bibnamefont {Shimada}}, \bibinfo {author} {\bibfnamefont {T.}~\bibnamefont {Saitoh}}, \bibinfo {author} {\bibfnamefont {H.}~\bibnamefont {Namatame}}, \bibinfo {author} {\bibfnamefont {A.}~\bibnamefont {Fujimori}}, \bibinfo {author} {\bibfnamefont {S.}~\bibnamefont {Ishida}}, \bibinfo {author} {\bibfnamefont {S.}~\bibnamefont {Asano}}, \bibinfo {author} {\bibfnamefont {M.}~\bibnamefont {Matoba}},\ and\ \bibinfo {author} {\bibfnamefont {S.}~\bibnamefont {Anzai}},\ }\href {https://doi.org/10.1103/PhysRevB.53.7673} {\bibfield  {journal} {\bibinfo  {journal} {Phys. Rev. B}\ }\textbf {\bibinfo {volume} {53}},\ \bibinfo {pages} {7673} (\bibinfo {year} {1996})}\BibitemShut {NoStop}%
\bibitem [{\citenamefont {Shu}\ \emph {et~al.}(2023)\citenamefont {Shu}, \citenamefont {Wang}, \citenamefont {Jo}, \citenamefont {Jozwiak}, \citenamefont {Bostwick}, \citenamefont {Rotenberg}, \citenamefont {Xie},\ and\ \citenamefont {Kong}}]{Intercalationeffect}%
  \BibitemOpen
  \bibfield  {author} {\bibinfo {author} {\bibfnamefont {Z.}~\bibnamefont {Shu}}, \bibinfo {author} {\bibfnamefont {H.}~\bibnamefont {Wang}}, \bibinfo {author} {\bibfnamefont {N.~H.}\ \bibnamefont {Jo}}, \bibinfo {author} {\bibfnamefont {C.}~\bibnamefont {Jozwiak}}, \bibinfo {author} {\bibfnamefont {A.}~\bibnamefont {Bostwick}}, \bibinfo {author} {\bibfnamefont {E.}~\bibnamefont {Rotenberg}}, \bibinfo {author} {\bibfnamefont {W.}~\bibnamefont {Xie}},\ and\ \bibinfo {author} {\bibfnamefont {T.}~\bibnamefont {Kong}},\ }\href {https://doi.org/10.1103/PhysRevMaterials.7.044406} {\bibfield  {journal} {\bibinfo  {journal} {Phys. Rev. Mater.}\ }\textbf {\bibinfo {volume} {7}},\ \bibinfo {pages} {044406} (\bibinfo {year} {2023})}\BibitemShut {NoStop}%
\bibitem [{\citenamefont {Wang}\ \emph {et~al.}(2010)\citenamefont {Wang}, \citenamefont {Nie}, \citenamefont {Li}, \citenamefont {Clinite}, \citenamefont {Clark},\ and\ \citenamefont {Cao}}]{Wang2010}%
  \BibitemOpen
  \bibfield  {author} {\bibinfo {author} {\bibfnamefont {X.}~\bibnamefont {Wang}}, \bibinfo {author} {\bibfnamefont {S.}~\bibnamefont {Nie}}, \bibinfo {author} {\bibfnamefont {J.}~\bibnamefont {Li}}, \bibinfo {author} {\bibfnamefont {R.}~\bibnamefont {Clinite}}, \bibinfo {author} {\bibfnamefont {J.~E.}\ \bibnamefont {Clark}},\ and\ \bibinfo {author} {\bibfnamefont {J.}~\bibnamefont {Cao}},\ }\href {https://doi.org/10.1103/PhysRevB.81.220301} {\bibfield  {journal} {\bibinfo  {journal} {Phys. Rev. B}\ }\textbf {\bibinfo {volume} {81}},\ \bibinfo {pages} {220301(R)} (\bibinfo {year} {2010})}\BibitemShut {NoStop}%
\bibitem [{\citenamefont {Sahu}\ \emph {et~al.}(2026)\citenamefont {Sahu}, \citenamefont {Chauhan}, \citenamefont {Ghosh}, \citenamefont {Routh}, \citenamefont {Puranik}, \citenamefont {Thirupathaiah}, \citenamefont {Lal}, \citenamefont {Prabhu}, \citenamefont {Mitra},\ and\ \citenamefont {Kamaraju}}]{Sahu2026}%
  \BibitemOpen
  \bibfield  {author} {\bibinfo {author} {\bibfnamefont {S.}~\bibnamefont {Sahu}}, \bibinfo {author} {\bibfnamefont {A.}~\bibnamefont {Chauhan}}, \bibinfo {author} {\bibfnamefont {P.}~\bibnamefont {Ghosh}}, \bibinfo {author} {\bibfnamefont {S.}~\bibnamefont {Routh}}, \bibinfo {author} {\bibfnamefont {R.}~\bibnamefont {Puranik}}, \bibinfo {author} {\bibfnamefont {S.}~\bibnamefont {Thirupathaiah}}, \bibinfo {author} {\bibfnamefont {S.}~\bibnamefont {Lal}}, \bibinfo {author} {\bibfnamefont {S.}~\bibnamefont {Prabhu}}, \bibinfo {author} {\bibfnamefont {C.}~\bibnamefont {Mitra}},\ and\ \bibinfo {author} {\bibfnamefont {N.}~\bibnamefont {Kamaraju}},\ }\href {https://doi.org/10.1103/vr4z-b3ky} {\bibfield  {journal} {\bibinfo  {journal} {Phys. Rev. B}\ }\textbf {\bibinfo {volume} {114}},\ \bibinfo {pages} {014413} (\bibinfo {year} {2026})}\BibitemShut {NoStop}%
\bibitem [{\citenamefont {Tomoda}\ \emph {et~al.}(2023)\citenamefont {Tomoda}, \citenamefont {Kubota}, \citenamefont {Matsuda}, \citenamefont {Sugawara},\ and\ \citenamefont {Wright}}]{Sound_velocity1}%
  \BibitemOpen
  \bibfield  {author} {\bibinfo {author} {\bibfnamefont {M.}~\bibnamefont {Tomoda}}, \bibinfo {author} {\bibfnamefont {A.}~\bibnamefont {Kubota}}, \bibinfo {author} {\bibfnamefont {O.}~\bibnamefont {Matsuda}}, \bibinfo {author} {\bibfnamefont {Y.}~\bibnamefont {Sugawara}},\ and\ \bibinfo {author} {\bibfnamefont {O.~B.}\ \bibnamefont {Wright}},\ }\href {https://doi.org/10.1016/j.pacs.2023.100486} {\bibfield  {journal} {\bibinfo  {journal} {Photoacoustics}\ }\textbf {\bibinfo {volume} {31}},\ \bibinfo {pages} {100486} (\bibinfo {year} {2023})}\BibitemShut {NoStop}%
\bibitem [{\citenamefont {Gusev}\ and\ \citenamefont {Ruello}(2018)}]{Sound_velocity2}%
  \BibitemOpen
  \bibfield  {author} {\bibinfo {author} {\bibfnamefont {V.~E.}\ \bibnamefont {Gusev}}\ and\ \bibinfo {author} {\bibfnamefont {P.}~\bibnamefont {Ruello}},\ }\href {https://doi.org/10.1063/1.5017241} {\bibfield  {journal} {\bibinfo  {journal} {Appl. Phys. Rev.}\ }\textbf {\bibinfo {volume} {5}},\ \bibinfo {pages} {031101} (\bibinfo {year} {2018})}\BibitemShut {NoStop}%
\bibitem [{\citenamefont {Sato}\ \emph {et~al.}(1988)\citenamefont {Sato}, \citenamefont {Aman},\ and\ \citenamefont {Hirai}}]{Sato1988}%
  \BibitemOpen
  \bibfield  {author} {\bibinfo {author} {\bibfnamefont {K.}~\bibnamefont {Sato}}, \bibinfo {author} {\bibfnamefont {Y.}~\bibnamefont {Aman}},\ and\ \bibinfo {author} {\bibfnamefont {M.}~\bibnamefont {Hirai}},\ }\href {https://doi.org/10.1051/jphyscol:1988893} {\bibfield  {journal} {\bibinfo  {journal} {J. Phys. Colloq.}\ }\textbf {\bibinfo {volume} {49}},\ \bibinfo {pages} {C8} (\bibinfo {year} {1988})}\BibitemShut {NoStop}%
\bibitem [{\citenamefont {Thomsen}\ \emph {et~al.}(1986)\citenamefont {Thomsen}, \citenamefont {Grahn}, \citenamefont {Maris},\ and\ \citenamefont {Tauc}}]{Thomsen1986}%
  \BibitemOpen
  \bibfield  {author} {\bibinfo {author} {\bibfnamefont {C.}~\bibnamefont {Thomsen}}, \bibinfo {author} {\bibfnamefont {H.~T.}\ \bibnamefont {Grahn}}, \bibinfo {author} {\bibfnamefont {H.~J.}\ \bibnamefont {Maris}},\ and\ \bibinfo {author} {\bibfnamefont {J.}~\bibnamefont {Tauc}},\ }\href {https://doi.org/10.1103/PhysRevB.34.4129} {\bibfield  {journal} {\bibinfo  {journal} {Phys. Rev. B}\ }\textbf {\bibinfo {volume} {34}},\ \bibinfo {pages} {4129} (\bibinfo {year} {1986})}\BibitemShut {NoStop}%
\bibitem [{\citenamefont {Eto}\ \emph {et~al.}(2001)\citenamefont {Eto}, \citenamefont {Ishizuka}, \citenamefont {Endo}, \citenamefont {Kanomata},\ and\ \citenamefont {Kikegawa}}]{ETO200116}%
  \BibitemOpen
  \bibfield  {author} {\bibinfo {author} {\bibfnamefont {T.}~\bibnamefont {Eto}}, \bibinfo {author} {\bibfnamefont {M.}~\bibnamefont {Ishizuka}}, \bibinfo {author} {\bibfnamefont {S.}~\bibnamefont {Endo}}, \bibinfo {author} {\bibfnamefont {T.}~\bibnamefont {Kanomata}},\ and\ \bibinfo {author} {\bibfnamefont {T.}~\bibnamefont {Kikegawa}},\ }\href {https://doi.org/10.1016/S0925-8388(00)01237-8} {\bibfield  {journal} {\bibinfo  {journal} {J. Alloys Compd.}\ }\textbf {\bibinfo {volume} {315}},\ \bibinfo {pages} {16} (\bibinfo {year} {2001})}\BibitemShut {NoStop}%
\bibitem [{\citenamefont {Šiškins}\ \emph {et~al.}(2022)\citenamefont {Šiškins}, \citenamefont {Kurdi}, \citenamefont {Lee}, \citenamefont {Slotboom}, \citenamefont {Xing}, \citenamefont {Mañas-Valero}, \citenamefont {Coronado}, \citenamefont {Jia}, \citenamefont {Han}, \citenamefont {{van der Sar}},\ and\ \citenamefont {{van der Zant}}}]{siskins2022}%
  \BibitemOpen
  \bibfield  {author} {\bibinfo {author} {\bibfnamefont {M.}~\bibnamefont {Šiškins}}, \bibinfo {author} {\bibfnamefont {S.}~\bibnamefont {Kurdi}}, \bibinfo {author} {\bibfnamefont {M.}~\bibnamefont {Lee}}, \bibinfo {author} {\bibfnamefont {B.~J.~M.}\ \bibnamefont {Slotboom}}, \bibinfo {author} {\bibfnamefont {W.}~\bibnamefont {Xing}}, \bibinfo {author} {\bibfnamefont {S.}~\bibnamefont {Mañas-Valero}}, \bibinfo {author} {\bibfnamefont {E.}~\bibnamefont {Coronado}}, \bibinfo {author} {\bibfnamefont {S.}~\bibnamefont {Jia}}, \bibinfo {author} {\bibfnamefont {W.}~\bibnamefont {Han}}, \bibinfo {author} {\bibfnamefont {T.}~\bibnamefont {{van der Sar}}},\ and\ \bibinfo {author} {\bibfnamefont {H.~S.~J.}\ \bibnamefont {{van der Zant}}},\ }\href {https://doi.org/10.1038/s41699-022-00315-7} {\bibfield  {journal} {\bibinfo  {journal} {npj 2D Mater. Appl.}\ }\textbf {\bibinfo {volume} {6}},\ \bibinfo {pages} {41} (\bibinfo {year} {2022})}\BibitemShut {NoStop}%
\bibitem [{\citenamefont {Fujisawa}\ \emph {et~al.}(2020)\citenamefont {Fujisawa}, \citenamefont {Pardo-Almanza}, \citenamefont {Garland}, \citenamefont {Yamagami}, \citenamefont {Zhu}, \citenamefont {Chen}, \citenamefont {Araki}, \citenamefont {Takeda}, \citenamefont {Kobayashi}, \citenamefont {Takeda}, \citenamefont {Hsu}, \citenamefont {Chuang}, \citenamefont {Laskowski}, \citenamefont {Khoo}, \citenamefont {Soumyanarayanan},\ and\ \citenamefont {Okada}}]{Fujisawa}%
  \BibitemOpen
  \bibfield  {author} {\bibinfo {author} {\bibfnamefont {Y.}~\bibnamefont {Fujisawa}}, \bibinfo {author} {\bibfnamefont {M.}~\bibnamefont {Pardo-Almanza}}, \bibinfo {author} {\bibfnamefont {J.}~\bibnamefont {Garland}}, \bibinfo {author} {\bibfnamefont {K.}~\bibnamefont {Yamagami}}, \bibinfo {author} {\bibfnamefont {X.}~\bibnamefont {Zhu}}, \bibinfo {author} {\bibfnamefont {X.}~\bibnamefont {Chen}}, \bibinfo {author} {\bibfnamefont {K.}~\bibnamefont {Araki}}, \bibinfo {author} {\bibfnamefont {T.}~\bibnamefont {Takeda}}, \bibinfo {author} {\bibfnamefont {M.}~\bibnamefont {Kobayashi}}, \bibinfo {author} {\bibfnamefont {Y.}~\bibnamefont {Takeda}}, \bibinfo {author} {\bibfnamefont {C.~H.}\ \bibnamefont {Hsu}}, \bibinfo {author} {\bibfnamefont {F.~C.}\ \bibnamefont {Chuang}}, \bibinfo {author} {\bibfnamefont {R.}~\bibnamefont {Laskowski}}, \bibinfo {author} {\bibfnamefont {K.~H.}\ \bibnamefont {Khoo}}, \bibinfo {author} {\bibfnamefont {A.}~\bibnamefont {Soumyanarayanan}},\ and\ \bibinfo {author} {\bibfnamefont
  {Y.}~\bibnamefont {Okada}},\ }\href {https://doi.org/10.1103/PhysRevMaterials.4.114001} {\bibfield  {journal} {\bibinfo  {journal} {Phys. Rev. Mater.}\ }\textbf {\bibinfo {volume} {4}},\ \bibinfo {pages} {114001} (\bibinfo {year} {2020})}\BibitemShut {NoStop}%
\bibitem [{\citenamefont {Lee}\ \emph {et~al.}(2012)\citenamefont {Lee}, \citenamefont {Yuan}, \citenamefont {Lal}, \citenamefont {Joe}, \citenamefont {Gan}, \citenamefont {Smadici}, \citenamefont {Finkelstein}, \citenamefont {Feng}, \citenamefont {Rusydi}, \citenamefont {Goldbart}, \citenamefont {Lance~Cooper},\ and\ \citenamefont {Abbamonte}}]{lee2012}%
  \BibitemOpen
  \bibfield  {author} {\bibinfo {author} {\bibfnamefont {J.~C.~T.}\ \bibnamefont {Lee}}, \bibinfo {author} {\bibfnamefont {S.}~\bibnamefont {Yuan}}, \bibinfo {author} {\bibfnamefont {S.}~\bibnamefont {Lal}}, \bibinfo {author} {\bibfnamefont {Y.~I.}\ \bibnamefont {Joe}}, \bibinfo {author} {\bibfnamefont {Y.}~\bibnamefont {Gan}}, \bibinfo {author} {\bibfnamefont {S.}~\bibnamefont {Smadici}}, \bibinfo {author} {\bibfnamefont {K.}~\bibnamefont {Finkelstein}}, \bibinfo {author} {\bibfnamefont {Y.}~\bibnamefont {Feng}}, \bibinfo {author} {\bibfnamefont {A.}~\bibnamefont {Rusydi}}, \bibinfo {author} {\bibfnamefont {P.~M.}\ \bibnamefont {Goldbart}}, \bibinfo {author} {\bibfnamefont {S.}~\bibnamefont {Lance~Cooper}},\ and\ \bibinfo {author} {\bibfnamefont {P.}~\bibnamefont {Abbamonte}},\ }\href {https://doi.org/10.1038/nphys2117} {\bibfield  {journal} {\bibinfo  {journal} {Nat. Phys.}\ }\textbf {\bibinfo {volume} {8}},\ \bibinfo {pages} {63} (\bibinfo {year} {2012})}\BibitemShut {NoStop}%
\bibitem [{\citenamefont {Granado}\ \emph {et~al.}(1999)\citenamefont {Granado}, \citenamefont {Garc\'{\i}a}, \citenamefont {Sanjurjo}, \citenamefont {Rettori}, \citenamefont {Torriani}, \citenamefont {Prado}, \citenamefont {S\'anchez}, \citenamefont {Caneiro},\ and\ \citenamefont {Oseroff}}]{Softening_Bystretching}%
  \BibitemOpen
  \bibfield  {author} {\bibinfo {author} {\bibfnamefont {E.}~\bibnamefont {Granado}}, \bibinfo {author} {\bibfnamefont {A.}~\bibnamefont {Garc\'{\i}a}}, \bibinfo {author} {\bibfnamefont {J.~A.}\ \bibnamefont {Sanjurjo}}, \bibinfo {author} {\bibfnamefont {C.}~\bibnamefont {Rettori}}, \bibinfo {author} {\bibfnamefont {I.}~\bibnamefont {Torriani}}, \bibinfo {author} {\bibfnamefont {F.}~\bibnamefont {Prado}}, \bibinfo {author} {\bibfnamefont {R.~D.}\ \bibnamefont {S\'anchez}}, \bibinfo {author} {\bibfnamefont {A.}~\bibnamefont {Caneiro}},\ and\ \bibinfo {author} {\bibfnamefont {S.~B.}\ \bibnamefont {Oseroff}},\ }\href {https://doi.org/10.1103/PhysRevB.60.11879} {\bibfield  {journal} {\bibinfo  {journal} {Phys. Rev. B}\ }\textbf {\bibinfo {volume} {60}},\ \bibinfo {pages} {11879} (\bibinfo {year} {1999})}\BibitemShut {NoStop}%
\bibitem [{\citenamefont {Meskine}\ \emph {et~al.}(2001)\citenamefont {Meskine}, \citenamefont {K{\"o}nig},\ and\ \citenamefont {Satpathy}}]{Meskine}%
  \BibitemOpen
  \bibfield  {author} {\bibinfo {author} {\bibfnamefont {H.}~\bibnamefont {Meskine}}, \bibinfo {author} {\bibfnamefont {H.}~\bibnamefont {K{\"o}nig}},\ and\ \bibinfo {author} {\bibfnamefont {S.}~\bibnamefont {Satpathy}},\ }\href {https://doi.org/10.1103/PhysRevB.64.094433} {\bibfield  {journal} {\bibinfo  {journal} {Phys. Rev. B}\ }\textbf {\bibinfo {volume} {64}},\ \bibinfo {pages} {094433} (\bibinfo {year} {2001})}\BibitemShut {NoStop}%
\bibitem [{\citenamefont {SS}\ and\ \citenamefont {Bansal}(2025)}]{SS}%
  \BibitemOpen
  \bibfield  {author} {\bibinfo {author} {\bibfnamefont {J.}~\bibnamefont {SS}}\ and\ \bibinfo {author} {\bibfnamefont {D.}~\bibnamefont {Bansal}},\ }\href {https://doi.org/10.1103/9hqc-m87l} {\bibfield  {journal} {\bibinfo  {journal} {Phys. Rev. B}\ }\textbf {\bibinfo {volume} {112}},\ \bibinfo {pages} {214419} (\bibinfo {year} {2025})}\BibitemShut {NoStop}%
\end{thebibliography}%


\begin{thebibliography}{16}%
\makeatletter
\providecommand \@ifxundefined [1]{%
 \@ifx{#1\undefined}
}%
\providecommand \@ifnum [1]{%
 \ifnum #1\expandafter \@firstoftwo
 \else \expandafter \@secondoftwo
 \fi
}%
\providecommand \@ifx [1]{%
 \ifx #1\expandafter \@firstoftwo
 \else \expandafter \@secondoftwo
 \fi
}%
\providecommand \natexlab [1]{#1}%
\providecommand \enquote  [1]{``#1''}%
\providecommand \bibnamefont  [1]{#1}%
\providecommand \bibfnamefont [1]{#1}%
\providecommand \citenamefont [1]{#1}%
\providecommand \href@noop [0]{\@secondoftwo}%
\providecommand \href [0]{\begingroup \@sanitize@url \@href}%
\providecommand \@href[1]{\@@startlink{#1}\@@href}%
\providecommand \@@href[1]{\endgroup#1\@@endlink}%
\providecommand \@sanitize@url [0]{\catcode `\\12\catcode `\$12\catcode `\&12\catcode `\#12\catcode `\^12\catcode `\_12\catcode `\%12\relax}%
\providecommand \@@startlink[1]{}%
\providecommand \@@endlink[0]{}%
\providecommand \url  [0]{\begingroup\@sanitize@url \@url }%
\providecommand \@url [1]{\endgroup\@href {#1}{\urlprefix }}%
\providecommand \urlprefix  [0]{URL }%
\providecommand \Eprint [0]{\href }%
\providecommand \doibase [0]{https://doi.org/}%
\providecommand \selectlanguage [0]{\@gobble}%
\providecommand \bibinfo  [0]{\@secondoftwo}%
\providecommand \bibfield  [0]{\@secondoftwo}%
\providecommand \translation [1]{[#1]}%
\providecommand \BibitemOpen [0]{}%
\providecommand \bibitemStop [0]{}%
\providecommand \bibitemNoStop [0]{.\EOS\space}%
\providecommand \EOS [0]{\spacefactor3000\relax}%
\providecommand \BibitemShut  [1]{\csname bibitem#1\endcsname}%
\let\auto@bib@innerbib\@empty
\bibitem [{\citenamefont {Purwar}\ \emph {et~al.}(2023)\citenamefont {Purwar}, \citenamefont {Low}, \citenamefont {Bose}, \citenamefont {Narayan},\ and\ \citenamefont {Thirupathaiah}}]{purwar}%
  \BibitemOpen
  \bibfield  {author} {\bibinfo {author} {\bibfnamefont {S.}~\bibnamefont {Purwar}}, \bibinfo {author} {\bibfnamefont {A.}~\bibnamefont {Low}}, \bibinfo {author} {\bibfnamefont {A.}~\bibnamefont {Bose}}, \bibinfo {author} {\bibfnamefont {A.}~\bibnamefont {Narayan}},\ and\ \bibinfo {author} {\bibfnamefont {S.}~\bibnamefont {Thirupathaiah}},\ }\href {https://doi.org/10.1103/PhysRevMaterials.7.094204} {\bibfield  {journal} {\bibinfo  {journal} {Phys. Rev. Mater.}\ }\textbf {\bibinfo {volume} {7}},\ \bibinfo {pages} {094204} (\bibinfo {year} {2023})}\BibitemShut {NoStop}%
\bibitem [{\citenamefont {Mishra}\ \emph {et~al.}(2026)\citenamefont {Mishra}, \citenamefont {Chakraborty}, \citenamefont {Mukherjee}, \citenamefont {Sahu}, \citenamefont {Mukherjee}, \citenamefont {Purwar}, \citenamefont {Bhunia}, \citenamefont {Thirupathaiah}, \citenamefont {Liermann}, \citenamefont {Raj},\ and\ \citenamefont {Mukherjee}}]{Raman_ref1}%
  \BibitemOpen
  \bibfield  {author} {\bibinfo {author} {\bibfnamefont {A.~K.}\ \bibnamefont {Mishra}}, \bibinfo {author} {\bibfnamefont {S.}~\bibnamefont {Chakraborty}}, \bibinfo {author} {\bibfnamefont {B.}~\bibnamefont {Mukherjee}}, \bibinfo {author} {\bibfnamefont {M.}~\bibnamefont {Sahu}}, \bibinfo {author} {\bibfnamefont {S.}~\bibnamefont {Mukherjee}}, \bibinfo {author} {\bibfnamefont {S.}~\bibnamefont {Purwar}}, \bibinfo {author} {\bibfnamefont {H.}~\bibnamefont {Bhunia}}, \bibinfo {author} {\bibfnamefont {S.}~\bibnamefont {Thirupathaiah}}, \bibinfo {author} {\bibfnamefont {P.}~\bibnamefont {Liermann}}, \bibinfo {author} {\bibfnamefont {S.}~\bibnamefont {Raj}},\ and\ \bibinfo {author} {\bibfnamefont {G.~D.}\ \bibnamefont {Mukherjee}},\ }\href {https://doi.org/10.1088/1361-648X/ae60ba} {\bibfield  {journal} {\bibinfo  {journal} {J. Phys. Condens. Matter}\ }\textbf {\bibinfo {volume} {38}},\ \bibinfo {pages} {165401} (\bibinfo {year} {2026})}\BibitemShut {NoStop}%
\bibitem [{\citenamefont {Li}\ \emph {et~al.}(2022)\citenamefont {Li}, \citenamefont {Liu}, \citenamefont {Jin}, \citenamefont {Jiang}, \citenamefont {Jiang}, \citenamefont {Wen}, \citenamefont {Yue},\ and\ \citenamefont {Wang}}]{Raman_ref2}%
  \BibitemOpen
  \bibfield  {author} {\bibinfo {author} {\bibfnamefont {C.}~\bibnamefont {Li}}, \bibinfo {author} {\bibfnamefont {K.}~\bibnamefont {Liu}}, \bibinfo {author} {\bibfnamefont {C.}~\bibnamefont {Jin}}, \bibinfo {author} {\bibfnamefont {D.}~\bibnamefont {Jiang}}, \bibinfo {author} {\bibfnamefont {Z.}~\bibnamefont {Jiang}}, \bibinfo {author} {\bibfnamefont {T.}~\bibnamefont {Wen}}, \bibinfo {author} {\bibfnamefont {B.}~\bibnamefont {Yue}},\ and\ \bibinfo {author} {\bibfnamefont {Y.}~\bibnamefont {Wang}},\ }\href {https://doi.org/10.1021/acs.inorgchem.2c01659} {\bibfield  {journal} {\bibinfo  {journal} {Inorg. Chem}\ }\textbf {\bibinfo {volume} {61}},\ \bibinfo {pages} {11923} (\bibinfo {year} {2022})}\BibitemShut {NoStop}%
\bibitem [{\citenamefont {Yang}\ \emph {et~al.}(2023)\citenamefont {Yang}, \citenamefont {Wu}, \citenamefont {Yi}, \citenamefont {Cao}, \citenamefont {Yao}, \citenamefont {Yang},\ and\ \citenamefont {Zou}}]{Raman_ref3}%
  \BibitemOpen
  \bibfield  {author} {\bibinfo {author} {\bibfnamefont {H.}~\bibnamefont {Yang}}, \bibinfo {author} {\bibfnamefont {A.}~\bibnamefont {Wu}}, \bibinfo {author} {\bibfnamefont {H.}~\bibnamefont {Yi}}, \bibinfo {author} {\bibfnamefont {W.}~\bibnamefont {Cao}}, \bibinfo {author} {\bibfnamefont {J.}~\bibnamefont {Yao}}, \bibinfo {author} {\bibfnamefont {G.}~\bibnamefont {Yang}},\ and\ \bibinfo {author} {\bibfnamefont {Y.-C.}\ \bibnamefont {Zou}},\ }\href {https://doi.org/10.1039/d2na00835a} {\bibfield  {journal} {\bibinfo  {journal} {Nanoscale Adv.}\ }\textbf {\bibinfo {volume} {5}},\ \bibinfo {pages} {693} (\bibinfo {year} {2023})}\BibitemShut {NoStop}%
\bibitem [{\citenamefont {Anjan~Kumar}\ \emph {et~al.}(2025)\citenamefont {Anjan~Kumar}, \citenamefont {Mukherjee}, \citenamefont {Mukherjee}, \citenamefont {Punjal}, \citenamefont {Purwar}, \citenamefont {Setti}, \citenamefont {Prabhu~S.}, \citenamefont {Lal},\ and\ \citenamefont {Kamaraju}}]{Anjan}%
  \BibitemOpen
  \bibfield  {author} {\bibinfo {author} {\bibfnamefont {N.~M.}\ \bibnamefont {Anjan~Kumar}}, \bibinfo {author} {\bibfnamefont {S.}~\bibnamefont {Mukherjee}}, \bibinfo {author} {\bibfnamefont {A.}~\bibnamefont {Mukherjee}}, \bibinfo {author} {\bibfnamefont {A.}~\bibnamefont {Punjal}}, \bibinfo {author} {\bibfnamefont {S.}~\bibnamefont {Purwar}}, \bibinfo {author} {\bibfnamefont {T.}~\bibnamefont {Setti}}, \bibinfo {author} {\bibfnamefont {S.}~\bibnamefont {Prabhu~S.}}, \bibinfo {author} {\bibfnamefont {S.}~\bibnamefont {Lal}},\ and\ \bibinfo {author} {\bibfnamefont {N.}~\bibnamefont {Kamaraju}},\ }\href {https://doi.org/10.1103/PhysRevB.111.L140414} {\bibfield  {journal} {\bibinfo  {journal} {Phys. Rev. B}\ }\textbf {\bibinfo {volume} {111}},\ \bibinfo {pages} {L140414} (\bibinfo {year} {2025})}\BibitemShut {NoStop}%
\bibitem [{\citenamefont {von Reppert}\ \emph {et~al.}(2020)\citenamefont {von Reppert}, \citenamefont {Mattern}, \citenamefont {Pudell}, \citenamefont {Zeuschner}, \citenamefont {Dumesnil},\ and\ \citenamefont {Bargheer}}]{Reppert2020}%
  \BibitemOpen
  \bibfield  {author} {\bibinfo {author} {\bibfnamefont {A.}~\bibnamefont {von Reppert}}, \bibinfo {author} {\bibfnamefont {M.}~\bibnamefont {Mattern}}, \bibinfo {author} {\bibfnamefont {J.-E.}\ \bibnamefont {Pudell}}, \bibinfo {author} {\bibfnamefont {S.~P.}\ \bibnamefont {Zeuschner}}, \bibinfo {author} {\bibfnamefont {K.}~\bibnamefont {Dumesnil}},\ and\ \bibinfo {author} {\bibfnamefont {M.}~\bibnamefont {Bargheer}},\ }\href {https://doi.org/10.1063/1.5145315} {\bibfield  {journal} {\bibinfo  {journal} {Structural Dynamics}\ }\textbf {\bibinfo {volume} {7}},\ \bibinfo {pages} {024303} (\bibinfo {year} {2020})}\BibitemShut {NoStop}%
\bibitem [{\citenamefont {Lobad}\ \emph {et~al.}(2001)\citenamefont {Lobad}, \citenamefont {Averitt},\ and\ \citenamefont {Taylor}}]{Lobad2001}%
  \BibitemOpen
  \bibfield  {author} {\bibinfo {author} {\bibfnamefont {A.~I.}\ \bibnamefont {Lobad}}, \bibinfo {author} {\bibfnamefont {R.~D.}\ \bibnamefont {Averitt}},\ and\ \bibinfo {author} {\bibfnamefont {A.~J.}\ \bibnamefont {Taylor}},\ }\href {https://doi.org/10.1103/PhysRevB.63.060410} {\bibfield  {journal} {\bibinfo  {journal} {Phys. Rev. B}\ }\textbf {\bibinfo {volume} {63}},\ \bibinfo {pages} {060410(R)} (\bibinfo {year} {2001})}\BibitemShut {NoStop}%
\bibitem [{\citenamefont {Lobad}\ \emph {et~al.}(2000)\citenamefont {Lobad}, \citenamefont {Averitt}, \citenamefont {Kwon},\ and\ \citenamefont {Taylor}}]{Lobad2000}%
  \BibitemOpen
  \bibfield  {author} {\bibinfo {author} {\bibfnamefont {A.~I.}\ \bibnamefont {Lobad}}, \bibinfo {author} {\bibfnamefont {R.~D.}\ \bibnamefont {Averitt}}, \bibinfo {author} {\bibfnamefont {C.}~\bibnamefont {Kwon}},\ and\ \bibinfo {author} {\bibfnamefont {A.~J.}\ \bibnamefont {Taylor}},\ }\href {https://doi.org/10.1063/1.1329324} {\bibfield  {journal} {\bibinfo  {journal} {Appl. Phys. Lett.}\ }\textbf {\bibinfo {volume} {77}},\ \bibinfo {pages} {4025} (\bibinfo {year} {2000})}\BibitemShut {NoStop}%
\bibitem [{\citenamefont {Khusyainov}\ \emph {et~al.}(2023)\citenamefont {Khusyainov}, \citenamefont {Gareev}, \citenamefont {Radovskaia}, \citenamefont {Sampathkumar}, \citenamefont {Acharya}, \citenamefont {Šiškins}, \citenamefont {Mañas-Valero}, \citenamefont {Ivanov}, \citenamefont {Coronado}, \citenamefont {Rasing}, \citenamefont {Kimel},\ and\ \citenamefont {Afanasiev}}]{Khusyainov2023}%
  \BibitemOpen
  \bibfield  {author} {\bibinfo {author} {\bibfnamefont {D.}~\bibnamefont {Khusyainov}}, \bibinfo {author} {\bibfnamefont {T.}~\bibnamefont {Gareev}}, \bibinfo {author} {\bibfnamefont {V.}~\bibnamefont {Radovskaia}}, \bibinfo {author} {\bibfnamefont {K.}~\bibnamefont {Sampathkumar}}, \bibinfo {author} {\bibfnamefont {S.}~\bibnamefont {Acharya}}, \bibinfo {author} {\bibfnamefont {M.}~\bibnamefont {Šiškins}}, \bibinfo {author} {\bibfnamefont {S.}~\bibnamefont {Mañas-Valero}}, \bibinfo {author} {\bibfnamefont {B.~A.}\ \bibnamefont {Ivanov}}, \bibinfo {author} {\bibfnamefont {E.}~\bibnamefont {Coronado}}, \bibinfo {author} {\bibfnamefont {T.}~\bibnamefont {Rasing}}, \bibinfo {author} {\bibfnamefont {A.~V.}\ \bibnamefont {Kimel}},\ and\ \bibinfo {author} {\bibfnamefont {D.}~\bibnamefont {Afanasiev}},\ }\href {https://doi.org/10.1063/5.0146128} {\bibfield  {journal} {\bibinfo  {journal} {APL Materials}\ }\textbf {\bibinfo {volume} {11}},\ \bibinfo {pages} {071104} (\bibinfo {year} {2023})}\BibitemShut {NoStop}%
\bibitem [{\citenamefont {van Dijk}(2021)}]{van_2021}%
  \BibitemOpen
  \bibfield  {author} {\bibinfo {author} {\bibfnamefont {N.~H.}\ \bibnamefont {van Dijk}},\ }\href {https://doi.org/10.1016/j.jmmm.2021.167871} {\bibfield  {journal} {\bibinfo  {journal} {J. Magn. Magn. Mater.}\ }\textbf {\bibinfo {volume} {529}},\ \bibinfo {pages} {167871} (\bibinfo {year} {2021})}\BibitemShut {NoStop}%
\bibitem [{\citenamefont {Wang}\ \emph {et~al.}(2025)\citenamefont {Wang}, \citenamefont {Sun}, \citenamefont {Jiang}, \citenamefont {Yuan}, \citenamefont {Huang}, \citenamefont {Ren}, \citenamefont {Hou}, \citenamefont {Li}, \citenamefont {Liu}, \citenamefont {Luo}, \citenamefont {Chai}, \citenamefont {Kimel}, \citenamefont {Sun},\ and\ \citenamefont {Sheng}}]{Wang2025UltrafastDemagnetization}%
  \BibitemOpen
  \bibfield  {author} {\bibinfo {author} {\bibfnamefont {Z.}~\bibnamefont {Wang}}, \bibinfo {author} {\bibfnamefont {T.}~\bibnamefont {Sun}}, \bibinfo {author} {\bibfnamefont {Z.}~\bibnamefont {Jiang}}, \bibinfo {author} {\bibfnamefont {M.}~\bibnamefont {Yuan}}, \bibinfo {author} {\bibfnamefont {Y.}~\bibnamefont {Huang}}, \bibinfo {author} {\bibfnamefont {Y.}~\bibnamefont {Ren}}, \bibinfo {author} {\bibfnamefont {D.}~\bibnamefont {Hou}}, \bibinfo {author} {\bibfnamefont {T.}~\bibnamefont {Li}}, \bibinfo {author} {\bibfnamefont {X.}~\bibnamefont {Liu}}, \bibinfo {author} {\bibfnamefont {X.}~\bibnamefont {Luo}}, \bibinfo {author} {\bibfnamefont {Y.}~\bibnamefont {Chai}}, \bibinfo {author} {\bibfnamefont {A.}~\bibnamefont {Kimel}}, \bibinfo {author} {\bibfnamefont {Y.}~\bibnamefont {Sun}},\ and\ \bibinfo {author} {\bibfnamefont {Z.}~\bibnamefont {Sheng}},\ }\href {https://doi.org/10.1093/nsr/nwaf185} {\bibfield  {journal} {\bibinfo  {journal} {Natl. Sci. Rev.}\ }\textbf {\bibinfo {volume} {12}},\ \bibinfo
  {pages} {nwaf185} (\bibinfo {year} {2025})}\BibitemShut {NoStop}%
\bibitem [{\citenamefont {Warshauer}\ \emph {et~al.}(2025)\citenamefont {Warshauer}, \citenamefont {Chen}, \citenamefont {Bustamante~Lopez}, \citenamefont {Tan}, \citenamefont {Tang}, \citenamefont {Ling},\ and\ \citenamefont {Hu}}]{Warshauer2025}%
  \BibitemOpen
  \bibfield  {author} {\bibinfo {author} {\bibfnamefont {J.~A.}\ \bibnamefont {Warshauer}}, \bibinfo {author} {\bibfnamefont {H.}~\bibnamefont {Chen}}, \bibinfo {author} {\bibfnamefont {D.~A.}\ \bibnamefont {Bustamante~Lopez}}, \bibinfo {author} {\bibfnamefont {Q.}~\bibnamefont {Tan}}, \bibinfo {author} {\bibfnamefont {J.}~\bibnamefont {Tang}}, \bibinfo {author} {\bibfnamefont {X.}~\bibnamefont {Ling}},\ and\ \bibinfo {author} {\bibfnamefont {W.}~\bibnamefont {Hu}},\ }\href {https://doi.org/10.1103/PhysRevLett.134.016901} {\bibfield  {journal} {\bibinfo  {journal} {Phys. Rev. Lett.}\ }\textbf {\bibinfo {volume} {134}},\ \bibinfo {pages} {016901} (\bibinfo {year} {2025})}\BibitemShut {NoStop}%
\bibitem [{\citenamefont {Gr{\o}nvold}\ and\ \citenamefont {Westrum}(1964)}]{Grnvold1964ThermodynamicAO}%
  \BibitemOpen
  \bibfield  {author} {\bibinfo {author} {\bibfnamefont {F.}~\bibnamefont {Gr{\o}nvold}}\ and\ \bibinfo {author} {\bibfnamefont {E.~F.}\ \bibnamefont {Westrum}},\ }\href {https://api.semanticscholar.org/CorpusID:98358834} {\bibfield  {journal} {\bibinfo  {journal} {Z. anorg. allg. Chem.}\ }\textbf {\bibinfo {volume} {328}},\ \bibinfo {pages} {272} (\bibinfo {year} {1964})}\BibitemShut {NoStop}%
\bibitem [{\citenamefont {Lee}\ \emph {et~al.}(2012)\citenamefont {Lee}, \citenamefont {Yuan}, \citenamefont {Lal}, \citenamefont {Joe}, \citenamefont {Gan}, \citenamefont {Smadici}, \citenamefont {Finkelstein}, \citenamefont {Feng}, \citenamefont {Rusydi}, \citenamefont {Goldbart}, \citenamefont {Lance~Cooper},\ and\ \citenamefont {Abbamonte}}]{lee2012}%
  \BibitemOpen
  \bibfield  {author} {\bibinfo {author} {\bibfnamefont {J.~C.~T.}\ \bibnamefont {Lee}}, \bibinfo {author} {\bibfnamefont {S.}~\bibnamefont {Yuan}}, \bibinfo {author} {\bibfnamefont {S.}~\bibnamefont {Lal}}, \bibinfo {author} {\bibfnamefont {Y.~I.}\ \bibnamefont {Joe}}, \bibinfo {author} {\bibfnamefont {Y.}~\bibnamefont {Gan}}, \bibinfo {author} {\bibfnamefont {S.}~\bibnamefont {Smadici}}, \bibinfo {author} {\bibfnamefont {K.}~\bibnamefont {Finkelstein}}, \bibinfo {author} {\bibfnamefont {Y.}~\bibnamefont {Feng}}, \bibinfo {author} {\bibfnamefont {A.}~\bibnamefont {Rusydi}}, \bibinfo {author} {\bibfnamefont {P.~M.}\ \bibnamefont {Goldbart}}, \bibinfo {author} {\bibfnamefont {S.}~\bibnamefont {Lance~Cooper}},\ and\ \bibinfo {author} {\bibfnamefont {P.}~\bibnamefont {Abbamonte}},\ }\href {https://doi.org/10.1038/nphys2117} {\bibfield  {journal} {\bibinfo  {journal} {Nat. Phys.}\ }\textbf {\bibinfo {volume} {8}},\ \bibinfo {pages} {63} (\bibinfo {year} {2012})}\BibitemShut {NoStop}%
\bibitem [{\citenamefont {Boggs}\ \emph {et~al.}(1992)\citenamefont {Boggs}, \citenamefont {Byrd}, \citenamefont {Rogers},\ and\ \citenamefont {Schnabel}}]{1}%
  \BibitemOpen
  \bibfield  {author} {\bibinfo {author} {\bibfnamefont {P.~T.}\ \bibnamefont {Boggs}}, \bibinfo {author} {\bibfnamefont {R.~H.}\ \bibnamefont {Byrd}}, \bibinfo {author} {\bibfnamefont {J.~E.}\ \bibnamefont {Rogers}},\ and\ \bibinfo {author} {\bibfnamefont {R.~B.}\ \bibnamefont {Schnabel}},\ }\href {https://nvlpubs.nist.gov/nistpubs/Legacy/IR/nistir4834.pdf} {\emph {\bibinfo {title} {User's Reference Guide for ODRPACK Version 2.01: Software for Weighted Orthogonal Distance Regression}}},\ \bibinfo {type} {Technical Report No.}\ \bibinfo {number} {NISTIR 4834}\ (\bibinfo  {institution} {National Institute of Standards and Technology},\ \bibinfo {address} {Gaithersburg, MD},\ \bibinfo {year} {1992})\BibitemShut {NoStop}%
\bibitem [{\citenamefont {Zwolak}\ \emph {et~al.}(2007)\citenamefont {Zwolak}, \citenamefont {Boggs},\ and\ \citenamefont {Watson}}]{2}%
  \BibitemOpen
  \bibfield  {author} {\bibinfo {author} {\bibfnamefont {J.~W.}\ \bibnamefont {Zwolak}}, \bibinfo {author} {\bibfnamefont {P.~T.}\ \bibnamefont {Boggs}},\ and\ \bibinfo {author} {\bibfnamefont {L.~T.}\ \bibnamefont {Watson}},\ }\href {https://doi.org/10.1145/1268776.1268782} {\bibfield  {journal} {\bibinfo  {journal} {ACM Transactions on Mathematical Software}\ }\textbf {\bibinfo {volume} {33}},\ \bibinfo {pages} {27–es} (\bibinfo {year} {2007})}\BibitemShut {NoStop}%
\end{thebibliography}%
